\documentclass[a4paper]{article}
\usepackage{amsfonts,amssymb,amsmath,amsthm,cite}
\usepackage{ucs} 
\usepackage[utf8x]{inputenc}
\usepackage{graphicx}
\usepackage[english]{babel}
\usepackage{slashed}
\usepackage{textcomp}
\usepackage{bm}
\usepackage{titlesec}
\usepackage{stackengine}

\usepackage{etoolbox}
\patchcmd{\thebibliography}{\section*}{\section}{}{}
\usepackage{adjustbox}
\usepackage{mathtools}
\usepackage{colortbl}
\mathtoolsset{showonlyrefs}
\usepackage{hyperref}
\usepackage{calligra} 
\hypersetup{
	colorlinks,
	citecolor=red,
	filecolor=black,
	linkcolor=red,
	urlcolor=black
}
\evensidemargin=\oddsidemargin
\newtheorem{theorem}{Theorem}

\begin{document}

\vspace{20mm}
\begin{center}
	\large{\textbf{Renormalization aspects of a 6D cubic model with a cutoff}}
\end{center}
\vspace{5mm}
\begin{center}
	\large{\textbf{A. V. Ivanov}}
\end{center}
\begin{center}
St. Petersburg Department
of Steklov Mathematical Institute
of Russian Academy of Sciences,\\
27 Fontanka, St. Petersburg, 191023, Russia
\end{center}
\begin{center}
	E-mail: regul1@mail.ru
\end{center}
\vspace{5mm}

\vspace{5mm}

\noindent\textbf{Abstract.} The paper studies the six-dimensional real cubic model in general position using a cutoff regularization by means of probabilistic quasi-local averaging of fluctuations. We derive answers for the first two coefficients of the renormalization constants and prove renormalizability of the third quantum correction. Additionally, we calculate the leading and subleading singularities for the third coefficients. The article additionally considers a wide range of special cases and demonstrates consistency with known results in the case of other regularizations.

\vspace{5mm}

\vspace{5mm}

\newpage	
	
\tableofcontents
	
\newpage
\section{Introduction}
\label{cub:sec:int}

Regularization methods for singular functions \cite{Gelfand-1964,Vladimirov-2002} and divergent integrals \cite{34-f-111} occupy an important position in modern theoretical physics \cite{10}. The reason is that the coefficients of perturbative expansions for most quantum field models are representable in the form of Feynman diagrams \cite{ya-1}, that is, integrals of nonlinear combinations of Green's functions, see \cite{3,9}, which, in turn, are as a rule singular on the diagonal (for coinciding arguments). This leads to the fact that singularities can "accumulate", leading to nonintegrable densities \cite{6,7}. Moreover, combinations often arise that contain Green's functions precisely on the diagonal, the so-called "tadpoles", see \cite{105}. Thus, assigning mathematical meaning to the coefficients of the decompositions plays a key role in constructing perturbative expansions and in the subsequent calculation of observables, see \cite{Bog-R}.

Unfortunately, it is impossible to single out one regularization applicable in all cases, since each model possesses its own set of internal properties (symmetries, presence of a boundary), so one has to develop various approaches. For example, the dimensional regularization \cite{19,555} makes it possible to perform multiloop calculations relatively easily (see standard scalar models \cite{cub-b-1,cub-b-2}, Yang--Mills theory \cite{cub-b-3}), however, it is inapplicable in supersymmetric theories or on Riemannian manifolds with boundary. In turn, the regularization by higher covariant derivatives \cite{AA-1,AA-2,Bakeyev-Slavnov} has proven itself particularly in supersymmetric models \cite{29-st,cub-b-4}, however, the transition to a higher-order operator substantially complicates the formulation of a correct boundary value problem, see the standard formulation in domains with boundary \cite{grg-1,grg-2} or within functorial quantum field theory \cite{sk-14,sk-16,sk-5,sk-7}. Let us note in addition an implicit regularization \cite{chi-0,chi-1,chi-2}, as well as the Feynman \cite{FF-1,Bog-R} and Pauli--Villars \cite{Pauli-Villars} approaches, which also have their advantages and limitations.

This work is devoted to the study of cutoff regularization in coordinate representation by means of averaging fluctuation fields \cite{Iv-2024,Ivanov-2022,34}. Here it is important to note that cutoff regularization can be understood in a broader sense, namely, as multiplication of the spectral parameter by some auxiliary regulator that improves the convergence of integrals. This approach is well known in the study of the Wilson renormalization group \cite{nkf-2,nkf-3}, in which initially a "sharp" cutoff was used as implemented in \cite{nkf-1}. Nevertheless, some other variants are also possible, see, for example, articles \cite{w6,w7,w8,ww7,Khar-2020,sk-b-19}. A feature of our approach is the use of a probabilistic quasilocal averaging operator \cite{ya-10,sk-b-20,Iv-2024}, which averages the fluctuation fields (those that are not in a quadratic form) over a small ball around the point under consideration. This approach simplifies intermediate calculations, allowing asymptotic expansions to be found more efficiently, admits a clear and accurate mathematical formulation, and at present is the only regularization variant for quantum field models of arbitrary dimension on Riemannian manifolds with boundary within the framework of the procedure of gluing manifolds and partition functions, see the theory in \cite{sksk} and the example in \cite{iv26}.

As the base theory, we choose the six-dimensional real cubic model \cite{29-3} in the general position case. It is important to note at once that this study actually completes a series of articles inspired by the works \cite{29-1-0,29-1-1} and devoted to studying the structure of three-loop singularities in multiplicatively renormalizable scalar theories with integer dimension $d>2$ within the framework of the cutoff regularization by averaging of fluctuations:
\begin{align*}
\mbox{3 and 4 loops in}\,\,\phi^6\,\,\mbox{for}\,\,d=3&\longrightarrow \mbox{see}\,\,\mbox{\cite{Kh-2024,Kh-25}};\\
\mbox{3 loops in}\,\,\phi^4\,\,\mbox{for}\,\,d=4&\longrightarrow \mbox{see}\,\,\mbox{\cite{Iv-2024-1}};\\
\mbox{3 loops in}\,\,\phi^3\,\,\mbox{for}\,\,d=5&\longrightarrow \mbox{see}\,\,\mbox{\cite{Iv-Kh-2024}}.
\end{align*}
In the course of this study, the coefficients for the renormalization constants in the first two quantum corrections were calculated, renormalizability (the absence of nonlocal singular contributions) was proven within the framework of three quantum corrections, and the leading and subleading parts of the coefficients in the three-loop approximation were found. We note that, although in the case of the dimensional regularization the calculations have advanced to six loops \cite{cub-b-5}, for the cutoff regularization in the proposed scheme they are new. In particular, they supplement the known results obtained with other regularizations: the dimensional one \cite{cub-b-6,cub-b-7}, an operator regularization \cite{cub-b-6}, a nonlocal one \cite{cub-b-7}, and on a lattice \cite{cub-b-10}. Moreover, in this work, it is precisely the verification (proof) of renormalizability that is important, since for cutoff regularizations a general statement is currently absent.

Additionally, let us draw attention to the important position of cubic models in modern science. First of all, we note that it is a popular training ground for mastering the basic principles of quantum field theory, see \cite{I-R,nkf-2,6}, due to the low degree of interaction and, as a consequence, a relatively small number of diagrams. On the other hand, it also plays an important role in science itself. For example, questions related to scaling violation and mass generation \cite{cub-b-11,cub-b-12} are interesting. Additionally, we note that the six-dimensional model is asymptotically free, which makes it possible to study on a simple example the regularities that appear in quantum chromodynamics, see \cite{cub-b-15}. The model is also important in the study of phase transitions. For example, it is connected with percolation problems and with the description of the Lee--Yang singularity, see \cite{cub-b-13,cub-b-14}. Another essential aspect is the study of nonperturbative effects, for example, instantons and renormalons, see \cite{cub-b-16,cub-b-17}.

The work is organized as follows. In Section \ref{cub:sec:pr}, all necessary classical and quantum objects are introduced, some important properties of regularization and of the renormalization process are explained, and specific problems are formulated. Next, in Section \ref{cub:sec:res}, the main Theorem \ref{cubbi-t1} is formulated, and a set of corollaries is presented. In particular, special attention is paid to comparing the results with those known earlier and to demonstrating their complete consistency. Section \ref{cub:sec:proof} is devoted to the proof and is divided into several parts devoted to calculations of one- and two-loop coefficients, as well as to the study of the structure of singularities of three-loop coefficients. In Section \ref{cub:sec:1}, auxiliary relations are given with brief explanations concerning their derivation. The concluding Section \ref{cub:sec:con} contains auxiliary explanations and discusses some open questions.

\section{Problem statement}
\label{cub:sec:pr}

\subsection{Classical action}
Consider the Euclidean space $\mathbb{R}^6$, whose elements will be denoted by $x,y,z,u,v$, and the corresponding individual components by Greek indices $\mu,\nu\ldots\in\{1,\ldots,6\}$. Let $n\in\mathbb{N}$. We choose a column vector $\phi(\cdot)\in C^\infty(\mathbb{R}^6,\mathbb{R}^n)$, whose components will be denoted by Latin letters $a,b,c\ldots\in\{1,\ldots,n\}$. We define the classical action for the six-dimensional cubic model \cite{29-3,cub-b-9} by the equality
\begin{equation}\label{cubi-b1}
S_{\mathrm{cl}}[\phi]=\int_{\mathbb{R}^6}\mathrm{d}^6x\,
\bigg(
t_1^a\phi_a(x)+
\frac{1}{2}\phi_a(x)A_0(x)\phi_a(x)+
\frac{t_2^{ab}}{2}\phi_a(x)\phi_b(x)+
\frac{t_3^{abc}}{6}\phi_a(x)\phi_b(x)\phi_c(x)
\bigg).
\end{equation}
Here it is implied that the asymptotic behavior of the fields $\phi_a(\cdot)$ for $|x|\to+\infty$ guarantees convergence of the integral, and the coefficients $t_i^{a_1\ldots a_i}$ are fully symmetric in the upper indices. At the same time, when working with formal series, they can be considered complex-valued. The Laplace operator $A_0(x)$ in the quadratic form is equal to $-\partial_{x_\mu}\partial_{x^\mu}$. Also, in the subsequent integrals, for convenience we omit the integration variable where this does not lead to confusion.

Next, using the main idea of the background field method \cite{102,103,24,25,26}, we decompose $\phi_a$ into the sum of a fixed background field $B_a$, which for now does not satisfy any additional conditions such as the classical or quantum equation of motion, and a "small" fluctuation $\sqrt{\hbar}\,\varphi_a$. The smallness parameter here is Planck's constant $\hbar$. Then the classical action can be expanded in a series
\begin{equation}\label{cubi-b9}
S_{\mathrm{cl}}^{\phantom{1}}[\phi]/\hbar=S_{\mathrm{cl}}^{\phantom{1}}[B]/\hbar+\Gamma_{1}^{\phantom{1}}[\varphi]/\sqrt{\hbar}+\frac{1}{2}
\int_{\mathbb{R}^6}\mathrm{d}^6x\,
\Big(\varphi_a^{\phantom{1}}M^{ab}\varphi_b^{\phantom{1}}\Big)+\sqrt{\hbar}\,\Gamma_{3}^{\phantom{1}}[\varphi]/6,
\end{equation}
where the new Laplace operator is defined by the equality $M^{ab}=A_0^{ab}+
V^{ab}$ with the following local potential $V^{ab}=t_2^{ab}+
t_3^{abc}B_c^{\phantom{1}}$, and the auxiliary functionals are given by the relations
\begin{equation}\label{cubi-b10}
\Gamma_{1}^{\phantom{1}}[\varphi]=\int_{\mathbb{R}^6}\mathrm{d}^6x\,
\Big(
t_1^a\varphi_a^{\phantom{1}}+
B_a^{\phantom{1}}A_0^{\phantom{1}}\varphi_a^{\phantom{1}}+
t_2^{ab}B_a^{\phantom{1}}\varphi_b^{\phantom{1}}+
\frac{t_3^{abc}}{2}B_a^{\phantom{1}}B_b^{\phantom{1}}\varphi_c^{\phantom{1}}
\Big),\,\,\,
\Gamma_{3}^{\phantom{1}}[\varphi]=\int_{\mathbb{R}^6}\mathrm{d}^6x\,
t_3^{abc}\varphi_a^{\phantom{1}}\varphi_b^{\phantom{1}}\varphi_c^{\phantom{1}}.
\end{equation}
The Green's function for the operator $M^{ab}(x)$ will henceforth be denoted by $G(x,y)$, see \cite{VZ}. It is constructed as the solution of the equation $M^{ab}(x)G^{bc}(x,y)=\delta^{ac}\delta(x-y)$ taking into account suitable "boundary" conditions, possesses symmetry of the form $G^{ac}(x,y)=G^{ca}(y,x)$, and for a sufficiently "good" asymptotic behavior of the potential $V^{ac}(x)$ coincides with its perturbative expansion
\begin{multline}\label{cubi-b20}
G^{ac}(x,y)=\delta^{ac}R_0(x-y)+\sum_{k=1}^{+\infty}(-1)^k\int_{\mathbb{R}^{6\times k}}\mathrm{d}^6z_1\ldots\mathrm{d}^6z_k\,R_0(x-z_1)\times\\\times V^{ab_1}(z_1)R_0(z_1-z_2)\ldots
V^{b_{k-1}c}(z_k)R_0(z_k-y),
\end{multline}
where $R_0(x-y)=1/(4\pi^3|x-y|^4)$ is the fundamental solution for $A_0(x)$, see \cite{Vladimirov-2002}. Note that in the general case expansion \eqref{cubi-b20} may be supplemented by smooth terms depending on the "boundary" conditions, however, the singular component near the diagonal ($x\sim y$) is given precisely by the proposed series, see singularity expansions in \cite{15,sk-b-11}.

\subsection{Regularization}
It is known that the functional "integration" of the quantity $\exp(-S_{\mathrm{cl}}[\phi]/\hbar)$ over fluctuations $\varphi$, which formally defines the connected quantum action, see \cite{Vas-98},
\begin{equation}\label{cubi-b18}
e^{-W_{\mathrm{q}}^{\mathrm{c}}[B]/\hbar}=\int_{\mathcal{H}}\mathcal{D}\varphi\,e^{-S_{\mathrm{cl}}[B+\sqrt{\hbar}\varphi]/\hbar},
\end{equation}
encounters divergences upon perturbative expansion in powers of $\hbar$. To regularize such objects, we use quasilocal averaging of the fluctuation fields \cite{Ivanov-2022,ya-10} by applying an integral operator of the form
\begin{equation}\label{cubi-b11}
\varphi_a^{\phantom{1}}(x)\longrightarrow\varphi_a^\Lambda(x)=\int_{\mathbb{R}^6}\mathrm{d}^6y\,
\omega(|y|)\varphi_a^{\phantom{1}}(x+y/(2\Lambda)),
\end{equation}
where the kernel $\omega(\cdot)$ must satisfy the following set of necessary properties
\begin{equation}\label{cubi-b12}
\mathrm{supp}(\omega)\subset[0,1/2],\,\,\,
\omega\geqslant0,\,\,\,	
\int_{\mathbb{R}^6}\mathrm{d}^6y\,\omega(|y|)=1,\,\,\,
\int_{\mathbb{R}^6}\mathrm{d}^6y\int_{\mathbb{R}^6}\mathrm{d}^6z\,\frac{\omega(|y|)\omega(|z|)}{|x+y+z|^4}\in C^2(\mathbb{R}^6,\mathbb{R}_+).
\end{equation}
Here the first two relations, which are responsible for quasilocality and the probabilistic character of the averaging, should be understood in the generalized sense \cite{Gelfand-1964}. Next, the third equality (normalization) is responsible for the correct limit upon removal of the regularization $\Lambda\to+\infty$, while the last one guarantees the necessary smoothness of the regularized Green's function. Then by regularization of the quantum action of the cubic model \eqref{cubi-b1} we mean a deformation of the classical action of the form
\begin{equation}\label{cubi-b2}
S_{\mathrm{cl}}^{\phantom{1}}[B+\sqrt{\hbar}\phi]\longrightarrow
S_{\mathrm{cl}}^{\phantom{1}}[B+\sqrt{\hbar}\phi^\Lambda]+
\frac{\hbar}{2}
\int_{\mathbb{R}^6}\mathrm{d}^6x\,
\Big(\phi_a^{\phantom{1}}A_0^{\phantom{1}}\phi_a^{\phantom{1}}-\phi_a^\Lambda A_0^{\phantom{1}}\phi_a^\Lambda\Big),
\end{equation}
in which all fluctuation fields are averaged except those that enter with the operator $A_0$. This approach not only regularizes all ultraviolet divergences depending on the background field, converting them into singularities in the parameter $\Lambda$, but also allows constructing a regularized generating functional \cite{Vas-98}, which gives the corresponding functions after functional differentiation with respect to the background field $B_a$, see \cite{sksk,Kh-26}.

Let us trace how exactly such a deformation process affects the calculation of the perturbative expansion for \eqref{cubi-b18}. Indeed, before regularization the functional "integration" consisted in calculating Gaussian integrals with respect to the quadratic form with the operator $A_0$ by applying Wick's theorem, see \cite{Bog-R}. At the same time, all other functions were expanded in formal series in powers of the fluctuations $\varphi_a$. In turn, after the deformation all fluctuation fields, except those that stand in the quadratic form with the operator $A_0$, undergo the replacement $\varphi_a^{\phantom{1}}\to\varphi_a^\Lambda$, which leads to the substitution
\begin{equation}\label{cubi-b21}
R_0^{\phantom{1}}(x)\longrightarrow R_0^\Lambda(x)=
\int_{\mathbb{R}^6}\mathrm{d}^6y\int_{\mathbb{R}^6}\mathrm{d}^6z\,\omega(|y|)\omega(|z|)R_0^{\phantom{1}}\big(x+(y+z)/(2\Lambda)\big)
\end{equation}
in all final expressions obtained at the formal level before the introduction of regularization. In particular, the regularized Green's function and the determinant are determined by the series
\begin{equation}\label{cubi-b22}
G_\Lambda^{ab}(x,y)=G^{ab}(x,y)\Big|_{R_0^{\phantom{1}}\to R_0^\Lambda},
\end{equation}
\vspace{-15pt}
\begin{equation}\label{cubi-b23}
\ln\det(G_\Lambda/R_0^\Lambda)=\sum_{k=1}^{+\infty}\frac{(-1)^k}{k}\int_{\mathbb{R}^{6\times k}}\mathrm{d}^6z_1\ldots\mathrm{d}^6z_k\, V^{b_kb_1}(z_1)R_0^\Lambda(z_1-z_2)\ldots
	V^{b_{k-1}b_k}(z_k)R_0^\Lambda(z_k-z_1).
\end{equation}
At the same time, the quantum action \eqref{cubi-b18} after such regularization acquires a second argument and will henceforth be denoted by the symbol $W_{\mathrm{q}}^{\mathrm{c}}[B,\Lambda]$.

\subsection{Quantum action}
Approach \eqref{cubi-b2}, see \cite{Iv-2024-1}, allows us to work further not with the connected action $W_{\mathrm{q}}^{\mathrm{c}}[B,\Lambda]$, but with a special strongly connected part of it, see \cite{Vas-98,29-3}, which by construction is simpler. Taking into account the mentioned subtleties of applying Wick's theorem, we define the regularized strongly connected action by the formula
\begin{equation}\label{cubi-b17}
W_{\mathrm{q}}^{\mathrm{sc}}[B,\Lambda]=S_{\mathrm{cl}}[B]-\frac{\hbar}{2}\ln\det(G_\Lambda/R_0^\Lambda)-\hbar\bigg[\mathbb{H}_0^{\mathrm{sc}}\Big(e^{-\sqrt{\hbar}\,\Gamma_3/6}\Big)-\sum_{k=1}^{+\infty}\hbar^k\kappa_k\bigg].
\end{equation}
Here the quantities $\kappa_k$, which do not depend on the background field, subtract singularities containing infrared divergences due to the absence of background fields in the density. The functional $\Gamma_3$ from \eqref{cubi-b10} is assigned a vertex with three external lines, and the regularized Green's function is assigned a connecting line, according to the rule
\begin{equation}\label{cubi-b16}
\Gamma_3\sim{\centering\adjincludegraphics[width = 1.2 cm, valign=c]{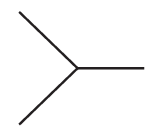}}
,\,\,\,
G_\Lambda\sim{\centering\adjincludegraphics[width = 1.2 cm, valign=c]{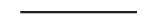}}
.
\end{equation}
The operator $\mathbb{H}_0^{\mathrm{sc}}$, defined on combinations of vertices $\Gamma_3^k$ and possessing linearity, gives zero if the number of external lines is odd, or, if the number of external lines is even, connects all external lines taking into account Wick's theorem, see \cite{Bog-R}, transforming the set of vertices into a sum of diagrams, and then leaves only the strongly connected part. 

As already stated, a feature of the introduced regularization \eqref{cubi-b2} is the preservation of special functional relations, owing to which $W_{\mathrm{q}}^{\mathrm{sc}}[B,\Lambda]$ is a generating functional of strongly connected Green's functions. Thus, when renormalizing the functional \eqref{cubi-b17}, its derivatives are automatically renormalized as well. Taking into account the fact that the regularized connected action $W_{\mathrm{q}}^{\mathrm{c}}[B,\Lambda]$ is constructed according to \eqref{cubi-b17}, renormalization questions need to be resolved only for the second object. In particular, we note that the first functional derivative
\begin{equation*}
\frac{W_{\mathrm{q}}^{\mathrm{sc}}[B,\Lambda]}{\delta B_a(x)}=Q_a[B,\Lambda](x)
\end{equation*}
leads precisely to the density from the regularized (by the same rules) quantum equation of motion $Q_a[\hat{B},\Lambda](x)=0$. Here the background field $\hat{B}_a$ is the corresponding solution and possesses the important property $W_{\mathrm{q}}^{\mathrm{sc}}[\hat{B},\Lambda]=W_{\mathrm{q}}^{\mathrm{c}}[\hat{B},\Lambda]$.

\subsection{Renormalization}
It is known that when using dimensional regularization the six-dimensional cubic model is multiplicatively renormalizable. This fact makes it possible to eliminate the entire set of singularities by multiplying the parameters and fields by auxiliary constants, which in the case of $n$ components can be rewritten as the following replacements of symbols
\begin{equation}\label{cubi-b3}
\delta^{ab}A_0^{\phantom{1}}\to Z^{ab}A_0^{\phantom{1}},\,\,\,
t_i^{a_1\ldots a_i}\to t_{r,i}^{a_1\ldots a_i},
\end{equation}
which are series in the coupling constant $t_3^{abc}$ and logarithmic singularities $1/\varepsilon$, see \cite{cub-b-9}. In the case of the cutoff regularization, however, multiplicative renormalizability of the model has not been proven in the general case, so each order in the coupling constant has to be checked separately. Nevertheless, within scalar models the checks performed earlier have always confirmed the presence of the renormalizability property. Thus, assuming its presence and taking into account the dimensions of the parameters and fields of the theory
\begin{equation}\label{cubi-b8}
[x^\mu]=-1,\,\,\,
[t_3^{abc}]=[\hbar]=0,\,\,\,
[\Lambda]=1,\,\,\,
[t_2^{ab}]=[\varphi_a]=[B_a]=2,\,\,\,
[t_1^a]=4,
\end{equation}
as well as taking into account the appearance of power-law singularities ($\sim,\Lambda^2,\Lambda^4$), the renormalization coefficients should be chosen in the form:

\vspace{2mm}
\noindent-- purely logarithmic:
\begin{align}\label{cubi-b4}
Z^{ab}&=\delta^{ab}+\sum_{k=1}^{+\infty}\hbar^kZ_k^{ab}=
\delta^{ab}+\sum_{k=1}^{+\infty}\sum_{i=0}^k\hbar^kZ_{ki}^{ab}L^i,
\\\label{cubi-b7}
t_{r,3}^{abc}&=t_3^{abc}+\sum_{k=1}^{+\infty}\hbar^kt_{3,k}^{abc}=
t_3^{abc}+\sum_{k=1}^{+\infty}\sum_{i=0}^k\hbar^kt_{3,ki}^{abc}L^i,
\end{align}
\noindent-- with power-law contributions:
\begin{align}\label{cubi-b5}
	t_{r,1}^{a}&=t_1^{a}+\sum_{k=1}^{+\infty}\hbar^kt_{1,k}^{a}=
	t_1^{a}+\sum_{k=1}^{+\infty}\sum_{i=0}^k\sum_{j=0}^2\hbar^kt_{1,kij}^{a}\Lambda^{2j}L^i,
	\\\label{cubi-b6}
	t_{r,2}^{ab}&=t_2^{ab}+\sum_{k=1}^{+\infty}\hbar^kt_{2,k}^{ab}=
	t_2^{ab}+\sum_{k=1}^{+\infty}\sum_{i=0}^k\sum_{j=0}^1\hbar^kt_{2,kij}^{ab}\Lambda^{2j}L^i.
\end{align}
Here $L=\ln(\Lambda/\sigma)$, and the parameter $\sigma>0$ is finite, fixed, and serves to make the argument dimensionless. At the same time, the coefficients $Z^{ab}$ and $t_{r,3}^{abc}$ formally have the same expansion as in the case of dimensional regularization, although with different numerical coefficients. After substituting the renormalization constants, the regularized quantum action \eqref{cubi-b17} is transformed to the form
\begin{multline}\label{cubi-b19}
	W_{\mathrm{ren}}^{\mathrm{sc}}[B,\Lambda]=S_{\mathrm{cl}}[B]+\sum_{i=1}^{+\infty}\hbar^iS_{r,i}[B]-\frac{\hbar}{2}\ln\det(G_\Lambda/R_0^\Lambda)-\\-\hbar\bigg[\mathbb{H}_0^{\mathrm{sc}}\bigg(\exp\Big(-\sum_{i=1}^{+\infty}\hbar^i\Big(\mathrm{X}_i/2+\sqrt{\hbar}\,\Gamma_{r,i}/6\Big)-\sqrt{\hbar}\,\Gamma_3/6\Big)\bigg)-\sum_{i=1}^{+\infty}\hbar^i\hat{\kappa}_i\bigg].
\end{multline}
Here the operation $\mathbb{H}_0^{\mathrm{sc}}$, introduced above, is extended to a larger number of vertices, which are determined by the following relations
\begin{equation}\label{cubi-b24}
S_{r,i}[B]=\int_{\mathbb{R}^6}\mathrm{d}^6x\,
\bigg(
t_{1,i}^aB_a^{\phantom{1}}+\frac{1}{2}
B_a^{\phantom{1}}Z_i^{ab}A_0^{\phantom{1}}B_b^{\phantom{1}}+
\frac{t_{2,i}^{ab}}{2}B_a^{\phantom{1}}B_b^{\phantom{1}}+
\frac{t_{3,i}^{abc}}{6}B_a^{\phantom{1}}B_b^{\phantom{1}}B_c^{\phantom{1}}
\bigg),
\end{equation}
\begin{equation}\label{cubi-b25}
\mathrm{X}_i[\varphi]=\int_{\mathbb{R}^6}\mathrm{d}^6x\,
\bigg(
\varphi_a^{\phantom{1}}Z_i^{ab}A_0^{\Lambda}\varphi_b^{\phantom{1}}+
t_{2,i}^{ab}\varphi_a^{\phantom{1}}\varphi_b^{\phantom{1}}+
t_{3,i}^{abc}B_a^{\phantom{1}}\varphi_b^{\phantom{1}}\varphi_c^{\phantom{1}}
\bigg),
\end{equation}
\begin{equation}\label{cubi-b26}
\Gamma_{r,i}[\varphi]=\int_{\mathbb{R}^6}\mathrm{d}^6x\,t_{3,i}^{abc}\,
\varphi_a^{\phantom{1}}\varphi_b^{\phantom{1}}\varphi_c^{\phantom{1}},
\end{equation}
where $A_0^\Lambda$ is a formal operator such that $A_0^\Lambda(x)R_0^\Lambda(x-y)=\delta(x-y)$. Note that in the calculations it is precisely the operator $A_0^{\phantom{1}}$ that appears, and not $A_0^\Lambda$, nevertheless the auxiliary object is useful and simplifies the calculations, which, as a rule, reduce to symbolic ones. At the same time, the last two functionals have the following diagrammatic representation
\begin{equation}\label{cubi-b27}
\mathrm{X}_i\sim{\centering\adjincludegraphics[width = 1.6 cm, valign=c]{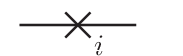}}
,\,\,\,
\Gamma_{r,i}\sim{\centering\adjincludegraphics[width = 1.6 cm, valign=c]{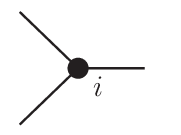}}
.
\end{equation}
The auxiliary quantities $\hat{\kappa}_i$ similarly subtract singularities that do not depend on the background field. After the renormalization process they may differ from the original $\kappa_i$

\subsection{Simplification}\label{sec:upr}
Let us draw attention to several important facts which, under the condition of locality of singular densities, follow from the analysis of the dimensions of the parameters from \eqref{cubi-b8}. First, the linear sum of the coefficients
\begin{equation*}
t_{2,k}^{1,ab}=\sum_{i=1}^k t_{2,ki1}^{ab}L^i,
\end{equation*}
appearing in the general expression \eqref{cubi-b6} with the factor $\Lambda^2$, contains two external indices (they are attached to the background fields) and for this reason is representable as a linear combination, each term of which necessarily contains two symbols from the set
\begin{equation}\label{cubi-y1}
\Big\{t_3^{cde},\{t_{3,j}^{cde}\}_{j=1}^{k-1}\Big\}.
\end{equation}
Moreover, each of the symbols contains one of the external indices. This is due to the fact that only "triple" indices in perturbative expressions are connected with the background fields. In turn, the logarithmic coefficient
\begin{equation*}
t_{2,k}^{0,ab}=\sum_{i=1}^kt_{2,ki0}^{ab}L^i
\end{equation*}
admits an analogous representation. However, here each term in the final expansion necessarily contains one (and only one!) internal symbol from the set
\begin{equation}\label{cubi-y2}
	\Big\{t_2^{ce},\{t_{2,j}^{0,ce}\}_{j=1}^{k-1}\Big\}.
\end{equation}
For completeness, we note that the power-law part $t_{2,k}^{1,ab}$ contains no elements from the set \eqref{cubi-y2} at all. A similar situation also arises with the total coefficients for the linear part of the classical action
\begin{equation*}
t_{1,k}^{j,a}=\sum_{i=1}^k t_{1,kij}^{a}L^i,\,\,\,j=2,1,0.
\end{equation*}
The main structural difference in this case is that each term contains only one symbol from \eqref{cubi-y1} and $2-j$ symbols from the set \eqref{cubi-y2}. For completeness, we note that the triple symbols contain three coefficients from \eqref{cubi-y1} and zero from \eqref{cubi-y2}. Second, it is important to note that in perturbative expansions the symbols from the set \eqref{cubi-y1} necessarily appear in pairs with a symbol from the set \eqref{cubi-y2}. Moreover, the combinations are written out explicitly in the form
\begin{equation}\label{cubi-y3}
	\Big\{t_2^{ce}+t_3^{cde}B_d,\{t_{2,j}^{0,ce}+t_{3,j}^{cde}B_d\}_{j=1}^{k-1}\Big\}.
\end{equation}
This fact follows from the rules of multiplicative renormalization applied to the transformation of the potential $V^{ab}$ in the Laplace operator $M^{ab}$. Since the triple vertex does not depend on $B_a$, and the only source of the background field in perturbative expansions (first and higher loops) is either the regularized Green's function or the countervertex $\mathrm{X}_i$ from \eqref{cubi-b25}, one can assert that the singular parts of the coefficients $t_{2,k}^{0,ab}$, $t_{1,k}^{1,a}$, and $t_{1,k}^{0,a}$ can be uniquely restored from the coefficients $t_{3,k}^{abc}$. Let us propose an explicit procedure.

\vspace{2mm}
Let us first consider $t_{2,k}^{0,ab}$. Suppose that initially the problem was solved for $t^{ab}_2=0$. Next we added to the classical action the mass quadratic part $t_2^{ab}\phi_1\phi_b/2$. Let us restore the first coefficient $t_{2,1}^{0,ab}$, having the renormalization coefficient $t_{3,1}^{abc}$ for the triple symbol. To this end, we note that in the renormalization process the term $t_{3,10}^{abc}$, which does not depend on $L$, is arbitrary. We remove it from $t_{3,1}^{abc}$, and call the remaining part the truncated coefficient $t_{c,3,1}^{abc}$. Taking into account the construction features and the dimension analysis, such a coefficient can be represented in the form
\begin{equation}\label{cubi-b131}
t_{c,3,1}^{abc}=C^{a_1a_2,b_1b_2,c_1c_2}_{3,1}t_3^{a_1a_2a}t_3^{b_1b_2b}t_3^{c_1c_2c}.
\end{equation}
Then, taking into account the combinations \eqref{cubi-y3}, we obtain the following answer
\begin{equation*}
t_{2,1}^{0,ab}=\frac{1}{3}C^{a_1a_2,b_1b_2,c_1c_2}_{3,1}\Big(
t_3^{a_1a_2a}t_3^{b_1b_2b}t_2^{c_1c_2}+
t_3^{a_1a_2a}t_2^{b_1b_2}t_3^{c_1c_2b}+
t_2^{a_1a_2}t_3^{b_1b_2b}t_3^{c_1c_2a}
\Big)+\hat{t}_{2,1}^{ab},
\end{equation*}
where $\hat{t}_{2,1}^{ab}$ is a free term. Also, in the calculation, the numerical factors with which the quadratic ($1/2$) and cubic ($1/3!$) terms enter the classical action \eqref{cubi-b1} were taken into account. Let us next perform the inductive step. Suppose that we already know the renormalization coefficients $t_{2,j}^{0,ab}$ up to $j=k-1$ inclusive. Let us present the procedure for restoring $t_{2,k}^{0,ab}$. To this end, we remove from $t_{3,k}^{abc}$ the free term $t_{3,k0}^{abc}$, and, taking into account the general construction rules, represent the truncated part uniquely in the form
\begin{equation*}
t_{c,3,k}^{abc}=\sum_{i\geqslant j\geqslant n=0}^{i=k-1}C^{a_1a_2,b_1b_2,c_1c_2}_{3,k,ijn}t_{3,i}^{a_1a_2a}t_{3,j}^{b_1b_2b}t_{3,n}^{c_1c_2c},
\end{equation*}
where for convenience the notation $t_{3,0}^{abc}\equiv t_3^{abc}$ was used. Then the coefficient $t_{2,k}^{0,ab}$ takes the form
\begin{equation}\label{cubi-b14}
t_{2,k}^{0,ab}=\frac{1}{3}\sum_{i\geqslant j\geqslant n=0}^{i=k-1}C^{a_1a_2,b_1b_2,c_1c_2}_{3,k,ijn}\Big(
t_{3,i}^{a_1a_2a}t_{3,j}^{b_1b_2b}t_{2,n}^{c_1c_2}+
t_{3,i}^{a_1a_2a}t_{2,j}^{b_1b_2}t_{3,n}^{c_1c_2b}+
t_{2,i}^{a_1a_2}t_{3,j}^{b_1b_2b}t_{3,n}^{c_1c_2a}
\Big)+\hat{t}_{2,k}^{ab},
\end{equation}
where for convenience the notation $t_{2,0}^{ab}\equiv t_2^{ab}$ was also used. Here the symbol $\hat{t}_{2,k}^{ab}$ is a free term. Next, we note that from the dimension analysis it follows that the triple symbols do not depend in any way on the logarithmic parts of the double symbols, therefore the procedure is nonrecurrent. Similarly, bypassing the recurrent procedure, one can restore the logarithmic part for the linear coefficient. We present the answer in the form
\begin{equation}\label{cubi-b15}
	t_{1,k}^{0,a}=\frac{1}{3!}\sum_{i\geqslant j\geqslant n=0}^{i=k-1}C^{a_1a_2,b_1b_2,c_1c_2}_{3,k,ijn}\Big(
	t_{2,i}^{a_1a_2}t_{3,j}^{b_1b_2a}t_{2,n}^{c_1c_2}+
	t_{3,i}^{a_1a_2a}t_{2,j}^{b_1b_2}t_{2,n}^{c_1c_2}+
	t_{2,i}^{a_1a_2}t_{2,j}^{b_1b_2}t_{3,n}^{c_1c_2a}
	\Big)+\hat{t}_{1,k}^{a},
\end{equation}
where the symbol $\hat{t}_{1,k}^{a}$ is free with respect to the regularizing parameter $\Lambda$. In turn, the power-law part $\sim\Lambda^2$ from $t_{2,k}^{ab}$ allows one to restore the power contribution to $t_{1,k}^{a}$. Moreover, the procedure is also nonrecurrent. To write the formula, we first note that the coefficient $t_{2,k}^{1,ab}$ can be represented in the form
\begin{equation*}
t_{2,k}^{1,ab}=\sum_{i\geqslant j=0}^{i=k-1}K^{a_1a_2,b_1b_2}_{2,k,ij}t_{3,i}^{a_1a_2a}t_{3,j}^{b_1b_2b}.
\end{equation*}
Next, performing the substitutions, we obtain the answer
\begin{equation}\label{cubi-b33}
t_{1,k}^{1,a}=\frac{1}{2}\sum_{i\geqslant j=0}^{i=k-1}K^{a_1a_2,b_1b_2}_{2,k,ij}\Big(
t_{3,i}^{a_1a_2a}t_{2,j}^{b_1b_2}+
t_{2,i}^{a_1a_2}t_{3,j}^{b_1b_2a}
\Big).
\end{equation}
Note that this part is restored uniquely, since the additional shift by a constant that can be made at each step of the renormalization process is, by construction, see \eqref{cubi-b5} and \eqref{cubi-b6}, contained in the terms $t_{2,k00}$ and was taken into account at the stage of restoring \eqref{cubi-b14} and \eqref{cubi-b15}. Thus, when searching for the renormalization coefficients for \eqref{cubi-b19}, one can from the very beginning choose $t_2^{ab}=0$, and then, if necessary, generalize the result. At the same time, it is important to note that, although the renormalization procedure is recurrent, mixing does not occur in the indicated coefficients, since the $\Lambda^2$-part of the symbol $t_{r,2}^{ab}$ does not depend on the corresponding $L$-part. Therefore, even if the $\Lambda^2$-part of $t_{r,2}^{ab}$ leaves some "mark" in the coefficient $t_{r,3}^{abc}$, which is possible in the general case, the $L$-part of the symbol $t_{r,2}^{ab}$ is definitely not present in it. At the same time, the symbol $t_{r,1}^{a}$ does not arise in diagrams in principle, which is a consequence of working with the strongly connected part of the action, see \eqref{cubi-b17}.

\vspace{2mm}
\noindent\textbf{New condition.} Henceforth we assume $t_2^{ab}=0$. Restoration can be performed according to formulas \eqref{cubi-b14}, \eqref{cubi-b15}, and \eqref{cubi-b33}.

\subsection{What do we calculate?}
To formulate the problems, let us define several auxiliary functionals denoting individual parts of the classical action \eqref{cubi-b1},
\begin{equation}\label{cubi-b34}
S_{0,ab}[B]=\int_{\mathbb{R}^6}\mathrm{d}^6x\,B_{a}A_0 B_{b},\,\,\,
S_{a_1\ldots a_k}[B]=\int_{\mathbb{R}^6}\mathrm{d}^6x\,B_{a_1}\cdot\ldots\cdot B_{a_k},
\end{equation}
where $k\in\{1,2,3\}$. We also introduce a special equality sign $\stackrel{\mathrm{s.p.}}{=}$ for singular components. It shows that both sides contain identical singularities with respect to the regularizing parameter $\Lambda$, while the finite parts and the "small" corrections may differ. For example, $L\stackrel{\mathrm{s.p.}}{=}L+1-1/\Lambda$. Next, we note that the assumption of locality of singular contributions means that in each order in Planck's constant for the quantum action \eqref{cubi-b19} one can choose renormalization coefficients such that the singularities cancel. For clarity, we write out the first three relations
\begin{align}\label{cubi-b30}
t_{1,1}^aS_{a}+
\frac{Z_1^{ab}}{2}S_{0,ab}+
\frac{t_{2,1}^{ab}}{2}S_{ab}+
\frac{t_{3,1}^{abc}}{6}S_{abc}&\stackrel{\mathrm{s.p.}}{=}\frac{1}{2}\ln\det(G_\Lambda/R_0^\Lambda),
\\\label{cubi-b31}
t_{1,2}^aS_{a}+
\frac{Z_2^{ab}}{2}S_{0,ab}+
\frac{t_{2,2}^{ab}}{2}S_{ab}+
\frac{t_{3,2}^{abc}}{6}S_{abc}&\stackrel{\mathrm{s.p.}}{=}\frac{1}{12}\mathrm{d}_1-\frac{1}{2}\mathrm{cd}_1+\hat{\kappa}_1,
\\\label{cubi-b32}
t_{1,3}^aS_{a}+
\frac{Z_3^{ab}}{2}S_{0,ab}+
\frac{t_{2,3}^{ab}}{2}S_{ab}+
\frac{t_{3,3}^{abc}}{6}S_{abc}&\stackrel{\mathrm{s.p.}}{=}\frac{1}{16}\mathrm{d}_2+\frac{1}{24}\mathrm{d}_3-\frac{1}{4}\mathrm{cd}_2+\frac{1}{4}\mathrm{cd}_3-\frac{1}{2}\mathrm{cd}_4+\frac{1}{6}\mathrm{cd}_5+\hat{\kappa}_2.
\end{align}
Here the left-hand sides depend only on the background field, with arguments omitted for convenience. The diagrams and counterdiagrams on the right-hand side, taking into account the diagram technique elements \eqref{cubi-b16} and \eqref{cubi-b27}, are equal to

\begin{equation}\label{cubi-b28}
\mathrm{d}_1=\raisebox{+1pt}{\adjincludegraphics[width = 1.3 cm, valign=c]{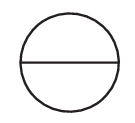}},\,\,\,
\mathrm{d}_2={\adjincludegraphics[width = 1 cm, valign=c]{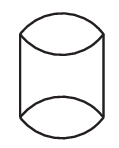}},\,\,\,
\mathrm{d}_3=\raisebox{+2pt}{\adjincludegraphics[width = 1.45 cm, valign=c]{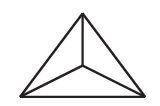}},
\end{equation}
\begin{equation}\label{cubi-b29}
\mathrm{cd}_1={\adjincludegraphics[width = 1.45 cm, valign=c]{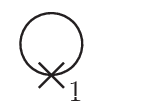}}\hspace{-16pt},\,\,\,
\mathrm{cd}_2=\raisebox{-1.5pt}{\adjincludegraphics[width = 1.6 cm, valign=c]{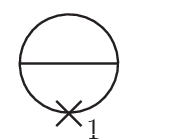}}
\hspace{-10pt},\,\,\,
\mathrm{cd}_3=\raisebox{+4pt}{\adjincludegraphics[width = 1.4 cm, valign=c]{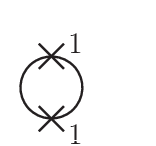}}
\hspace{-14pt},\,\,\,
\mathrm{cd}_4={\adjincludegraphics[width = 1.5 cm, valign=c]{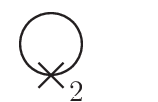}}
\hspace{-16pt},\,\,\,
\mathrm{cd}_5={\adjincludegraphics[width = 2 cm, valign=c]{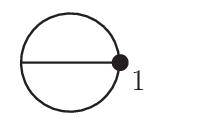}}
\hspace{-17pt}.
\end{equation}
The main problems can be formulated in two parts. First, it is necessary to prove that the singular components of the right-hand sides of the supposed equalities \eqref{cubi-b30}, \eqref{cubi-b31}, and \eqref{cubi-b32} are a linear combination of the functionals \eqref{cubi-b34}. This fact will guarantee the correct formulation of the problem and, in particular, of the indicated linear equations. Second, it is necessary to find the explicit form of the coefficients from the left-hand sides of equalities \eqref{cubi-b30} and \eqref{cubi-b31}, as well as the leading and subleading singularities for the coefficients from \eqref{cubi-b32}. An important stage is also the calculation of the coefficients of the renormalization group functions and comparison with previously known results.

\section{Results}
\label{cub:sec:res}

\subsection{Symbols and their combinations}
The presence of the symbols $t_i^{a_1\ldots a_i}$ in the classical action \eqref{cubi-b1} leads to very cumbersome expressions already at the level of the second quantum correction, so it is expedient to introduce an auxiliary diagram technique. Taking into account that only $t_3^{abc}$ participates in the strongly connected action, since $t_1^{a}$ does not enter it, and $t_2^{ab}=0$ without loss of generality, it is necessary to define one vertex and one connecting line
\begin{equation}\label{cubi-r1}
t_3^{abc}\sim
	{\adjincludegraphics[width = 1.5 cm, valign=c]{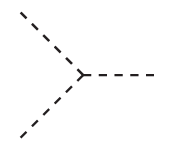}},\,\,\,
\delta^{ab}\sim \raisebox{+1pt}{\adjincludegraphics[width = 1 cm, valign=c]{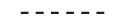}}.
\end{equation}
Here the indices on the right-hand side are omitted and can be restored by arranging them in an arbitrary order, since the symbols are fully symmetric. Next we define an additional set of diagrams depending on the number of external lines.

\vspace{-15pt}
\begin{flalign}\label{cubi-r2}
&\mbox{\textbf{1 line:}}\,\,\,\,\,\,\,\,\,\,\,\,\,\hspace{1pt}
\mathrm{v}_{1}^a\sim\raisebox{+1pt}{\adjincludegraphics[width = 1.5 cm, valign=c]{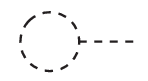}},\,\,\,
\mathrm{v}_{2}^a\sim\raisebox{+1pt}{\adjincludegraphics[width = 1.5 cm, valign=c]{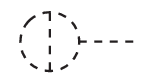}}.&&
\end{flalign}
\vspace{-20pt}
\begin{flalign}\label{cubi-r3}
&\mbox{\textbf{2 lines:}}\,\,\,\,\,\,\,\,\,\,\,
\mathrm{u}_{1}^{ab}\sim\raisebox{+1pt}{\adjincludegraphics[width = 2.1 cm, valign=c]{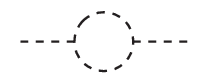}},\,\,\,
\mathrm{u}_{2}^{ab}\sim\raisebox{+2pt}{\adjincludegraphics[rotate=-90, width = 1.45 cm, valign=c]{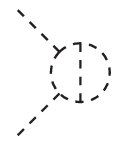}},\,\,\,
\mathrm{u}_{3}^{ab}\sim\raisebox{+1pt}{\adjincludegraphics[width = 2.1 cm, valign=c]{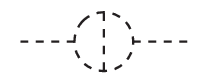}}.&&
\end{flalign}

\vspace{-20pt}
\begin{flalign}\label{cubi-r4}
&\mbox{\textbf{3 lines:}}\,\,\,\,\,\,\,\,
\mathrm{w}_{1}^{abc}\sim\raisebox{+1pt}{\adjincludegraphics[width = 1.85 cm, valign=c]{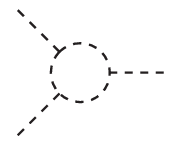}},\,\,\,
\mathrm{w}_{2}^{ab,c}\sim\raisebox{+1pt}{\adjincludegraphics[width = 2.6 cm, valign=c]{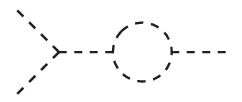}},\,\,\,
\mathrm{w}_{3}^{ab,c}\sim\raisebox{+1pt}{\adjincludegraphics[width = 1.85 cm, valign=c]{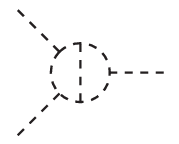}},&&
\end{flalign}
\vspace{-30pt}
\begin{flalign}
&\hspace{120pt}\mathrm{w}_{4}^{ab,c}\sim\raisebox{+5pt}{\adjincludegraphics[rotate=-90, width = 1.5 cm, valign=c]{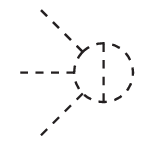}},\,\,\,
\mathrm{w}_{5}^{abc}\sim\raisebox{+1pt}{\adjincludegraphics[width = 1.35 cm, valign=c]{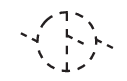}}.&&
\end{flalign}
Here all symbols with two lines, as well as $\mathrm{w}_{1}^{abc}$ and $\mathrm{w}_{5}^{abc}$, are fully symmetric. In the symbols $\mathrm{w}_{2}^{ab,c}$ and $\mathrm{w}_{3}^{ab,c}$, the first two indices "$ab$" denote the two left lines, and there is symmetry in them, while the third index "$c$" corresponds to the right line. In the symbol $\mathrm{w}_{4}^{ab,c}$, the first two indices denote the side lines, and there is also symmetry in them, while the third index is assigned to the central (middle) line. Additionally, we introduce the symmetrization operation $\mathrm{s}$, which maps a symbol with $k$ indices into the sum of symbols taking into account all possible permutations of the group of marked (dotted) indices, and then divides the resulting combination by the number of such dots. If all indices are involved in the averaging, the notation of dots is omitted. For example, the following equalities hold
\begin{equation*}
\mathrm{s}(\mathrm{u}_{1}^{\phantom{1}})^{ab}=(\mathrm{u}_{1}^{ab}+\mathrm{u}_{1}^{ba})/2=\mathrm{u}_{1}^{ab},\,\,\,\mathrm{s}(\mathrm{w}_{1}^{\phantom{1}})^{abc}=\mathrm{w}_{1}^{abc},
\end{equation*}
\begin{equation}\label{cubi-r5}
	\mathrm{s}(\mathrm{w}_{i}^{\phantom{1}})^{abc}=(\mathrm{w}_{i}^{ab,c}+\mathrm{w}_{i}^{cb,a}+\mathrm{w}_{i}^{ca,b})/3\,\,\,\mbox{for}\,\,\,i=2,3,4,
\end{equation}
where the original symmetry properties were used. As already noted, the symmetrization operation $\mathrm{s}$ can be applied to part of the indices, which are marked by dots. For example, the formula $\mathrm{s}(\mathrm{u}_1^{a\cdot}\mathrm{u}_2^{b\cdot})^{ce}=(\mathrm{u}_1^{ac}\mathrm{u}_2^{be}+\mathrm{u}_1^{ae}\mathrm{u}_2^{bc})/2$ is valid, where symmetrization over the second index was used.

\subsection{Auxiliary functionals}
Let us list the main functionals in terms of which it is convenient to present the calculation results. They depend only on the deformed function \eqref{cubi-b21}, which is specified by the kernel of the averaging operator from \eqref{cubi-b11}. Note that in the general case such objects cannot be expressed in elementary functions, so for each fixed kernel they must be found separately, as a rule numerically. The functionals are given by the following equalities:
\begin{flalign}
	\label{cubi-r17}
	&\frac{\alpha_0}{(4\pi)^3}=R_0^{1}(0),&&
\end{flalign}
\vspace{-10pt}
\begin{flalign}
		\label{cubi-a4}
		&\frac{\alpha_1}{(4\pi)^6}=
		\int_{\mathbb{R}^6}\mathrm{d}^6x\,
		R_0^1(x)\bigg[\frac{1}{16\pi^3|x|^2}+
		\int_{\mathbb{R}^6}\mathrm{d}^6y\,\Big(R_0^1(x-y)R_0^1(y)-R_0^{\phantom{1}}(x-y)R_0^{\phantom{1}}(y)\Big)\bigg]^2,&&
\end{flalign}
\vspace{-10pt}
\begin{flalign}
		\label{cubi-a5}
		&	\frac{\alpha_2}{(4\pi)^6}=
		\int_{\mathbb{R}^6}\mathrm{d}^6x\,
		\Big(R_0^1(x)\Big)^2\bigg[\frac{1}{16\pi^3|x|^2}+
		\int_{\mathbb{R}^6}\mathrm{d}^6y\,\Big(R_0^1(x-y)R_0^1(y)-R_0^{\phantom{1}}(x-y)R_0^{\phantom{1}}(y)\Big)\bigg],&&
\end{flalign}
\vspace{-10pt}
\begin{flalign}
		\label{cubi-a6}
		&\frac{\alpha_3}{(4\pi)^3}=
		\int_{\mathbb{R}^6}\mathrm{d}^6x\,
		\Big(R_0^1(x)\Big)^2,&&
\end{flalign}
\vspace{-10pt}
\begin{flalign}
	\label{cubi-r18}
	&\frac{\alpha_4}{(4\pi)^6}=\lim_{\gamma\to+\infty}\int_{\mathrm{B}_\gamma}\mathrm{d}^6x\,
	\Big(R_0^1(x)\Big)^2\times\\\nonumber&\hspace{65pt}\times\bigg[
	\int_{\mathrm{B}_\gamma}\mathrm{d}^6y\int_{\mathrm{B}_\gamma}\mathrm{d}^6z\,\Big(R_0^1(x-y)R_0^1(y-z)R_0^1(z)-R_0^{\phantom{1}}(x-y)R_0^{\phantom{1}}(y-z)R_0^{\phantom{1}}(z)\Big)\bigg],&&
\end{flalign}
\vspace{-10pt}
\begin{flalign}
	\label{cubi-r19}
	&\frac{\alpha_5+1/4}{(4\pi)^3}=\int_{\mathbb{R}^6}\mathrm{d}^6x\int_{\mathbb{R}^6}\mathrm{d}^6y\,R_0^1(x)
	\Big(R_0^1(x-y)R_0^1(y)-R_0^{\phantom{1}}(x-y)R_0^{\phantom{1}}(y)\Big)+\int_{\mathrm{B}_1}\mathrm{d}^6x\,R_0^1(x)\frac{|x|^{-2}}{16\pi^3},&&
\end{flalign}
\vspace{-10pt}
\begin{flalign}
	\label{cubi-r20}
	&\frac{\alpha_6}{(4\pi)^3}=\int_{\mathrm{B}_1}\mathrm{d}^6x\,\Big(R_0^1(x)\Big)^2|x|^2,&&
\end{flalign}
\vspace{-10pt}
\begin{flalign}
	\label{cubi-r23}
	&\frac{\alpha_7+1}{(4\pi)^3}=-\int_{\mathbb{R}^6}\mathrm{d}^6x\,\Big(R_0^1(x)\Big)^2\ln(|x|),&&
\end{flalign}
\vspace{-10pt}
\begin{flalign}
	\label{cubi-r21}
	&\alpha_8=\int_{\mathbb{R}^6}\mathrm{d}^6x\,\Big(R_0^1(x)-R_0^{\phantom{1}}(x)\Big).&&
\end{flalign}

\subsection{The main statement}

\begin{theorem}\label{cubbi-t1}
Taking into account all of the above, equations \eqref{cubi-b30}--\eqref{cubi-b32} for determining the coefficients of the renormalization constants of the first three quantum corrections are well-posed in the sense that the right-hand sides contain no nonlocal contributions with singular coefficients, and the local singular parts can be expressed as a linear combination of the terms from the left-hand side of the equations. At the same time, explicit expressions for the coefficients from the first two orders and some properties of the coefficients from the third order can be described in the form of the following three points.

\vspace{2mm}
\noindent\textbf{1) One-loop coefficients.} Let $\hat{z}^{ab}_{1}$ and $\hat{z}^{abc}_{3,1}$ be fully symmetric symbols with real and $\Lambda$-independent coefficients, then the equalities hold
\begin{equation*}
Z_{1}^{ab}=-\frac{\mathrm{u}_1^{ab}L}{6(4\pi)^3}+\hat{z}^{ab}_{1},\,\,\,
t_{1,1}^a=-\frac{\mathrm{v}_1^a\Lambda^4\alpha_0}{2(4\pi)^3},\,\,\,
t_{2,1}^{ab}=\frac{\mathrm{u}_1^{ab}\Lambda^2\alpha_3}{2(4\pi)^3},\,\,\,
t_{3,1}^{abc}=-\frac{\mathrm{w}_1^{abc}L}{(4\pi)^3}+\hat{z}^{abc}_{3,1}.
\end{equation*}
\noindent\textbf{2) Two-loop coefficients.} Let $\check{Z}_{3,i}^{abc}=t_{3,i}^{abc}-Z_i^{ae}t_3^{ebc}$ and $\check{z}_{3,i}^{abc}=\hat{z}_{3,i}^{abc}-\hat{z}_i^{ae}t_3^{ebc}$, and also let $\hat{z}^{ab}_{2}$ and $\hat{z}^{abc}_{3,2}$ be fully symmetric symbols with real and $\Lambda$-independent components, then the second renormalization coefficients are expressed by the equalities
\begin{flalign*}
&Z_{2}^{ab}=-\frac{1}{3(4\pi)^3}\Big(
\big[\mathrm{s}(\check{Z}_{3,1}^{ce\cdot}t_3^{ce\cdot})^{ab}\big](L+\alpha_6/4)
-2L\alpha_8\big[t_{2,1}^{ce}t_3^{eda}t_3^{dcb}\big]/\Lambda^2-
\big[\mathrm{s}(\check{z}_{3,1}^{ce\cdot}t_3^{ce\cdot})^{ab}\big]\alpha_6/4
\Big)
\\&\hspace{130pt}+\frac{\mathrm{u}_2^{ab}\big(L^2+L(11/6+\alpha_6/2-12\alpha_3\alpha_8)\big)}{36(4\pi)^6}
-\frac{\mathrm{u}_3^{ab}\big(2L^2+L(1+4\alpha_5)\big)}{12(4\pi)^6}+\hat{z}^{ab}_{2},&&
\end{flalign*}
\vspace{-15pt}
\begin{flalign*}
&t_{1,2}^a=\frac{\Lambda^2}{2(4\pi)^3}\Big(-\alpha_0\Lambda^2\big[\check{Z}_{3,1}^{bba}\big]+\alpha_3\big[t_{2,1}^{bc}t_3^{abc}\big]\Big)-\frac{\mathrm{v}_2^{a}\Lambda^4\alpha_2}{4(4\pi)^6},&&
\end{flalign*}
\vspace{-15pt}
\begin{flalign*}
&t_{2,2}^{ab}=\frac{1}{(4\pi)^3}\Big(\big[\mathrm{s}(\check{Z}_{3,1}^{ce\cdot}t_3^{ce\cdot})^{ab}\big]\Lambda^2\alpha_3-\big[t_{2,1}^{ce}t_3^{eda}t_3^{dcb}\big](L+\alpha_5)\Big)
+\frac{\mathrm{u}_2^{ab}\Lambda^2(L\alpha_3+\alpha_4+\alpha_7)}{2(4\pi)^6}
+\frac{\mathrm{u}_3^{ab}\Lambda^2\alpha_1}{2(4\pi)^6},&&
\end{flalign*}
\vspace{-15pt}
\begin{flalign*}
&t_{3,2}^{abc}=\frac{3}{(4\pi)^3}\Big(-
\big[\mathrm{s}(\check{Z}_{3,1}^{ed\cdot}t_3^{dg\cdot}t_3^{ge\cdot})^{abc}\big](L+\alpha_5)+4L\alpha_8\big[\mathrm{s}(t_{2,1}^{eh}t_3^{hd\cdot}t_3^{dg\cdot}t_3^{ge\cdot})^{abc}\big]/\Lambda^2+
\big[\mathrm{s}(\check{z}_{3,1}^{ed\cdot}t_3^{dg\cdot}t_3^{ge\cdot})^{abc}\big]\alpha_5
\Big)\\&\hspace{33pt}
-\frac{3\mathrm{s}(\mathrm{w}_3)^{abc}\big(L^2+L(1/2+2\alpha_5)\big)}{2(4\pi)^6}
+\frac{\mathrm{s}(\mathrm{w}_4)^{abc}\big(L^2+L(4/3+\alpha_6/2-24\alpha_3\alpha_8)\big)}{4(4\pi)^6}
-\frac{\mathrm{w}^{abc}_5L}{2(4\pi)^6}+\hat{z}^{abc}_{3,2}.&&
\end{flalign*}
Note that in the symbols $Z_{2}^{ab}$ and $t_{3,2}^{abc}$ the last terms in the parentheses subtract the constant ($\sim\Lambda^0L^0$) contributions from the first part. At the same time, the total constant contribution, which does not depend on $\Lambda$ and $L$, is equal to either $\hat{z}^{ab}_{2}$ or $\hat{z}^{abc}_{3,2}$. Let us draw attention to the fact that all coefficients are in fact functions depending on the symbols $t_3^{abc}$, $\check{Z}_{3,1}^{abc}$, and $t_{2,1}^{ab}$, as well as on the auxiliary free parameters $\check{z}^{abc}_{3,1}$, $\hat{z}^{ab}_{2}$, and $\hat{z}^{abc}_{3,2}$.

\vspace{2mm}
\noindent\textbf{3) Three-loop coefficients.} Let us denote by a dot the partial derivative $\partial_L$. Next we define an auxiliary operator "$\mathrm{r}$" acting on the constituent parts of the two-loop renormalization coefficients from the second point of the theorem as follows:

\vspace{2mm}
-- the symbol $t_3^{abc}$, all indices of which are internal, then
\begin{equation*}
\mathrm{r}(t_3^{abc})=\dot{t}_{3,1}^{abc}-3\hspace{1pt}
\mathrm{s}(t_3^{e\cdot\cdot}\dot{Z}_1^{e\cdot})^{abc}/2;
\end{equation*}

-- the symbol $t_3^{abc}$, where only "$a,b$" are internal, then
\begin{equation*}
\mathrm{r}(t_3^{abc})=\dot{t}_{3,1}^{abc}-
\mathrm{s}(t_3^{e\cdot\cdot}\dot{Z}_1^{e\cdot})^{abc};
\end{equation*}

-- the symbol $t_{2,1}^{ab}$, then
\begin{equation*}
\mathrm{r}(t_{2,1}^{ab})=\dot{t}_{2,2}^{ab}-\mathrm{s}(t_{2,1}^{e\cdot}\dot{Z}_1^{e\cdot})^{ab};
\end{equation*}

-- the symbol $\check{Z}_{3,1}^{abc}$, where only "$a,b$" are internal, then
\begin{equation*}
\mathrm{r}(\check{Z}_{3,1}^{abc})=\dot{\check{Z}}_{3,2}^{abc}-\mathrm{s}(t_{3,1}^{e\cdot c}\dot{Z}_1^{e\cdot})^{ab}+\mathrm{s}(Z_{1}^{e\cdot}\dot{Z}_1^{e\cdot})^{ag}t^{gbc}_3-
Z_{1}^{ae}\dot{\check{Z}}_{3,1}^{ebc};
\end{equation*}

-- the symbols $\check{z}_{3,1}^{abc}$, $\hat{z}^{ab}_{2}$, and $\hat{z}^{abc}_{3,2}$ are set to zero.

\vspace{2mm}
\noindent Then the singularities in the three-loop coefficients proportional to $L^{k}$, $\Lambda^{2}L^{k-1}$, and $\Lambda^{4}L^{k-1}$ for $k=2,3$ are uniquely determined from the two-loop coefficients by the equalities
\begin{equation*}
\dot{Z}_3^{ab}\stackrel{\mathrm{s.p.}}{=}\mathrm{r}(Z_2^{ab}),\,\,\,
\dot{t}_{1,3}^{a}\stackrel{\mathrm{s.p.}}{=}\mathrm{r}(t_{1,2}^{a}),\,\,\,
\dot{t}_{2,3}^{ab}\stackrel{\mathrm{s.p.}}{=}\mathrm{r}(t_{2,2}^{ab}),\,\,\,
\dot{t}_{3,3}^{abc}\stackrel{\mathrm{s.p.}}{=}\mathrm{r}(t_{3,2}^{abc}).
\end{equation*}

\end{theorem}

\subsection{Corollaries of the theorem}\label{sec:cub:cor}

\noindent\textbf{Corollary 1.} Suppose that the free one-loop coefficients are chosen in such a special form that $\hat{z}_1^{ab}=\tilde{z}_1\mathrm{u}_1^{ab}/(4\pi)^3$ and $\hat{z}_{3,1}^{abc}=\tilde{z}_{3,1}\mathrm{w}_1^{abc}/(4\pi)^3$, where $\tilde{z}_1,\tilde{z}_{3,1}\in\mathbb{R}$ are new free parameters. Then the two-loop coefficients take the form
\begin{flalign*}
&
Z_{2}^{ab}=\bigg(-\frac{L^2}{36}+\frac{L(11+72\tilde{z}_{1})}{216}\bigg)\frac{\mathrm{u}_2^{ab}}{(4\pi)^6}+\bigg(\frac{L^2}{6}
+\frac{L(-1-4\alpha_5+\alpha_6-4\tilde{z}_{3,1})}{12}\bigg)\frac{\mathrm{u}_3^{ab}}{(4\pi)^6}+\hat{z}^{ab}_{2},
&&
\end{flalign*}
\vspace{-15pt}
\begin{flalign*}
	&
t_{1,2}^a=\Lambda^4\bigg(\frac{5L\alpha_0}{12}+\frac{\alpha_3^2-\alpha_2^{\phantom{1}}-2\alpha_0^{\phantom{1}}(\tilde{z}_{3,1}-\tilde{z}_1)}{4}\bigg)\frac{\mathrm{v}_2^{a}}{(4\pi)^6},
	&&
\end{flalign*}
\vspace{-15pt}
\begin{flalign*}
	&
t_{2,2}^{ab}=\Lambda^2\bigg(\frac{L\alpha_3}{6}+\frac{\alpha_4-\alpha_5+\alpha_7-2\alpha_3\tilde{z}_1}{2}\bigg)\frac{\mathrm{u}_2^{ab}}{(4\pi)^6}+\Lambda^2\bigg(-L\alpha_3+\frac{\alpha_1}{2}+\alpha_3\tilde{z}_{3,1}\bigg)\frac{\mathrm{u}_3^{ab}}{(4\pi)^6},	
	&&
\end{flalign*}
\vspace{-15pt}
\begin{flalign*}
	&
t_{3,2}^{abc}=\bigg(\frac{3L^2}{2}-\frac{L(3+12\tilde{z}_{3,1})}{4}\bigg)\frac{\mathrm{s}(\mathrm{w}_3)^{abc}}{(4\pi)^6}-\bigg(\frac{L^2}{4}-
\frac{L(8-12\alpha_5+3\alpha_6+72\tilde{z}_{1})}{24}\bigg)\frac{\mathrm{s}(\mathrm{w}_4)^{abc}}{(4\pi)^6}-\frac{L\mathrm{w}^{abc}_5}{2(4\pi)^6}+\hat{z}^{abc}_{3,2}.	
	&&
\end{flalign*}
\noindent\textbf{Corollary 2.} Let the assumptions of Corollary 1 hold. Let also a common factor $g$, which will henceforth be called the coupling constant, be extracted from the symbol $t_3^{abc}$. Moreover, the equality $t_3^{abc}=g\tilde{t}_3^{abc}$ holds, where $\tilde{t}_3^{abc}$ is a new fully symmetric symbol that satisfies the set of relations of the form
\begin{equation}\label{cubi-r36}
gt_1^a=\mathrm{v}_1^a,\,\,\,
\mathrm{u}_1^{ab}=\tilde{\alpha}g^2\delta^{ab},\,\,\,
\mathrm{w}_1^{abc}=\tilde{\beta}g^3\tilde{t}_3^{abc},\,\,\,
\mathrm{w}_5^{abc}=\tilde{\gamma}g^5\tilde{t}_3^{abc},
\end{equation}
where $\tilde{\alpha}, \tilde{\beta}, \tilde{\gamma}\in\mathbb{R}$. Such a variant was used, for example, in the works \cite{cub-b-13,cub-b-9}. In this case, the remaining combinations of the structure constants, see the beginning of Section \eqref{cub:sec:res}, are expressed by the equalities
\begin{equation}\label{cubi-r31}
\mathrm{v}_2^a=\tilde{\alpha}g^2\mathrm{v}_1^a=\tilde{\alpha}g^3 t_1^a,\,\,\,\mathrm{u}_2^{ab}=\tilde{\alpha}^2g^4\delta^{ab},\,\,\,
\mathrm{u}_3^{ab}=\tilde{\alpha}\tilde{\beta}g^4\delta^{ab},\,\,\,
\mathrm{w}_3^{abc}=\tilde{\beta}^2g^5 \tilde{t}_3^{abc},\,\,\,
\mathrm{w}_4^{abc}=\tilde{\alpha}\tilde{\beta}g^5\tilde{t}_3^{abc}.
\end{equation}
Let, in addition, the free coefficients $\hat{z}^{ab}_{2}$ and $\hat{z}^{abc}_{3,2}$ be representable in the factorized form $\tilde{z}_{2}^{\phantom{1}}g^4\delta^{ab}/(4\pi)^6$ and $\tilde{z}_{3,2}^{\phantom{1}}g^5\tilde{t}_3^{abc}/(4\pi)^6$, where $\tilde{z}_2,\tilde{z}_{3,2}\in\mathbb{R}$ are new free parameters, then in the first two corrections a transition to new renormalization coefficients $\tilde{Z}_i$ and $\tilde{t}_{k,i}$ is allowed, which contain no indices and are related to the previous coefficients by the following relations
\begin{equation*}
Z_i^{ab}=g^{2i}\tilde{Z}_i^{\phantom{1}}\delta^{ab},\,\,\,
t_{1,i}^{a}=g^{2i-1}\tilde{t}_{1,i}^{\phantom{1}}t_{1}^{a},\,\,\,
t_{2,i}^{ab}=g^{2i}\tilde{t}_{2,i}^{\phantom{1}}\delta^{ab},\,\,\,
t_{3,i}^{abc}=g^{2i+1}t_{3,i}^{\phantom{1}}\tilde{t}_{3}^{abc}.
\end{equation*}
For $i=1,2$ the answers are obtained by direct substitution of the relations for the symbols \eqref{cubi-r36} and \eqref{cubi-r31} into the formulas from Corollary 1 and the first part of Theorem \ref{cubbi-t1}. At the same time, the derivatives for the three-loop coefficients cease to be cumbersome and also admit the following representations:

\begin{flalign*}
&\dot{\tilde{Z}}_{3}\stackrel{\mathrm{s.p.}}{=}-\hspace{1pt}\frac{2L^2\tilde{\alpha}}{3(4\pi)^9}\bigg[\tilde{\beta}^2-\frac{3\tilde{\alpha}\tilde{\beta}}{8}+\frac{5\tilde{\alpha}^2}{144}\bigg]+\frac{4L\tilde{\alpha}}{3(4\pi)^9}
\bigg[\tilde{\beta}^2\bigg(\frac{7}{16}+\alpha_5-\frac{\alpha_6}{4}+\tilde{z}_{3,1}\bigg)\\&\hspace{112pt}
-\frac{5\tilde{\alpha}\tilde{\beta}}{4}\bigg(\frac{89}{360}+\frac{2\alpha_5}{15}-\frac{\alpha_6}{30}+\frac{2\tilde{z}_{3,1}}{15}+\tilde{z}_1\bigg)
+\tilde{\alpha}^2\bigg(\frac{77}{1728}+\frac{5\tilde{z}_1}{24}\bigg)+\frac{\tilde{\gamma}}{8}\bigg],&&
\end{flalign*}
\vspace{-15pt}
\begin{flalign*}
&\dot{\tilde{t}}_{1,3}\stackrel{\mathrm{s.p.}}{=}-\frac{\Lambda^4\alpha_0}{36(4\pi)^9}\Big[54\tilde{\beta}^2-21\tilde{\alpha}\tilde{\beta}+2\tilde{\alpha}^2\Big]
+
\frac{3\Lambda^4}{2(4\pi)^9}
\bigg[
\tilde{\beta}^2\bigg(\frac{\alpha_0}{4}+\alpha_0\tilde{z}_{3,1}\bigg)\\&\hspace{115pt}+\tilde{\alpha}\tilde{\beta}\bigg(
\frac{\alpha_2^{\phantom{1}}-\alpha_3^2}{2}+
\frac{\alpha_0}{18}\Big(\alpha_5-\alpha_6/4-24\tilde{z}_1-3\tilde{z}_{3,1}-5/2\Big)
\bigg)\\&\hspace{216pt}+\tilde{\alpha}^2\bigg(\frac{\alpha_3^2-\alpha_2^{\phantom{1}}}{9}+\frac{11\alpha_0}{648}+\frac{2\alpha_0\tilde{z}_1}{9}\bigg)+\frac{\tilde{\gamma}\alpha_0}{6}
\bigg],
&&
\end{flalign*}
\vspace{-15pt}
\begin{flalign*}
&\dot{\tilde{t}}_{2,3}\stackrel{\mathrm{s.p.}}{=}+
\frac{\Lambda^2\tilde{\alpha}\alpha_3}{36(4\pi)^9}
\Big[144\tilde{\beta}^2-54\tilde{\alpha}\tilde{\beta}+5\tilde{\alpha}^2\Big]-
\frac{4\Lambda^2\tilde{\alpha}}{(4\pi)^9}
\bigg[
\tilde{\beta}^2\bigg(\frac{\alpha_1}{2}+\frac{3\alpha_3}{16}+\alpha_3\tilde{z}_{3,1}\bigg)\\&\hspace{105pt}-\frac{\tilde{\alpha}\tilde{\beta}}{48}\Big(
5\alpha_1-24(\alpha_4+\alpha_7)+\alpha_3\big(5+22\alpha_5+\alpha_6/2+60\tilde{z}_1+8\tilde{z}_{3,1}\big)
\Big)\\&\hspace{152pt}+\frac{\tilde{\alpha}^2}{48}\Big(-5(\alpha_4+\alpha_7)+\alpha_3\big(11/18+5\alpha_5+10\tilde{z}_1\big)\Big)+\frac{\tilde{\gamma}\alpha_3}{8}
\bigg],
&&
\end{flalign*}
\vspace{-15pt}
\begin{flalign*}
&\dot{\tilde{t}}_{3,3}\stackrel{\mathrm{s.p.}}{=}-\frac{L^2\tilde{\beta}}{4(4\pi)^9}\Big[30\tilde{\beta}^2-11\tilde{\alpha}\tilde{\beta}+\tilde{\alpha}^2\Big]
+\frac{L}{(4\pi)^9}
\bigg[\tilde{\beta}^3\Big(6+15\tilde{z}_{3,1}\Big)\\&\hspace{25pt}-\tilde{\alpha}\tilde{\beta}^2\bigg(\frac{11}{3}-3\alpha_5+\frac{3\alpha_6}{4}+\frac{5\tilde{z}_{3,1}}{2}+18\tilde{z}_{1}\bigg)
+\tilde{\alpha}^2\tilde{\beta}\bigg(\frac{35}{72}-\frac{\alpha_5}{2}+\frac{\alpha_6}{8}+3\tilde{z}_1\bigg)-\frac{\tilde{\gamma}\tilde{\alpha}}{2}+4\tilde{\gamma}\tilde{\beta}
\bigg].&&
\end{flalign*}
\noindent\textbf{Corollary 3.} In Section \ref{sec:upr} a procedure was described for restoring the coefficients upon adding a mass parameter. It consists in cutting off the triple symbols $t_3^{abc}B_c$ and attaching the mass symbols $t_2^{ab}$ in their place. Let us demonstrate the process under the conditions of Corollary 2. Suppose that the mass term $m^2\phi^a\phi^a/2$ was added to the classical action, that is, $t_2^{ab}=m^2\delta^{ab}$, then the renormalization symbol \eqref{cubi-b6} for the quadratic part acquires purely logarithmic ($\sim L^k$) components $m^2g^{2i}t_{2,i}^{\mathrm{log}}\delta^{ab}$ in addition to the already existing $g^{2i}\tilde{t}_{2,i}^{\phantom{1}}\delta^{ab}$, which according to the results of Theorem \ref{cubbi-t1} and Corollary 2 are proportional to $\Lambda^2$. Thus, the mass term is renormalized by the transition:
\begin{equation*}
m^2\longrightarrow m^2+\sum_{i=1}^{+\infty}\hbar^ig^{2i}\big(\tilde{t}_{2,i}^{\phantom{1}}+m^2t_{2,i}^{\mathrm{log}}\big).
\end{equation*}
Next, we note that to obtain the logarithmic part it is sufficient to find the transformation law for the symbols, since the main idea consists in cutting off some parts and inserting others. Taking into account formula \eqref{cubi-b15}, we obtain the following transitions
\begin{align*}
\mathrm{w}_1^{abc}&\longrightarrow m^2\mathrm{u}_1^{ab}=m^2\tilde{\alpha}g^2\delta^{ab},\\
\mathrm{w}_3^{abc}&\longrightarrow m^2(\mathrm{u}_2^{ab}+2\mathrm{u}_3^{ab})/3=m^2(\tilde{\alpha}^2+2\tilde{\alpha}\tilde{\beta})g^4\delta^{ab}/3,\\
\mathrm{w}_4^{abc}&\longrightarrow m^2\mathrm{u}_2^{ab}=m^2\tilde{\alpha}^2g^4\delta^{ab},\\
\mathrm{w}_5^{abc}&\longrightarrow m^2\mathrm{u}_3^{ab}=m^2\tilde{\alpha}\tilde{\beta}g^4\delta^{ab},\\
\check{Z}_{3,1}^{eda}t_3^{dgb}t_3^{gec}&\longrightarrow2\check{Z}_{3,1}^{eda}t_3^{deb}+
g^2t_{2,1}^{\mathrm{log}}t_3^{egb}t_3^{gea}
.
\end{align*}
Thus, performing substitutions in the results of Theorem \ref{cubbi-t1} and Corollary 1, the following equalities hold for the first two coefficients
\begin{align*}
	t_{2,1}^{\mathrm{log}}&=-\frac{\tilde{\alpha}(L-\tilde{z}_{2,1})}{(4\pi)^3},\\
	t_{2,2}^{\mathrm{log}}&=\bigg(L^2-L(1+2\tilde{z}_{3,1})\bigg)\frac{\tilde{\alpha}\tilde{\beta}}{(4\pi)^6}+\bigg(\frac{L^2}{4}+
	\frac{L(2-12\alpha_5+3\alpha_6+72\tilde{z}_{1}+24\tilde{z}_{2,1})}{24}\bigg)\frac{\tilde{\alpha}^2}{(4\pi)^6}+\frac{\tilde{z}_{2,2}}{(4\pi)^6}.
\end{align*}
Here $\tilde{z}_{2,1},\tilde{z}_{2,2}\in\mathbb{R}$ are arbitrary free parameters. A similar restoration procedure can also be carried out for the linear renormalization constant. The main difference is that, in addition to the purely logarithmic coefficients $m^4g^{2i-1}t_{1,i}^{\mathrm{log}}t_1^a$, quadratic ($\sim\Lambda^2$) contributions $\Lambda^2m^2g^{2i-1}t_{1,i}^{\mathrm{q}}t_1^a$ also appear. These facts lead to a renormalization of the form
\begin{equation*}
	t_1^a\longrightarrow t_1^a\bigg(1+\sum_{i=1}^{+\infty}\hbar^ig^{2i-1}\big(\tilde{t}_{1,i}^{\phantom{1}}+\Lambda^2m^2t_{1,i}^{\mathrm{q}}+m^4t_{1,i}^{\mathrm{log}}\big)\bigg).
\end{equation*}
Performing analogous transformations in the results of Theorem \ref{cubbi-t1}, we obtain the following answers
\begin{align*}
t_{1,1}^{\mathrm{q}}&=\frac{\alpha_3}{2(4\pi)^3},\,\,\,\,\,\,t_{1,1}^{\mathrm{log}}=-\frac{L-\tilde{z}_{1,1}}{(4\pi)^3}\\
t_{1,2}^{\mathrm{q}}&=\frac{\tilde{\alpha}}{(4\pi)^6}\bigg(-\frac{5L\alpha_3}{6}+\frac{1}{2}\Big(\alpha_1+\alpha_4-\alpha_5+\alpha_7+\alpha_3(\tilde{z}_{3,1}+\tilde{z}_{2,1}-2\tilde{z}_1)\Big)\bigg),\\
t_{1,2}^{\mathrm{log}}&=\frac{\tilde{\alpha}}{(4\pi)^6}\bigg(\frac{5L^2}{4}+L
\Big(-11/12-\alpha_5/2+\alpha_6/8+3\tilde{z}_{1}-\tilde{z}_{3,1}-2\tilde{z}_{2,1}\Big)
+\tilde{z}_{1,2}\bigg),
\end{align*}
where $\tilde{z}_{1,1},\tilde{z}_{1,2}\in\mathbb{R}$ are also arbitrary free parameters.

\vspace{2mm}
\noindent\textbf{Corollary 4.} Let us consider the coefficients of the renormalization group functions under the conditions of Corollary 2 and with the action supplemented by a mass term within the framework of Corollary 3. Recall that the symbol $t_3^{abc}$, which plays the role of the set of coupling constants, is proportional to some quantity $g$ and is equal to $g\tilde{t}_3^{abc}$. In this case the renormalization process, in the part concerning the cancellation of purely logarithmic singularities, is purely multiplicative and has the form:
\begin{equation*}
\phi\to\sqrt{Z}\phi,\,\,\,g\to gZ_3^{\phantom{1}}/Z^{3/2},\,\,\,
m^2\to (\Lambda^2\mbox{-part})+m^2Z_2/Z,
\end{equation*}
where the constants are determined by the following formal series
\begin{align*}
Z=1+\sum_{i=1}^{+\infty}\hbar^ig^{2i}z_{i}^{\phantom{1}},\,\,\,
Z_2=1+\sum_{i=1}^{+\infty}\hbar^ig^{2i}t_{2,i}^{\mathrm{log}},\,\,\,
Z_3=1+\sum_{i=1}^{+\infty}\hbar^ig^{2i}t_{3,i}.
\end{align*}
Here the linear term has been omitted above, since it is not needed in what follows. At the same time, in the course of such a transition the constant $g$ acquires a dependence on the parameter $\sigma$ and is called the renormalized coupling constant. In turn, the bare constant $g_0$ depends on the regularization parameter $\Lambda$ and does not depend on $\sigma$. Both constants $g_0(\Lambda)$ and $g(\sigma)$ are in fact the same function considered at different points. The transition between the two values is carried out by means of a group transformation whose generator is the $\beta$-function
\begin{equation*}
\beta(g_0)=\Lambda\frac{\mathrm{d}g_0}{\mathrm{d}\Lambda}=\frac{\beta_1^{\phantom{1}}g_0^{3}\hbar}{(4\pi)^3}+\frac{\beta_2^{\phantom{1}}g_0^{5}\hbar^2}{(4\pi)^6}+\ldots.
\end{equation*}
Analogous functions, which are called anomalous dimensions, can also be introduced for the other two renormalization constants
\begin{align*}
\gamma_\phi(g_0)&=\Lambda\frac{\mathrm{d}\ln(Z)}{\mathrm{d}\Lambda}=\frac{\gamma_{\phi,1}g_0^{2}\hbar}{(4\pi)^3}+\frac{\gamma_{\phi,2}g_0^{4}\hbar^2}{(4\pi)^6}+\ldots,
\\
\gamma_m(g_0)&=\Lambda\frac{\mathrm{d}\ln(Z_2/Z)}{\mathrm{d}\Lambda}=\frac{\gamma_{m,1}g_0^{2}\hbar}{(4\pi)^3}+\frac{\gamma_{m,2}g_0^{4}\hbar^2}{(4\pi)^6}+\ldots.
\end{align*}
Substituting the results obtained above for the first two coefficients and solving the linear equations, we find the following answers
\begin{equation}\label{cubi-r32}
\beta_1=-\tilde{\beta}+\frac{\tilde{\alpha}}{4}
,\,\,\,
\beta_2=-\frac{3\tilde{\beta}^2}{4}-\frac{11\tilde{\alpha}^2}{144}+\frac{11\tilde{\alpha}\tilde{\beta}}{24}-\frac{\tilde{\gamma}}{2}
,
\end{equation}
\begin{equation}\label{cubi-r33}
\gamma_{\phi,1}=-\frac{\tilde{\alpha}}{6},\,\,\,
\gamma_{\phi,2}=\frac{11\tilde{\alpha}^2}{216}-\frac{\tilde{\alpha}\tilde{\beta}}{3}\Big(\alpha_5-\alpha_6/4+1/4\Big),
\end{equation}
\begin{equation}\label{cubi-r34}
\gamma_{m,1}=-\tilde{\alpha},\,\,\,
\gamma_{m,2}=-\tilde{\alpha}\tilde{\beta}-\frac{\tilde{\alpha}^2}{2}\Big(\alpha_5-\alpha_6/4-1/6\Big)
.
\end{equation}
They agree with the case of dimensional regularization, see \cite{cub-b-9}. In particular, if we choose the parameters $\tilde{\alpha}=\tilde{\beta}=\tilde{\gamma}=1$, which is realized, for example, in the case of a single index and the equality $t_3^{111}=g\tilde{t}_3^{111}=g$, then we obtain
\begin{equation}\label{cubi-r35}
	\beta_1=-\frac{3}{4}
	,\,\,\,
	\beta_2=-\frac{125}{144}
	,\,\,\,
	\gamma_{\phi,1}=-\frac{1}{6},\,\,\,
	\gamma_{\phi,2}=-\frac{7}{216}-\frac{\alpha_5}{3}+\frac{\alpha_6}{12},\,\,\,
	\gamma_{m,1}=-1,\,\,\,
	\gamma_{m,2}=-\frac{11}{12}-\frac{\alpha_5}{2}+\frac{\alpha_6}{8}.
\end{equation}
Let us note that the coefficients satisfy the relations
\begin{equation*}
\beta_1=-3\gamma_{\phi,1}/2+\gamma_{m,1}
,\,\,\,
\beta_2=-3\gamma_{\phi,2}/2+\gamma_{m,2},
\end{equation*}
which leads to the fulfillment of the equality $\beta(x)=-3\gamma_{\phi}(x)/2+\gamma_{m}(x)$, known in the case of applying dimensional regularization, within the first two orders, see formula (3.5) in \cite{cub-b-13}. Additionally, we note that the first two coefficients of the $\beta$-function depend on neither the regularization scheme nor the renormalization scheme and coincide with previously known results. The coefficients for the anomalous dimensions, in turn, are independent only in the first order. At the same time, in the second order they depend on the regularization and do not depend on the renormalization scheme. It is interesting to note that the values from \eqref{cubi-r33}, \eqref{cubi-r34}, and \eqref{cubi-r35} completely coincide with the case of dimensional regularization if one formally requires the fulfillment of the equality $\alpha_5-\alpha_6/4=1/12$.

\section{Proof}
\label{cub:sec:proof}

\subsection{Expansion of the Green's function}\label{sec-gr-gr}
Let us use the expansion in powers of the potential $V^{ab}(x)$ for the Green's function \eqref{cubi-b20} taking into account the introduced regularization \eqref{cubi-b22} and the deformed fundamental solution $R_0^\Lambda(x)$ from \eqref{cubi-b21}. Note that as the power of the potential in \eqref{cubi-b20} increases, the singularity of the terms near the diagonal decreases (weakens). Since the potential is proportional to the background field $B_a(x)$, and the dimension of the background field is equal to twice the dimension of the derivative $\partial_\mu$, in the expansion it is necessary to keep track of only the following combinations:
\begin{equation}\label{cubi-r12}
B_a,\,\,\,\partial_\mu B_a,\,\,\,
\partial_\mu\partial_\nu B_a,\,\,\,B_aB_b,\,\,\,B_a\partial_\mu\partial_\nu B_b,\,\,\,B_aB_bB_c.
\end{equation}
At the same time, combinations with three and four derivatives are not written out, since due to spherical symmetry, which in this case consists in relations of the form
\begin{equation*}
\int_{\mathrm{S}^5}\mathrm{d}^5\sigma(\hat{x})\,x^{\mu_1}\ldots x^{\mu_k}=0,
\end{equation*}
where $k\in\mathbb{N}$ is odd, $\hat{x}=x/|x|$, and $\mathrm{d}^5\sigma(\hat{x})$ is the standard measure on the unit sphere $\mathrm{S}^5$ centered at zero with area $S_5=\pi^3$, such combinations do not contribute. We also note that in the expansion one can immediately use the transition $-\partial_\mu\partial_\nu\to\delta_{\mu\nu}A_0/6$, which is also a use of spherical symmetry in the form
\begin{equation}
S_5^{-1}\int_{\mathrm{S}^5}\mathrm{d}^5\sigma(\hat{x})\,x^\mu x^\nu=\frac{|x|^2\delta^{\mu\nu}}{6}.
\end{equation}
At the same time, the difference of derivatives $\partial_\mu\partial_\nu+\delta_{\mu\nu}A_0/6$ can be assigned to the term which certainly does not lead to singular contributions. Next we define a set of auxiliary functionals:
\begin{flalign}\label{cubi-r6}
&
\theta(x)=\int_{\mathrm{B}_{1/\sigma}}\mathrm{d}^6y\,R_0^\Lambda(x-y)R_0^\Lambda(y),
&&
\end{flalign}
\vspace{-10pt}
\begin{flalign}\label{cubi-r7}
&
\theta_\mu(x)=\int_{\mathrm{B}_{1/\sigma}}\mathrm{d}^6y\,R_0^\Lambda(x-y)y_\mu R_0^\Lambda(y),
&&
\end{flalign}
\vspace{-10pt}
\begin{flalign}\label{cubi-r8}
&
\check{\theta}(x)=\int_{\mathrm{B}_{1/\sigma}}\mathrm{d}^6y\,R_0^\Lambda(x-y)\big(-|y|^2/12\big)R_0^\Lambda(y),
&&
\end{flalign}
\vspace{-10pt}
\begin{flalign}\label{cubi-r9}
	&
	\tau(x)=\int_{\mathrm{B}_{1/\sigma}}\mathrm{d}^6y\int_{\mathrm{B}_{1/\sigma}}\mathrm{d}^6z\,R_0^\Lambda(x-y)R_0^\Lambda(y-z)R_0^\Lambda(z),
	&&
\end{flalign}
\vspace{-10pt}
\begin{flalign}\label{cubi-r10}
&
\check{\tau}(x)=\int_{\mathrm{B}_{1/\sigma}}\mathrm{d}^6y\int_{\mathrm{B}_{1/\sigma}}\mathrm{d}^6z\,\Big(R_0^\Lambda(x-y)R_0^\Lambda(y-z)\big(-|y-z|^2/12\big)R_0^\Lambda(z)-\gamma_1\Big),
&&
\end{flalign}
\vspace{-10pt}
\begin{flalign}\label{cubi-r11}
&
\rho(x)=\int_{\mathrm{B}_{1/\sigma}}\mathrm{d}^6y\int_{\mathrm{B}_{1/\sigma}}\mathrm{d}^6z\int_{\mathrm{B}_{1/\sigma}}\mathrm{d}^6v\,\Big(R_0^\Lambda(x-y)R_0^\Lambda(y-z)R_0^\Lambda(z-v)R_0^\Lambda(v)
-\gamma_2\Big),
&&
\end{flalign}
where
\begin{flalign}\label{cubi-r29}
	&
	\gamma_1=-\int_{\mathrm{B}_{1/\sigma}}\mathrm{d}^6y\int_{\mathrm{B}_{1/\sigma}}\mathrm{d}^6z\,R_0^{\phantom{1}}(y)R_0^{\phantom{1}}(y-z)R_0^{\phantom{1}}(z)|y-z|^2/12=-\frac{5\sigma^{-2}}{2^{10}3^2\pi^3}\,\,\,[\mbox{use}\,\,\eqref{cubi-c8}].
	&&
\end{flalign}
\vspace{-10pt}
\begin{flalign}\label{cubi-r16}
	&
	\gamma_2=\int_{\mathrm{B}_{1/\sigma}}\mathrm{d}^6y\int_{\mathrm{B}_{1/\sigma}}\mathrm{d}^6z\int_{\mathrm{B}_{1/\sigma}}\mathrm{d}^6v\,R_0^{\phantom{1}}(y)R_0^{\phantom{1}}(y-z)R_0^{\phantom{1}}(z-v)R_0^{\phantom{1}}(v)=\frac{7\sigma^{-2}}{2^{11}3\pi^3}\,\,\,[\mbox{use}\,\,\eqref{cubi-c3}].
	&&
\end{flalign}
Then the expansion for the regularized Green's function $G_\Lambda^{ab}(x,y)$ near the diagonal $x\sim y$ can be represented as follows
\begin{align}\label{cubi-r13}
G_\Lambda^{ab}(x+y,y)=\delta^{ab}R_0^\Lambda(x)&-\Big(\theta(x)B^{ab}(y)+\theta_\mu(x)\partial_{y^\mu}B^{ab}(y)+\check{\theta}(x)A_0(y)B^{ab}(y)\Big)\\\label{cubi-r14}
&+\Big(\tau(x)B^{ac}(y)B^{cb}(y)+\check{\tau}(x)B^{ac}(y)A_0(y)B^{cb}(y)\Big)+
\\\label{cubi-r15}
&-\rho(x)B^{ad}(y)B^{dc}(y)B^{cb}(y)+N^{ab}(x+y,y)+PS^{ab}(x+y,y).
\end{align} 
Here, for brevity, the auxiliary notation $B^{ab}(y)=t_3^{abc}B_c^{\phantom{1}}(y)$ was used. The expansion itself is performed for the shifted argument $(x,y)\to(x+y,y)$ in order to explicitly show the structure of the product in the form
\begin{equation*}
\big(\mbox{singularity at the point}\,\,x\big)\times\big(\mbox{functional of}\,\,B\,\,\mbox{in the point}\,\,y\big)
\end{equation*}
for the main singular parts. Further, the function $N^{ab}(x,y)$ contains the parts that were mentioned after \eqref{cubi-r12} and will ultimately not lead to singularities, while the function $PS^{ab}(x,y)$ has a double finite derivative and contains all the remaining parts, including the dependence on the "boundary" conditions. It is important to note that the last two parts do not possess symmetry with respect to permutation of arguments and indices for $x\neq y$, that is
\begin{equation*}
PS^{ab}(x,y)\neq PS^{ba}(y,x).
\end{equation*}
At the same time, on the diagonal $x=y$ the equality holds. In addition, we note that near the diagonal such a property can, if necessary, be restored by substituting the expansions into the right-hand side of the relation
\begin{equation*}
G_\Lambda^{ab}(x,y)=\big(G_\Lambda^{ab}(x,y)+G_\Lambda^{ba}(y,x)\big)/2.
\end{equation*}

\subsection{The first two corrections}\label{sec-gr1}
\textbf{One-loop coefficients.} To determine the renormalization coefficients on the left-hand side of \eqref{cubi-b30}, it is necessary to substitute into the right-hand side of the equality the expansion for the regularized determinant \eqref{cubi-b23} and to study only the first three terms. The remaining parts are finite upon removal of the regularization, as can be verified by the standard counting of the number of "negative powers" and integration operators. Next, we additionally use the special functions from Sections \ref{cub:sec:res} and \ref{sec-gr-gr}; then we obtain the following expansions for the first three terms:
\begin{flalign}\nonumber
&\mbox{part 1:}\,\,\,
-\frac{1}{2}\int_{\mathbb{R}^{6}}\mathrm{d}^6z\,V^{aa}(z)R_0^\Lambda(0)\stackrel{\mathrm{s.p.}}{=}
-\frac{1}{2}\mathrm{v}_1^aS_a[B]R_0^\Lambda(0);
&&
\end{flalign}
\vspace{-10pt}
\begin{flalign}\nonumber
&\mbox{part 2:}\,\,\,
\frac{1}{4}\int_{\mathbb{R}^{6\times 2}}\mathrm{d}^6z\mathrm{d}^6y\, V^{ab}(z)R_0^\Lambda(z-y)V^{ba}(y)R_0^\Lambda(y-z)\stackrel{\mathrm{s.p.}}{=}\frac{1}{4}\mathrm{u}_1^{ab}S_{ab}\theta(0)+\frac{1}{4}\mathrm{u}_1^{ab}S_{0,ab}\check{\theta}(0);
&&
\end{flalign}
\vspace{-10pt}
\begin{flalign}\nonumber
&\mbox{part 3:}\,\,\,
\frac{-1}{6}\int_{\mathbb{R}^{18}}\mathrm{d}^6x\mathrm{d}^6y\mathrm{d}^6z\, V^{ab}(x)R_0^\Lambda(x-y)
V^{bc}(y)R_0^\Lambda(y-z)
V^{ca}(z)R_0^\Lambda(z-x)
\stackrel{\mathrm{s.p.}}{=}-\frac{\mathrm{w}_1^{abc}S_{abc}}{6}\tau(0).
&&
\end{flalign}
Thus, solving the linear equation \eqref{cubi-b30}, we arrive at the equalities
\begin{equation}\label{cubi-t41}
Z_{1}^{ab}\stackrel{\mathrm{s.p.}}{=}\frac{1}{2}\mathrm{u}_1^{ab}\check{\theta}^{\mathrm{s}}(0)+\hat{z}^{ab}_{1},\,\,\,
t_{1,1}^a\stackrel{\mathrm{s.p.}}{=}-\frac{1}{2}\mathrm{v}_1^aR_0^\Lambda(0),\,\,\,
t_{2,1}^{ab}\stackrel{\mathrm{s.p.}}{=}\frac{1}{2}\mathrm{u}_1^{ab}\theta^{\mathrm{s}}(0),\,\,\,
t_{3,1}^{abc}\stackrel{\mathrm{s.p.}}{=}-\mathrm{w}_1^{abc}\tau^{\mathrm{s}}(0)+\hat{z}^{abc}_{3,1},
\end{equation}
Here the symbol "$\mathrm{s}$" means retaining only the singular component, that is, $\sim\Lambda^nL^m$ for $n+m>0$. Note that when passing from the sign $\stackrel{\mathrm{s.p.}}{=}$ to the ordinary equality $=$ free fully symmetric symbols with coefficients constant with respect to the parameter $\Lambda$ may be added to the logarithmic singularities. Next, using the asymptotic expansions for the special functions from Section \ref{cub:sec:1:3} taking into account the definitions for the special $\alpha$-coefficients from Section \ref{cub:sec:res}, we obtain the claimed answer.

\vspace{2mm}
\noindent\textbf{Two-loop coefficients.} In the case of the second quantum correction, it is necessary to find the expansion in singularities for one diagram $\mathrm{d}_1$, see \eqref{cubi-b28}, and one counterdiagram $\mathrm{cd}_1$, see \eqref{cubi-b29}. In the first case, the diagram contains an integral over $\mathbb{R}^6\times\mathbb{R}^6$. For definiteness, we denote the integration variables as the pair $(x,y)$. According to the general idea, to find the singularities it is necessary to make the shift $x\to x+y$ and remove the part of the integral that does not contain ultraviolet singularities, thus passing from $\mathbb{R}^6\times\mathbb{R}^6$ to $\mathrm{B}_{1/\sigma}\times\mathbb{R}^6$. In this case the equality holds
\begin{equation*}
\mathrm{d}_1\stackrel{\mathrm{s.p.}}{=}
\int_{\mathrm{B}_{1/\sigma}}\mathrm{d}^6x\int_{\mathbb{R}^6}\mathrm{d}^6y\,\Big(
t_3^{ace}G_\Lambda^{ab}(x+y,y)G_\Lambda^{cd}(x+y,y)G_\Lambda^{eg}(x+y,y)t_3^{bdg}-c_0\Big),
\end{equation*}
where the constant subtracts the density independent of the background field in order to avoid infrared divergence. Next, substituting the expansion near the diagonal for the regularized Green's function \eqref{cubi-r13}, we note that the singular contribution is representable as a finite sum of terms, each of which is equal to the product of a finite functional depending on the background field and a singular master integral from Section \ref{cub:sec:1:3}. Denoting by the symbol $\varkappa_1$ the singularities independent of the background field, and defining three auxiliary functionals depending on the $PS$-part of expansion \eqref{cubi-r15}
\begin{equation}\label{cubi-t3}
\hat{\mathrm{J}}_{1}^{ab}=\int_{\mathbb{R}^6}\mathrm{d}^6y\,
PS^{ab}(y,y),\,\,\,
\hat{\mathrm{J}}_2^{ab}=\int_{\mathbb{R}^6}\mathrm{d}^6y\,
A_0(y)PS^{ab}(y,z)\Big|_{z=y},
\end{equation}
\begin{equation}\label{cubi-t2}
\hat{\mathrm{J}}_3^{abc}=\int_{\mathbb{R}^6}\mathrm{d}^6y\,
PS^{ab}(y,y)B_{c}(y),\,\,\,
\end{equation}
we obtain an expansion of the form
\begin{align}\label{cubi-t1}
\mathrm{d}_1-\varkappa_1\stackrel{\mathrm{s.p.}}{=}
&-3\mathrm{I}_3^{\phantom{1}}\mathrm{v}_2^{a}S_a+3\Big(\mathrm{I}_2^{\phantom{1}}\mathrm{u}_3^{ab}+\mathrm{I}_4^{\phantom{1}}\mathrm{u}_2^{ab}\Big)S_{ab}+3\Big(2\mathrm{I}_5^{\phantom{1}}\mathrm{u}_3^{ab}
+\mathrm{I}_6^{\phantom{1}}\mathrm{u}_2^{ab}+2\mathrm{I}_7^{\phantom{1}}\mathrm{u}_3^{ab}\Big)S_{0,ab}
\\&-
\Big(\mathrm{I}_1^{\phantom{1}}\mathrm{w}_5^{abc}+6\mathrm{I}_8^{\phantom{1}}\mathrm{w}_3^{abc}+3\mathrm{I}_9^{\phantom{1}}\mathrm{w}_4^{abc}\Big)S_{abc}+3\theta(0)\mathrm{u}^{ab}_1\hat{\mathrm{J}}_1^{ab}
+3\check{\theta}(0)\mathrm{u}^{ab}_1\hat{\mathrm{J}}_2^{ab}
-6\tau(0)\mathrm{w}^{abc}_1\hat{\mathrm{J}}_3^{abc}.
\end{align}
Passing to the counterdiagram $\mathrm{cd}_1$, it is important to recall the operator $A_0^\Lambda$ defined earlier, which is present in the countervertex $\mathrm{X}_1$ from \eqref{cubi-b25} and has a symbolic meaning consisting in the presence of the following relation
\begin{equation*}
\big(\delta^{ab}A_0^\Lambda(x)+t_3^{abe}B_a(x)\big)G_\Lambda^{bc}(x,y)=\delta^{ac}\delta(x-y).
\end{equation*}
Then, removing from the diagram the singularity independent of the background field, the density of the counterdiagram $\mathrm{cd}_1$ can be written out in the form
\begin{equation}
\big(t_{2,1}^{ab}-Z_1^{ac}t_3^{cbd}B_d(x)+t_{3,1}^{abd}B_d(x)\big)G_\Lambda^{ba}(x,x).
\end{equation}
Again, using the expansion for the Green's function near the diagonal \eqref{cubi-r13} and denoting by the symbol $\varkappa_2$ the divergences independent of the background field, we obtain the expansion
\begin{align}\label{cubi-t4}
	\mathrm{cd}_1-\varkappa_2\stackrel{\mathrm{s.p.}}{=}
	&\Big(t_{3,1}^{bba}R_0^\Lambda(0)-Z_1^{bc}t_3^{abc}R_0^\Lambda(0)-t_{2,1}^{bc}t_3^{abc}\theta(0)\Big)S_a\\&-\Big(t_{3,1}^{cea}t_3^{ceb}\theta(0)-Z_1^{cd}t_3^{dea}t_3^{ecb}\theta(0)-t_{2,1}^{ce}t_3^{eda}t_3^{dcb}\tau(0)\Big)S_{ab}\\&-\Big(t_{3,1}^{cea}t_3^{ceb}\check{\theta}(0)-Z_1^{cd}t_3^{dea}t_3^{ecb}\check{\theta}(0)-t_{2,1}^{ce}t_3^{eda}t_3^{dcb}\check{\tau}(0)\Big)S_{0,ab}
	\\&+\Big(t_{3,1}^{eda}t_3^{dgb}t_3^{gec}\tau(0)-Z_1^{eh}t_3^{eda}t_3^{dgb}t_3^{ghc}\tau(0)-t_{2,1}^{eh}t_3^{hda}t_3^{dgb}t_3^{gec}\rho(0)\Big)S_{abc}\\&+t^{ab}_{2,1}\hat{\mathrm{J}}_1^{ab}+
	\Big(t_{3,1}^{abc}-Z_1^{ae}t_3^{ebc}\Big)\hat{\mathrm{J}}_3^{abc}.
\end{align}
Next, it is necessary to verify that the singular parts with the nonlocal terms $\hat{\mathrm{J}}_i$ from \eqref{cubi-t3} and \eqref{cubi-t2} cancel. For this, it is necessary to note that the function $A_0(y)PS^{ab}(y,z)|_{z=y}$ can be replaced by the function $-t_3^{aed}B_d(y)PS^{eb}(y,y)$, neglecting finite and small corrections with respect to the parameter $\Lambda$ in passing from $\check{\theta}(0)\mathrm{u}^{ab}_1\hat{\mathrm{J}}_2^{ab}$ to $-\check{\theta}(0)\mathrm{u}^{ab}_1t_3^{aed}\hat{\mathrm{J}}_3^{ebd}$. Next, taking into account the coefficients for the diagrams from \eqref{cubi-b31}, the explicit answers for the one-loop coefficients, as well as two equalities
\begin{equation*}
	\frac{1}{4}\theta(0)\mathrm{u}^{ab}_1-\frac{1}{2}
	t^{ab}_{2,1}\stackrel{\mathrm{s.p.}}{=}0,\,\,\,
\end{equation*}
\begin{equation*}
-\frac{1}{4}\check{\theta}(0)\mathrm{u}^{ae}_1t_3^{ebc}
-\frac{1}{2}\tau(0)\mathrm{w}^{abc}_1-\frac{1}{2}\Big(t_{3,1}^{abc}-Z_1^{ae}t_3^{ebc}\Big)\stackrel{\mathrm{s.p.}}{=}0,
\end{equation*}
we obtain cancellation of the singular coefficients for the functionals $\hat{\mathrm{J}}_i$. The cancellation of these contributions indicates the locality of the counterterms and the possibility of renormalization at the two-loop level as a whole. Next, summing the remaining terms and solving the linear equation \eqref{cubi-b31}, we obtain the following representations
\begin{align*}
	Z_{2}^{ab}&\stackrel{\mathrm{s.p.}}{=}\Big(\mathrm{s}(t_{3,1}^{ce\cdot}t_3^{ce\cdot})^{ab}\check{\theta}(0)-Z_1^{cd}t_3^{dea}t_3^{ecb}\check{\theta}(0)-t_{2,1}^{ce}t_3^{eda}t_3^{dcb}\check{\tau}(0)\Big)+\mathrm{I}_6\mathrm{u}_2^{ab}/2+\big(\mathrm{I}_5+\mathrm{I}_7\big)\mathrm{u}_3^{ab},
	\\
	t_{1,2}^a&\stackrel{\mathrm{s.p.}}{=}\Big(-t_{3,1}^{bba}R_0^\Lambda(0)+Z_1^{bc}t_3^{abc}R_0^\Lambda(0)+t_{2,1}^{bc}t_3^{abc}\theta(0)\Big)/2-\mathrm{I}_3\mathrm{v}_2^{a}/4,\\
	t_{2,2}^{ab}&\stackrel{\mathrm{s.p.}}{=}\Big(\mathrm{s}(t_{3,1}^{ce\cdot}t_3^{ce\cdot})^{ab}\theta(0)-Z_1^{cd}t_3^{dea}t_3^{ecb}\theta(0)-t_{2,1}^{ce}t_3^{eda}t_3^{dcb}\tau(0)\Big)+\mathrm{I}_4\mathrm{u}_2^{ab}/2+\mathrm{I}_2\mathrm{u}_3^{ab}/2,\\
	t_{3,2}^{abc}&\stackrel{\mathrm{s.p.}}{=}\Big(-\mathrm{s}(t_{3,1}^{ed\cdot}t_3^{dg\cdot}t_3^{ge\cdot})^{abc}\tau(0)+\mathrm{s}(Z_1^{eh}t_3^{ed\cdot}t_3^{dg\cdot}t_3^{gh\cdot})^{abc}\tau(0)+\mathrm{s}(t_{2,1}^{eh}t_3^{hd\cdot}t_3^{dg\cdot}t_3^{ge\cdot})^{abc}\rho(0)\Big)\times3\\&\hspace{200pt}-3\mathrm{I}_8\mathrm{s}(\mathrm{w}_3)^{abc}-3\mathrm{I}_9\mathrm{s}(\mathrm{w}_4)^{abc}/2-\mathrm{I}_1\mathrm{w}^{abc}_5/2.
\end{align*}
This representation plays an important role and will be used subsequently in constructing the three-loop coefficients. However, to obtain the explicit form it is necessary to substitute the formulas for the one-loop coefficients from \eqref{cubi-t41}. In this case the following formulas hold
\begin{align*}
	Z_{2}^{ab}&\stackrel{\mathrm{s.p.}}{=}\Big(-\check{\theta}^{\mathrm{s}}(0)\check{\theta}(0)-\theta^{\mathrm{s}}(0)\check{\tau}(0)+\mathrm{I}_6\Big)\frac{\mathrm{u}_2^{ab}}{2}+\Big(-\tau^{\mathrm{s}}(0)\check{\theta}(0)+\mathrm{I}_5+\mathrm{I}_7\Big)\mathrm{u}_3^{ab}\\
	&\hspace{274pt}
	+\Big(\mathrm{s}\big(\hat{z}_{3,1}^{ce\,\cdot}t_3^{ce\,\cdot}\big)^{ab}-\hat{z}_1^{cd}t_3^{dea}t_3^{ecb}\Big)\check{\theta}(0),
	\\
	t_{1,2}^a&\stackrel{\mathrm{s.p.}}{=}\Big(2\tau^{\mathrm{s}}(0)R_0^\Lambda(0)+\check{\theta}^{\mathrm{s}}R_0^\Lambda(0)+\theta^{\mathrm{s}}(0)\theta(0)-\mathrm{I}_3\Big)\frac{\mathrm{v}_2^{a}}{4}-\Big(\hat{z}^{abb}_{3,1}-\hat{z}^{bc}_{1}t_3^{abc}\Big)\frac{R_0^\Lambda(0)}{2},\\
	t_{2,2}^{ab}&\stackrel{\mathrm{s.p.}}{=}\Big(-\check{\theta}^{\mathrm{s}}(0)\theta(0)-\theta^{\mathrm{s}}(0)\tau(0)+\mathrm{I}_4\Big)\frac{\mathrm{u}_2^{ab}}{2}-\Big(2\tau^{\mathrm{s}}(0)\theta(0)-\mathrm{I}_2\Big)\frac{\mathrm{u}_3^{ab}}{2}+\Big(\mathrm{s}\big(\hat{z}_{3,1}^{ce\,\cdot}t_3^{ce\,\cdot}\big)^{ab}-\hat{z}_1^{cd}t_3^{dea}t_3^{ecb}\Big)\theta(0),\\
	t_{3,2}^{abc}&\stackrel{\mathrm{s.p.}}{=}3\Big(\tau^{\mathrm{s}}(0)\tau(0)-\mathrm{I}_8\Big)\mathrm{s}(\mathrm{w}_3)^{abc}+3\Big(\check{\theta}^{\mathrm{s}}(0)\tau(0)+\theta^{\mathrm{s}}(0)\rho(0)-\mathrm{I}_9\Big)\frac{\mathrm{s}(\mathrm{w}_4)^{abc}}{2}-\mathrm{I}_1\frac{\mathrm{w}^{abc}_5}{2}
	\\&\hspace{238pt}
	-3\,\mathrm{s}\big(\hat{z}_{3,1}^{ed\,\cdot}t_3^{dg\,\cdot}t_3^{ge\,\cdot}-\hat{z}_1^{eh}t_3^{ed\,\cdot}t_3^{dg\,\cdot}t_3^{gh\,\cdot}\,\big)^{abc}\tau(0),
\end{align*}
from which the answer stated in the theorem follows after substituting the asymptotic expansions for the auxiliary integrals from Section \ref{cub:sec:1:3}.

\subsection{Third correction: nonlocal part}\label{sec-gr2}
In this section we show the renormalizability of the strongly connected quantum action \eqref{cubi-b19} in the third order. This stage is important, since it guarantees the locality of the counterterms, which is reflected in the well-posedness of equation \eqref{cubi-b32} and the possibility of solving it by choosing the coefficients on the left-hand side. Mathematically, the requirement can be reformulated as follows: in the combination of diagrams from the right-hand side of \eqref{cubi-b32}, namely, in their sum, singularities with the $PS$-part from expansion \eqref{cubi-r15} must not appear. For verification, it is convenient to divide the diagrams into several groups and then consider them separately. 

\vspace{2mm}
\noindent\textbf{Part 1.} Let us first consider the diagram $\mathrm{d}_2$, the counterdiagrams $\mathrm{cd}_2$ and $\mathrm{cd}_3$, as well as the part of the counterdiagram $\mathrm{cd}_4$ in which the two-loop renormalization coefficients $\{Z_2, t_{2,2}, t_{3,2}\}$ are truncated as follows
\begin{align}\label{cubi-t19}
	Z_{2}^{ab}&\to\Big(-\check{\theta}^{\mathrm{s}}(0)\check{\theta}(0)-\theta^{\mathrm{s}}(0)\check{\tau}(0)+\mathrm{I}_6\Big)\frac{\mathrm{u}_2^{ab}}{2}-\hat{z}_1^{cd}t_3^{dea}t_3^{ecb}\check{\theta}(0),
	\\\label{cubi-t20}
	t_{2,2}^{ab}&\to\Big(-\check{\theta}^{\mathrm{s}}(0)\theta(0)-\theta^{\mathrm{s}}(0)\tau(0)+\mathrm{I}_4\Big)\frac{\mathrm{u}_2^{ab}}{2}-\hat{z}_1^{cd}t_3^{dea}t_3^{ecb}\theta(0),\\\label{cubi-t21}
	t_{3,2}^{abc}&\to3\Big(\tau^{\mathrm{s}}(0)\tau(0)-\mathrm{I}_8\Big)\frac{\mathrm{w}_3^{ab,c}}{3}+3\Big(\check{\theta}^{\mathrm{s}}(0)\tau(0)+\theta^{\mathrm{s}}(0)\rho(0)-\mathrm{I}_9\Big)\frac{\mathrm{s}(\mathrm{w}_4)^{abc}}{2}\\\nonumber&\hspace{160pt}-\hat{z}_{3,1}^{edc}t_3^{dgb}t_3^{gea}\tau(0)+3\hspace{1pt}\mathrm{s}\big(\hat{z}_1^{eh}t_3^{ed\,\cdot}t_3^{dg\,\cdot}t_3^{gh\,\cdot}\,\big)^{acb}\tau(0).
\end{align}
At the same time, in the last formula the arrangement of external lines (indices) is important, see \eqref{cubi-r4}. Since the last constants are written out precisely for substitution into $\mathrm{cd}_4$, the field $B_c$ must be attached precisely to the third index $\mathrm{w}_3^{ab,c}$. At the same time, the second part of the coefficient from the expansion $\mathrm{s}(\mathrm{w}_3)^{abc}=\mathrm{w}_3^{ab,c}/3+(\mathrm{w}_3^{ac,b}+\mathrm{w}_3^{bc,a})/3$ is absent in formula \eqref{cubi-t21} and will be needed below in the analysis of diagram $\mathrm{d}_3$. Next, we note that the diagram $\mathrm{d}_2$, see \eqref{cubi-b28}, can be symbolically cut along the diagonal. In this case it is representable as the square of an integral operator. Moreover, upon adding to it $\mathrm{cd}_2$ and $\mathrm{cd}_3$, it is seen that a complete square is again singled out, in which the kernel of the integral operator is shifted by the Green's function and rewritten in the form
\begin{multline}\label{cubi-t5}
\mathrm{T}^{ab}(x,y)=\int_{\mathbb{R}^6}\mathrm{d}^6z\,t_3^{ade}G^{dh}_{\Lambda}(x,z)G^{eg}_{\Lambda}(x,z)t_3^{hgc}G^{cb}_{\Lambda}(z,y)\\-2\Big(t_{2,1}^{ae}+\big(t_{3,1}^{aed}-Z_1^{ac}t_3^{ced}\big)B_d(x)\Big)G^{eb}_{\Lambda}(x,y)-2Z_1^{ab}\delta(x-y).
\end{multline}
In this case, taking into account the coefficients on the right-hand side of \eqref{cubi-b32}, the relation holds
\begin{equation}\label{cubi-t6}
\frac{1}{16}\mathrm{d}_2-\frac{1}{4}\mathrm{cd}_2+\frac{1}{4}\mathrm{cd}_3-\frac{1}{16}
\int_{\mathbb{R}^6}\mathrm{d}^6x\int_{\mathbb{R}^6}\mathrm{d}^6y\,
\mathrm{T}^{ab}(x,y)\mathrm{T}^{ba}(y,x)=0.
\end{equation}
After the reformulation, the problem becomes more transparent and ultimately reduces to the study of a diagram with two integrations, which makes it possible to apply the method used in deriving \eqref{cubi-t1}. As is known, to study such an object it is necessary to use the expansion near the diagonal for the kernel $\mathrm{T}^{ab}(x,y)$. However, taking into account the need to track only $PS$-contributions, it is convenient to write out for the operator only those parts that either depend on $PS$ or are proportional to the zeroth or first power of the background field $B_a$. Let us present the list of components.

\vspace{2mm}
\noindent1) Let us first show the contributions to $\mathrm{T}^{ab}(x,y)$ containing $PS$. At the same time, we write out only those that can lead to singularities in the final expression (after integration with elements from the second group). In the selection, the standard analysis of singularities near the diagonal is used. In total we have the combination:
\begin{flalign}\label{cubi-t7}
&
+2\Big(t_3^{ade}PS^{dh}(y,y)t_3^{heb}\Big)\times
\bigg(\int_{\mathrm{B}_{1/\sigma}}\mathrm{d}^6z\,R_{0}^{\Lambda}(z)R_{0}^{\Lambda}(z-x)\bigg)&&
\end{flalign}
\vspace{-12pt}
\begin{flalign}\label{cubi-t8}
&+2\Big(t_3^{ade}A_0(y)PS^{dh}(y,x)t_3^{heb}\Big)\Big|_{x=y}\times
\bigg(-\frac{1}{12}\int_{\mathrm{B}_{1/\sigma}}\mathrm{d}^6z\,R_{0}^{\Lambda}(z)|z-x|^2R_{0}^{\Lambda}(z-x)\bigg)
&&
\end{flalign}
\vspace{-15pt}
\begin{flalign}\label{cubi-t9}
	&-2\Big(t_3^{ade}PS^{dh}(y,y)t_3^{ecg}B_g(y)t_3^{hcb}\Big)\times
	\bigg(\int_{\mathrm{B}_{1/\sigma}}\mathrm{d}^6z\,R_{0}^{\Lambda}(z)\theta(z-x)\bigg)
	&&
\end{flalign}
\vspace{-15pt}
\begin{flalign}\label{cubi-t10}
	&-2\Big(t_3^{ade}PS^{dh}(y,y)t_3^{hec}t_3^{cbg}B_g(y)\Big)\times
	\bigg(\int_{\mathrm{B}_{1/\sigma}}\mathrm{d}^6z\,R_{0}^{\Lambda}(z)\theta(z-x)\bigg)
	&&
\end{flalign}
\vspace{-15pt}
\begin{flalign}\label{cubi-t11}
	&-2\Big(t_3^{ade}t_3^{ecg}B_g(y)t_3^{dch}PS^{hb}(y,y)\Big)\times
	\bigg(\int_{\mathrm{B}_{1/\sigma}}\mathrm{d}^6z\,R_{0}^{\Lambda}(z)\theta(z)\bigg)
	&&
\end{flalign}
\vspace{-15pt}
\begin{flalign}\label{cubi-t12}
	&+\mathrm{u}_1^{ac}PS^{cb}(y,y)\times\int_{\mathrm{B}_{1/\sigma}}\mathrm{d}^6z\,\Big(R_{0}^{\Lambda}(z)\Big)^2-\mathrm{u}_1^{ac}A_0^{\phantom{1}}(y)PS^{cb}(y,x)\big|_{x=y}\times\int_{\mathrm{B}_{1/\sigma}}\mathrm{d}^6z\,\Big(R_{0}^{\Lambda}(z)\Big)^2\frac{|z-x|^2}{12}
	&&
\end{flalign}
\vspace{-15pt}
\begin{flalign}\label{cubi-t13}
	&-2t_{2,1}^{ae}\Big(PS^{eb}(y,y)-(12)^{-1}A_0^{\phantom{1}}(y)PS^{eb}(y,x)\big|_{x=y}|x|^2\Big)
	+2Z_1^{ac}t_3^{ced}B_d(y)PS^{eb}(y,y)
	&&
\end{flalign}
\vspace{-15pt}
\begin{flalign}\label{cubi-t14}
	&-2\Big(t_{3,1}^{aed}B_d(y)PS^{eb}(y,y)\Big).
	&&
\end{flalign}

\vspace{2mm}
\noindent2) Next we write out the contributions to $\mathrm{T}^{ab}(x,y)$ that either do not depend on the background field or are proportional to the first power. Acting analogously, we list all possible variants. In total we have the following set:
\begin{flalign}\label{cubi-t15}
	&
	+\mathrm{u}_1^{ab}\int_{\mathrm{B}_{1/\sigma}}\mathrm{d}^6z\,\Big(R_{0}^{\Lambda}(z)\Big)^2R_0^\Lambda(z-x)-2t_{2,1}^{ab}R_0^\Lambda(x)-2Z_{1}^{ab}\delta(x)&&
\end{flalign}
\vspace{-15pt}
\begin{flalign}\label{cubi-t16}
	&
	-2t_3^{age}t_3^{gdc}B_d(y)t_3^{ecb}\times\int_{\mathrm{B}_{1/\sigma}}\mathrm{d}^6z\,R_{0}^{\Lambda}(z)\theta(z)R_0^\Lambda(z-x)-2t_{3,1}^{abd}B_d(y)R_0^\Lambda(x)&&
\end{flalign}
\vspace{-15pt}
\begin{flalign}\label{cubi-t17}
	&
	-t_3^{age}t_3^{egc}t_3^{cdb}B_d(y)\times\int_{\mathrm{B}_{1/\sigma}}\mathrm{d}^6z\,\Big(R_{0}^{\Lambda}(z)\Big)^2\theta(z-x)+2t_{2,1}^{ac}t_3^{adb}B_d(y)\theta(x)+2Z_1^{ac}t_3^{cdb}B_d(y)R_0^\Lambda(x).&&
\end{flalign}
Next it is necessary to take each contribution from the first category, multiply it by a contribution from the second category, and then integrate the resulting density over the variable $x$ over the domain $\mathrm{B}_{1/\sigma}$ with the common factor $2^{-4}$ and the combinatorial factor $2$. Next, after an additional change of variable, each of the integrals will either contain no singular contribution or will cancel a similar singular part in the counterdiagram $-\mathrm{cd}_4/2$. Let us write out the main relations in schematic form:
\begin{align*}\nonumber
\eqref{cubi-t7}\times\eqref{cubi-t15}\,\,\,\,\,\to&\,\,\mbox{cancels the part from $-\mathrm{cd}_4/2$ with the coeff. \eqref{cubi-t20}},
\\
\eqref{cubi-t7}\times\eqref{cubi-t16}\,\,\,\,\,\to&\,\,\mbox{cancels the part from $-\mathrm{cd}_4/2$ with the 1st and 3rd parts of the coeff. \eqref{cubi-t21}},
\\
\begin{rcases*}
\eqref{cubi-t7}\times\eqref{cubi-t17}\\
\eqref{cubi-t9}\times\eqref{cubi-t15}\\
\eqref{cubi-t10}\times\eqref{cubi-t15}\\
\end{rcases*}
\to&\,\,\mbox{cancels the part from $-\mathrm{cd}_4/2$ with the 2st and 4rd parts of the coeff. \eqref{cubi-t21}},
\\
\eqref{cubi-t8}\times\eqref{cubi-t15}\,\,\,\,\,\to&\,\,\mbox{cancels the part from $-\mathrm{cd}_4/2$ with the coeff. \eqref{cubi-t19}},
\\
[\eqref{cubi-t11}+\eqref{cubi-t14}]\times\eqref{cubi-t15}\,\,\,\,\,\to&\,\,\mbox{contains no singularities},
\\
[\eqref{cubi-t12}+\eqref{cubi-t13}]\times\eqref{cubi-t15}\,\,\,\,\,\to&\,\,\mbox{contains no singularities}.
\end{align*}
All parts are analyzed in a similar way, so we will show the complete process using the combination $\eqref{cubi-t7}\times\eqref{cubi-t17}$ as an example. Moreover, for simplicity we assume the additional $\hat{z}$-coefficients in the renormalization constants to be equal to zero, since the calculations are also similar. Using the definitions for the proposed parts and taking into account the common factor $2^{-4}$ from \eqref{cubi-t6} and the combinatorial factor $2$, since the contributions of the first and second types can be interchanged in the square of the operator $\mathrm{T}^{ab}$, we obtain
\begin{equation*}\label{cubi-t22}
\bigg(-\frac{1}{4}\int_{\mathbb{R}^6}\mathrm{d}^6y\,B_a(y)PS^{bc}(y,y)\mathrm{w}_4^{ab,c}\bigg)\times\mathrm{a}_0,
\end{equation*}
where the auxiliary integral is given by the equality
\begin{equation*}
\mathrm{a}_0=\int_{\mathrm{B}_{1/\sigma}}\mathrm{d}^6x\,
\bigg(\int_{\mathrm{B}_{1/\sigma}}\mathrm{d}^6z\,R_{0}^{\Lambda}(z)R_{0}^{\Lambda}(z-x)\bigg)
\bigg(\int_{\mathrm{B}_{1/\sigma}}\mathrm{d}^6u\,\Big(R_{0}^{\Lambda}(u)\Big)^2\theta(u-x)-\theta^{\mathrm{s}}(0)\theta(x)-\check{\theta}^{\mathrm{s}}(0)R_0^\Lambda(x)\bigg).
\end{equation*}
Next, using the definitions for the functions \eqref{cubi-r9} and \eqref{cubi-r11}, the integral \eqref{cubi-a12}, as well as an auxiliary addition and subtraction, after which the replacement occurs
\begin{equation*}
\theta(u-x)\to\int_{\mathrm{B}_{1/\sigma}}\mathrm{d}^6y\,R_0^\Lambda(u-y)R_0^\Lambda(y-x),
\end{equation*}
we obtain an equality of the form
\begin{equation}\label{cubi-t23}
\mathrm{a}_0=\bigg(\mathrm{I}_9-\check{\theta}^{\mathrm{s}}(0)\tau(0)-\theta^{\mathrm{s}}(0)\rho(0)\bigg)+\int_{\mathrm{B}_{1/\sigma}}\mathrm{d}^6u\,\Big(R_{0}^{\Lambda}(u)\Big)^2\mathrm{a}_1^{\sigma,1/\Lambda}(u),
\end{equation}
where the last function is given by the following integral
\begin{equation*}
\int_{\mathrm{B}_{1/\sigma}}\mathrm{d}^6z\int_{\mathrm{B}_{1/\sigma}}\mathrm{d}^6x\,R_{0}^{\Lambda}(z)R_{0}^{\Lambda}(z-x)
\int_{\mathbb{R}^6\setminus\mathrm{B}_{1/\sigma}}\mathrm{d}^6y\,
\Big(R_0^\Lambda(u-y)R_0^\Lambda(y-x)-R_0^\Lambda(y)R_0^\Lambda(y+u-x)\Big).
\end{equation*}
From the last representation it is seen that the first part of the coefficient $\mathrm{a}_0$ from \eqref{cubi-t23} completely repeats the coefficient in the second term of \eqref{cubi-t21}, therefore the remaining task is to show the finiteness of the second term in \eqref{cubi-t23}. At the same time, it is sufficient to consider the case $\Lambda=+\infty$, since any variant can be reduced to it by addition and subtraction, as well as the case $\sigma=1$, since this parameter can be removed by scaling. Let $\mathrm{a}_1^{\phantom{1}}(u)=\mathrm{a}_1^{1,0}(u)$. Next, we note that the variable $u\in\mathrm{B}_1$, while $y\in\mathbb{R}^6\setminus\mathrm{B}_1$, therefore, taking into account the presence of spherical averaging and formula \eqref{cubi-c11}, one can replace $R_0(u-y)$ by $R_0(y)$. Then, applying formula \eqref{cubi-c2} to the double integral over the variables $\{z,x\}$, we obtain the equality
\begin{equation*}
\mathrm{a}_1(u)\stackrel{\mathrm{g.s.}}{=}\frac{1}{2^6\pi^3}\int_{\mathbb{R}^6\setminus\mathrm{B}_1}\mathrm{d}^6y\,R_0(y)\Bigg(\frac{1}{6|y|^4}-\begin{cases}
	|u-y|^2/6-\ln(|u-y|),&|u-y|\leqslant1; \\
	\,\,\,\,\,\,\,\,\,\,\,\,\,\,\,1/(6|u-y|^4),  &|u-y|>1,
\end{cases}\Bigg).
\end{equation*}
Here the equality was used in a generalized sense, that is, implying the presence of the integral from the second part of \eqref{cubi-t23}. Using once again the presence of averaging, we note that in the range $|u-y|>1$, after the replacement $|u|^{-4}\to|u-y|^{-4}$, the functions cancel, so the equality can be rewritten in the form
\begin{equation*}
\mathrm{a}_1(u)\stackrel{\mathrm{g.s.}}{=}-\frac{1}{2^6\pi^3}\int_{\mathbb{R}^6}\mathrm{d}^6y\,R_0(y)\bigg(\frac{|u-y|^2}{6}-\ln(|u-y|)-\frac{1}{6|u-y|^4}\bigg)\chi(|y|\geqslant1)\chi(|u-y|\leqslant1),
\end{equation*}
where $\chi(\cdot)$ denotes the characteristic function of the set satisfying the inequality. We study the asymptotic behavior as $|u|\to+0$. Let further $|u|=r$, $|y|=s$, and denote the angle between the two vectors by $\phi$. Then, solving the two equations
\begin{align*}
|u+y|^2=s^2+2sr\cos(\phi)+r^2=1\,\,\,&\longrightarrow\,\,\, s_\pm(\phi,r)=r\cos(\phi)\pm\sqrt{1-r^2\sin^2(\phi)},\\
s_+^2(\phi,r)=1\,\,\,&\longrightarrow\,\,\, \cos(\phi_+(r))=r/2,
\end{align*}
passing to hyperspherical coordinates and denoting by the symbol $S_4=8\pi^2/3$ the area of the unit four-dimensional sphere, we obtain
\begin{equation}\label{cubi-t24}
	\mathrm{a}_1(u)\stackrel{\mathrm{g.s.}}{=}-\frac{1}{2^53\pi^4}
	\int_0^{\phi_+(r)}\mathrm{d}\phi\int_1^{s_+(\phi,r)}\mathrm{d}s\,\sin^4(\phi)s\bigg(\frac{|u+y|^2}{6}-\ln(|u+y|)-\frac{1}{6|u+y|^4}\bigg).
\end{equation}
Next it remains to note that as $r\to+0$ the following asymptotic expansions hold
\begin{equation*}
\frac{|u+y|^2}{6}-\ln(|u+y|)-\frac{1}{6|u+y|^4}=C(\phi)r^2+\mathcal{O}(r^3),\,\,\,
s_+(\phi,r)=1+r\cos(\phi)+\mathcal{O}(r^2),
\end{equation*}
and moreover uniformly in the remaining variables. After substituting such expansions into \eqref{cubi-t24}, as a result we obtain behavior that is proportional in the leading order to $r^3$. Consequently, the unregularized integral on the right-hand side of \eqref{cubi-t23} is finite and does not affect the singular coefficients. In restoring the $\hat{z}$-coefficients the reasoning is analogous. We note once again that the remaining relations can be proven in a similar way. At the same time, let us draw attention to the fact that in the case of $\eqref{cubi-t11}+\eqref{cubi-t14}$ and $\eqref{cubi-t12}+\eqref{cubi-t13}$ it is necessary to take into account the equality
\begin{equation*}
\int_{\mathrm{B}_{1/\sigma}}\mathrm{d}^6x\,\bigg(\int_{\mathrm{B}_{1/\sigma}}\mathrm{d}^6z\,\Big(R_{0}^{\Lambda}(z)\Big)^2R_0^\Lambda(z-x)-\theta(0)R_0^\Lambda(x)-2\check{\theta}(0)\delta(x)\bigg)
\stackrel{\mathrm{s.p.}}{=}0,
\end{equation*}
for \eqref{cubi-t15}, which in fact is a consequence of the auxiliary relation
\begin{equation*}
\int_{\mathbb{R}^6}\mathrm{d}^6y\,\Big(R_0^\Lambda(y)\Big)^2R_0^{\phantom{1}}(y-x)=\frac{1}{2^6\pi^6}
\begin{cases}
	\Lambda^6\Big(1/6+\int_{s\Lambda}^1\mathrm{d}t\,a(t)\Big)+(\Lambda^2/s^4)\int_0^{s\Lambda}\mathrm{d}t\,t^5a(t),&s\leqslant1/\Lambda; \\
	\hspace{60pt}\Lambda^2\alpha_3/s^4-1/(3s^6),  &s>1/\Lambda.
\end{cases}
\end{equation*}
Here, for convenience, the notation $|x|=s$ was used, as well as $\big(R_0^\Lambda(x)\big)^2=\Lambda^8a(s\Lambda)/(2^4\pi^6)$ in the region $|s|\leqslant1/\Lambda$. At the same time, in the region $|s|>1$ the square of the function $R_0^\Lambda(x)$ is equal to $(2^4\pi^6s^8)^{-1}$. The proof of the last relation consists in using spherical averaging \eqref{cubi-c11} and explicit one-dimensional integration.

\vspace{2mm}
\noindent\textbf{Part 2.} Let us now consider the diagram $\mathrm{d}_3$, the counterdiagram $\mathrm{cd}_5$, as well as the part of the counterdiagram $\mathrm{cd}_4$ in which the two-loop renormalization coefficients $\{Z_2, t_{2,2}, t_{3,2}\}$ are truncated as follows:
\begin{align}\label{cubi-t25}
	Z_{2}^{ab}&\to\Big(-\tau^{\mathrm{s}}(0)\check{\theta}(0)+\mathrm{I}_5+\mathrm{I}_7\Big)\mathrm{u}_3^{ab}+\mathrm{s}\big(\hat{z}_{3,1}^{ce\,\cdot}t_3^{ce\,\cdot}\big)^{ab}\check{\theta}(0),
	\\\label{cubi-t26}
	t_{2,2}^{ab}&\to\Big(-2\tau^{\mathrm{s}}(0)\theta(0)+\mathrm{I}_2\Big)\frac{\mathrm{u}_3^{ab}}{2}+\mathrm{s}\big(\hat{z}_{3,1}^{ce\,\cdot}t_3^{ce\,\cdot}\big)^{ab}\theta(0),\\\label{cubi-t27}
	t_{3,2}^{abc}&\to3\Big(\tau^{\mathrm{s}}(0)\tau(0)-\mathrm{I}_8\Big)\frac{(\mathrm{w}_3^{ac,b}+\mathrm{w}_3^{bc,a})}{3}-\mathrm{I}_1\frac{\mathrm{w}^{abc}_5}{2}-\big(\hat{z}_{3,1}^{eda}t_3^{dgb}t_3^{gec}+\hat{z}_{3,1}^{edb}t_3^{dga}t_3^{gec}\big)\tau(0).
\end{align}
The main idea of the proof of the absence of nonlocal singularities consists of two steps. First, it is necessary to show that the nonlocal contributions of the combination $\mathrm{d}_3/24+\mathrm{cd}_5/6$ are expressed only by the functionals \eqref{cubi-t3} and \eqref{cubi-t2}. Second, to verify that upon adding $-\mathrm{cd}_4/2$ with truncated coefficients the remaining nonlocalities cancel each other. Let us consider the main steps in more detail. For this purpose we define auxiliary functionals of the form
\begin{align}\label{cubi-t28}
\mathrm{T}_1^{abc}[G_\Lambda,G_\Lambda,G_\Lambda](u,x,y,z)&=t_3^{deg}
G_\Lambda^{da}(u,x)
G_\Lambda^{eb}(u,y)
G_\Lambda^{gc}(u,z),\\
\label{cubi-t31}
\mathrm{T}_2^{abc}[G_\Lambda,G_\Lambda,G_\Lambda](x,y,z)&=t_3^{ade}t_3^{bgh}t_3^{cfi}
G_\Lambda^{eg}(x,y)
G_\Lambda^{hf}(y,z)
G_\Lambda^{id}(z,x).
\end{align}
At the same time, if the argument in square brackets is omitted, it is precisely the functions $G_\Lambda$ that are implied. In this case the diagrams $\mathrm{d}_3$ and $\mathrm{cd}_5$ are written out as follows
\begin{align}
\label{cubi-t29}
\frac{\mathrm{d}_3}{24}-\,\frac{1}{24}\int_{\mathbb{R}^{6\times4}}\mathrm{d}^6u\mathrm{d}^6x\mathrm{d}^6y\mathrm{d}^6z\,
\mathrm{T}_1^{abc}(u,x,y,z)\mathrm{T}_2^{abc}(x,y,z)&=0,
\\
\label{cubi-t30}
\frac{\mathrm{cd}_5}{6}+\frac{1}{6}\int_{\mathbb{R}^{6\times2}}\mathrm{d}^6u\mathrm{d}^6x\,
\mathrm{T}_1^{abc}(u,x,x,x)\Big(\mathrm{w}_1^{abc}\tau^{\mathrm{s}}(0)-\hat{z}_{3,1}^{abc}\Big)&=0.
\end{align}
Next it is important to note that there are only two ways to obtain a nonlocal singular contribution in diagram $\mathrm{d}_3$ when substituting the corresponding expansions near the diagonal \eqref{cubi-r13} in place of the Green's functions.

In the first case, among the six internal lines there must exist a triangle made of three functions $R_0^\Lambda(\cdot)$. It is convenient to describe such a variant by the transition of the integral kernel
\begin{equation}\label{cubi-t32}
\mathrm{T}_2^{abc}(x,y,z)\longrightarrow
\mathrm{w}_1^{abc}R_0^\Lambda(x-y)R_0^\Lambda(y-z)R_0^\Lambda(z-x),
\end{equation}
where the Green's functions were replaced by the principal parts, see \eqref{cubi-r13}. Then, taking into account the shift of the variable, as well as removing the obviously "ultraviolet" finite parts, it is convenient to describe the singular part of the diagram $\mathrm{d}_3/24$ by the following functional
\begin{multline}\label{cubi-t33}
\frac{\mathrm{d}_3}{24}\longrightarrow\frac{\mathrm{p}_1}{6}=
\frac{1}{24}\int_{\mathrm{B}_{1/\sigma}^{3}}\mathrm{d}^6x\mathrm{d}^6y\mathrm{d}^6z\,
\bigg(\int_{\mathbb{R}^{6}}\mathrm{d}^6u\,\hat{\mathrm{T}}_1^{abc}(u,x,y,z)\bigg)\times\\\times
\mathrm{w}_1^{abc}R_0^\Lambda(x-y)R_0^\Lambda(y-z)R_0^\Lambda(z-x),
\end{multline}
\begin{equation*}
\hat{\mathrm{T}}_1^{abc}(u,x,y,z)=
\sum_{f,g,h}\mathrm{T}_1^{abc}[f,g,h](u,x+u,y+u,z+u)e(f,g,h),
\end{equation*}
where the functions $f,g,h$ in the sum are understood to be individual terms from expansion \eqref{cubi-r13}, and the summation runs over all possible combinations except $f=g=h=R_0^\Lambda$. The combinatorial factor $e(f,g,h)$ is equal to $3$ if two of the three functions are equal to $R_0^\Lambda$, and is equal to $6$ in the remaining cases. Next it is important to note that the combinations of parts of the Green's functions that are integrable near the diagonal admit contraction (re-expansion) of the arguments $y\to x$ and $z\to x$. Such parts are completely canceled by analogous contributions from $\mathrm{cd}_5/6$. If, however, the combination of functions is nonlocal and at the same time leads to a singularity upon integration, then such parts from $\mathrm{p}_1/6$ are expressed as a linear combination of the functionals from \eqref{cubi-t3} and \eqref{cubi-t2}. At the same time, they are not canceled by analogous contributions from $\mathrm{cd}_5/6$, but are supplemented by them. And only then they are canceled in total by the nonlocal singular contributions from $-\mathrm{cd}_4/2$ with truncated coefficients, that is, with \eqref{cubi-t25}, \eqref{cubi-t26}, as well as the first and third parts of \eqref{cubi-t27}. As an example, let us demonstrate the process in the case of the functional $\hat{\mathrm{J}}^{ab}_1$:
\begin{equation*}
\left.
\begin{aligned}
\frac{\mathrm{d}_3}{24}&\longrightarrow \frac{\hat{\mathrm{J}}^{ab}_1\mathrm{u}_3^{ab}}{4}
\int_{\mathrm{B}_{1/\sigma}^{3}}\mathrm{d}^6x\mathrm{d}^6y\mathrm{d}^6z\,
R_0^\Lambda(x-y)R_0^\Lambda(y-z)R_0^\Lambda(z-x)R_0^\Lambda(x)R_0^\Lambda(z)
\\
\frac{\mathrm{cd}_5}{6}&\longrightarrow\frac{\hat{\mathrm{J}}^{ab}_1}{2}t_3^{ace}t_{3,1}^{ceb}\theta(0)
\\
-\frac{\mathrm{cd}_4}{2}&\longrightarrow-\frac{ \hat{\mathrm{J}}^{ab}_1}{2}\bigg(\Big(-2\tau^{\mathrm{s}}(0)\theta(0)+\mathrm{I}_2\Big)\frac{\mathrm{u}_3^{ab}}{2}+\mathrm{s}\big(\hat{z}_{3,1}^{ce\,\cdot}t_3^{ce\,\cdot}\big)^{ab}\theta(0)\bigg)
\end{aligned}
\right\}\stackrel{\mathrm{s.p.}}{=}0,
\end{equation*}
where the equality of singular parts with the functional from Section \ref{cub:sec:1:3} of the form was used
\begin{equation*}
\int_{\mathrm{B}_{1/\sigma}^{3}}\mathrm{d}^6x\mathrm{d}^6y\mathrm{d}^6z\,
R_0^\Lambda(x-y)R_0^\Lambda(y-z)R_0^\Lambda(z-x)R_0^\Lambda(x)R_0^\Lambda(z)
\stackrel{\mathrm{s.p.}}{=}\mathrm{I}_2.
\end{equation*}
As an explanation, we note that the left-hand side of the last relation can be reduced to the right-hand side by adding and subtracting the following three terms
\begin{align*}
\pm&\int_{\mathbb{R}^6\setminus\mathrm{B}_{1/\sigma}}\mathrm{d}^6x\int_{\mathbb{R}^6}\mathrm{d}^6y\int_{\mathrm{B}_{1/\sigma}}\mathrm{d}^6z\,
	R_0^\Lambda(x-y)R_0^\Lambda(y-z)R_0^\Lambda(z-x)R_0^\Lambda(x)R_0^\Lambda(z)
\\\pm&\int_{\mathrm{B}_{1/\sigma}}\mathrm{d}^6x\bigg(\int_{\mathbb{R}^6\setminus\mathrm{B}_{1/\sigma}}\mathrm{d}^6y\int_{\mathrm{B}_{1/\sigma}}\mathrm{d}^6z\,
	R_0^\Lambda(x-y)R_0^\Lambda(y-z)R_0^\Lambda(z-x)R_0^\Lambda(x)R_0^\Lambda(z)-\\&\hspace{70pt}-
	\int_{\mathbb{R}^6\setminus\mathrm{B}_{1/\sigma}}\mathrm{d}^6y\int_{\mathrm{B}_{1/\sigma}}\mathrm{d}^6z\,
R_0^\Lambda(x-y)R_0^\Lambda(y)R_0^\Lambda(z-x)R_0^\Lambda(x)R_0^\Lambda(z)\bigg)
\\\mp&\int_{\mathbb{R}^6\setminus\mathrm{B}_{1/\sigma}}\mathrm{d}^6x\int_{\mathbb{R}^6}\mathrm{d}^6y\int_{\mathrm{B}_{1/\sigma}}\mathrm{d}^6z\,
	R_0^\Lambda(x-y)R_0^\Lambda(y)R_0^\Lambda(z-x)R_0^\Lambda(x)R_0^\Lambda(z),
\end{align*}
each of which is finite upon removal of the regularization. It is quite easy to verify this in the unregularized case using explicit formulas from Section \eqref{cub:sec:1:1} and the substitution $\sigma=1$. At the same time, the second part is finite precisely in the sum, since individually the integrals contain logarithmic singularities.

The second case corresponds to the situation in which a triangle made of the functions $R_0^\Lambda$ cannot be formed. Taking into account that the diagram must contain nonlocal functions and singularities, we obtain the following substitutions
\begin{align*}
\mathrm{T}_1^{abc}(u,x+u,y+u,z+u)&\longrightarrow
t_3^{aec}
R_0^\Lambda(x)
PS^{eb}(u,u)
R_0^\Lambda(z),
\\
\mathrm{T}_2^{abc}(x+u,y+u,z+u)&\longrightarrow
t_3^{ade}t_3^{beh}t_3^{chi}t_3^{idg}B_g(y)
R_0^\Lambda(x-y)
R_0^\Lambda(y-z)
\theta(z-x)\times(-1),
\end{align*}
taking into account which the diagram is transformed as follows
\begin{multline}\label{cubi-t34}
\frac{\mathrm{d}_3}{24}\longrightarrow \mathrm{p}_2=-\frac{\mathrm{w}_5^{abc}}{4}
\bigg(\int_{\mathbb{R}^{6}}\mathrm{d}^6u\,PS^{ab}(u,u)B_c(u)\bigg)\times\\\times
\int_{\mathrm{B}_{1/\sigma}^{\times3}}\mathrm{d}^6x\mathrm{d}^6y\mathrm{d}^6z\,
\Big(R_0^\Lambda(x)R_0^\Lambda(x-y)R_0^\Lambda(y-z)R_0^\Lambda(z)\theta(z-x)\Big),
\end{multline}
where the combinatorial factor $6$ is singled out separately. Next, noting that the expansion in singularities for the last integral has the same form as for $\mathrm{I}_1$ from Section \ref{cub:sec:1:3}, we obtain
\begin{equation*}
\mathrm{p}_2\stackrel{\mathrm{s.p.}}{=}-\frac{\mathrm{w}_5^{abc}}{4}\hat{\mathrm{J}}^{abc}_3\mathrm{I}_1.
\end{equation*}
Consequently, $\mathrm{p}_2$ cancels the nonlocal singular contribution in the diagram $-\mathrm{cd}_4/2$ corresponding to the second term of the coefficient \eqref{cubi-t27}. Thus, the absence of nonlocal terms in the second part is also shown. We note additionally that the diagram $-\mathrm{cd}_4/2$, upon replacing the renormalization coefficients by the $\hat{z}_{i,2}$-parts, which are finite by construction, contains only finite nonlocal contributions. As a result, the absence of nonlocal singular parts in the right-hand side of \eqref{cubi-b32} is shown completely.

\subsection{Third correction: local part}\label{sec-gr3}
Consider the first derivative $-\sigma\partial_\sigma=\partial_L$ of the diagram $\mathrm{cd}_3$. Since only the densities of the vertices depend on the parameter $\sigma$, the object is written analytically as follows
\begin{equation*}
\frac{\partial_L\mathrm{cd}_3}{2}=
\int_{\mathbb{R}^6}\mathrm{d}^6x\int_{\mathbb{R}^6}\mathrm{d}^6y\,
\Big(
\big(Z_1^{ab}A_0^\Lambda(x)+t_{2,1}^{ab}+t_{3,1}^{abd}B_d(x)\big)G_\Lambda^{bc}(x,y)
\big(\dot{Z}_1^{ce}A_0^\Lambda(y)+\dot{t}_{3,1}^{ceg}B_g(y)\big)G_\Lambda^{ea}(y,x)
\Big).
\end{equation*} 
Note that in the vertices, by adding and subtracting, one can form the complete operator $\delta^{ab}A_0^\Lambda+t_3^{abd}B_d$, which, when acting on the regularized Green's function $G_\Lambda^{bc}$, gives $\delta^{ac}\delta(x-y)$. Next, it is convenient to single out two special contributions in the last representation
\begin{align*}
\mathrm{cd}_{3,1}&=
\int_{\mathbb{R}^6}\mathrm{d}^6x\int_{\mathbb{R}^6}\mathrm{d}^6y\,
\Big(
\big(Z_1^{ab}A_0^\Lambda(x)+t_{2,1}^{ab}+t_{3,1}^{abd}B_d(x)\big)G_\Lambda^{bc}(x,y)
\big(\dot{t}_{3,1}^{ceg}-\dot{Z}_1^{ch}t_3^{heg}\big)B_g(y)G_\Lambda^{ea}(y,x)
\Big),
\\
\mathrm{cd}_{3,2}&=
\int_{\mathbb{R}^6}\mathrm{d}^6x\,
\Big(
\big(t_{2,1}^{ab}+t_{3,1}^{abd}B_d(x)-Z_1^{ae}t_3^{edb}B_d(x)\big)G_\Lambda^{bc}(x,x)
\dot{Z}_1^{ca}
\Big),
\end{align*}
and exclude the remainder, which is in fact a divergence and does not depend on the background field, from consideration, since it can be removed by an auxiliary subtraction. In a similar way, we split the derivative for the diagram $\mathrm{cd}_2$
\begin{equation*}
\partial_L\mathrm{cd}_2\longrightarrow
\begin{cases*}
\mathrm{cd}_{2,1}\,\,\mbox{with the vertex}\,\,\big(\dot{t}_{3,1}^{abg}-\dot{Z}_1^{ac}t_3^{bcg}\big)B_g;
\\
\mathrm{cd}_{2,2}\,\,\mbox{with the vertex}\,\,\dot{Z}_1^{ac}\big(\delta^{cb}A_0^\Lambda+t_3^{abd}B_d\big).
\end{cases*}
\end{equation*}
As a result, the study of the derivatives for the three-loop correction reduces to considering the following combinations from the right-hand side of \eqref{cubi-b32}:
\begin{equation*}
-\partial_L\mathrm{cd}_4/2,\,\,\,
\partial_L\mathrm{cd}_5/6,\,\,\,
-\mathrm{cd}_{2,1}/4+\mathrm{cd}_{3,1}/2,\,\,\,
-\mathrm{cd}_{2,2}/4+\mathrm{cd}_{3,2}/2.
\end{equation*}

\noindent\textbf{Part 1.} It contains the result for the first derivative ($-\sigma\partial_\sigma$) of the counterdiagram $-\mathrm{cd}_4/2$ with respect to the auxiliary parameter $\sigma$. Since differentiation acts only on the renormalization coefficients, the calculation process reduces to using the already known result for the counterdiagram $\mathrm{cd}_1$ from \eqref{cubi-t4} by the substitutions $Z_1\to\dot{Z}_2$, $t_{2,1}\to\dot{t}_{2,2}$, and $t_{3,1}\to\dot{t}_{3,2}$. The final answer is as follows

\begin{align}\label{cubi-t36}
\frac{-\partial_L\mathrm{cd}_4-\varkappa_3}{2}\stackrel{\mathrm{s.p.}}{=}
	&-\frac{1}{2}\Big(\dot{t}_{3,2}^{bba}R_0^\Lambda(0)-\dot{Z}_2^{bc}t_3^{abc}R_0^\Lambda(0)-\dot{t}_{2,2}^{bc}t_3^{abc}\theta(0)\Big)S_a\\&+\frac{1}{2}\Big(\dot{t}_{3,2}^{cea}t_3^{ceb}\theta(0)-\dot{Z}_2^{cd}t_3^{dea}t_3^{ecb}\theta(0)-\dot{t}_{2,2}^{ce}t_3^{eda}t_3^{dcb}\tau(0)\Big)S_{ab}\\&+\frac{1}{2}\Big(\dot{t}_{3,2}^{cea}t_3^{ceb}\check{\theta}(0)-\dot{Z}_2^{cd}t_3^{dea}t_3^{ecb}\check{\theta}(0)-\dot{t}_{2,2}^{ce}t_3^{eda}t_3^{dcb}\check{\tau}(0)\Big)S_{0,ab}
	\\&-\frac{1}{2}\Big(\dot{t}_{3,2}^{eda}t_3^{dgb}t_3^{gec}\tau(0)-\dot{Z}_2^{eh}t_3^{eda}t_3^{dgb}t_3^{ghc}\tau(0)-\dot{t}_{2,2}^{eh}t_3^{hda}t_3^{dgb}t_3^{gec}\rho(0)\Big)S_{abc}\\&-\frac{1}{2}\dot{t}^{ab}_{2,2}\hat{\mathrm{J}}_1^{ab}-\frac{1}{2}
	\Big(\dot{t}_{3,2}^{abc}-\dot{Z}_2^{ae}t_3^{ebc}\Big)\hat{\mathrm{J}}_3^{abc}.
\end{align}
It is clear that the last formula can be rewritten in an equivalent form in which the auxiliary operator $\mathrm{r_1}$ acts on the expansion in singularities \eqref{cubi-t4}, transforming the first renormalization coefficients as follows: $Z_1\to\dot{Z}_2$, $t_{2,1}\to\dot{t}_{2,2}$, and $t_{3,1}\to\dot{t}_{3,2}$.

\vspace{2mm}
\noindent\textbf{Part 2.} We assign to the second group the first derivative for the counterdiagram $\mathrm{cd}_5/6$. One can immediately note that, since the derivative $\partial_Lt_{3,1}^{abc}$ is finite, the method for calculating singularities completely coincides with the one used in \eqref{cubi-t1}. Moreover, one can note that the answer can be obtained precisely from formula \eqref{cubi-t1} for the diagram $\mathrm{d}_1$ by replacing one of the internal symbols $t_3^{abc}$ (namely, one not attached to the background field) by $\dot{t}_{3,1}^{abc}$ and additionally dividing by $6$. Since the diagram $\mathrm{d}_1$ consists of two vertices and, accordingly, has two internal symbols, the answer can be obtained by applying the operator $\mathrm{r_{in}}$, which successively replaces all internal symbols $t_3^{abc}$ by $\dot{t}_{3,1}^{abc}$, to the expansion in singularities for the diagram $\mathrm{d}_1/12$ from \eqref{cubi-t1}. As a result, we obtain
\begin{align}\label{cubi-t37}
\frac{\partial_L\mathrm{cd}_5-\varkappa_4}{6}\stackrel{\mathrm{s.p.}}{=}
&-\frac{1}{4}\mathrm{I}_3^{\phantom{1}}\mathrm{r_{in}}(\mathrm{v}_2^{a})S_a
+\frac{1}{4}\Big(\mathrm{I}_2^{\phantom{1}}\mathrm{r_{in}}(\mathrm{u}_3^{ab})+\mathrm{I}_4^{\phantom{1}}\mathrm{r_{in}}(\mathrm{u}_2^{ab})\Big)S_{ab}\\&+\frac{1}{4}\Big(2\mathrm{I}_5^{\phantom{1}}\mathrm{r_{in}}(\mathrm{u}_3^{ab})
+\mathrm{I}_6^{\phantom{1}}\mathrm{r_{in}}(\mathrm{u}_2^{ab})+2\mathrm{I}_7^{\phantom{1}}\mathrm{r_{in}}(\mathrm{u}_3^{ab})\Big)S_{0,ab}
\\&-\frac{1}{12}\Big(\mathrm{I}_1^{\phantom{1}}\mathrm{r_{in}}(\mathrm{w}_5^{abc})+6\mathrm{I}_8^{\phantom{1}}\mathrm{r_{in}}(\mathrm{w}_3^{abc})+3\mathrm{I}_9^{\phantom{1}}\mathrm{r_{in}}(\mathrm{w}_4^{abc})\Big)S_{abc}\\&+\frac{\theta(0)}{4}\mathrm{r_{in}}(\mathrm{u}^{ab}_1)\hat{\mathrm{J}}_1^{ab}+\frac{\check{\theta}(0)}{4}\mathrm{r_{in}}(\mathrm{u}^{ab}_1)\hat{\mathrm{J}}_2^{ab}-\frac{\tau(0)}{2}\mathrm{r_{in}}(\mathrm{w}^{abc}_1)\hat{\mathrm{J}}_3^{abc}.
\end{align}

\vspace{2mm}
\noindent\textbf{Part 3.} The third part contains the combination $-\mathrm{cd}_{2,1}/4+\mathrm{cd}_{3,1}/2$. At the same time, since the derivative of the first renormalization coefficient is finite, the analysis of the diagram $\mathrm{cd}_{2,1}$ is similar to that used in \eqref{cubi-t1}. However, there is one significant difference from $\mathrm{d}_1$, since one of the regularized Green's functions $G_\Lambda^{ab}(x,y)$ is replaced by the functional
\begin{equation}\label{cubi-t38}
\int_{\mathbb{R}^6}\mathrm{d}^6z\,
G_\Lambda^{ac}(x,z)
\big(\dot{t}_{3,1}^{ceg}-\dot{Z}_1^{ch}t_3^{heg}\big)B_g(z)
G_\Lambda^{eb}(z,y).
\end{equation}
Nevertheless, new nonlocal singularities, apart from those presented in \eqref{cubi-t3} and \eqref{cubi-t2}, do not arise, since the same functional is present in the counterdiagram $\mathrm{cd}_{3,1}$. Carrying out the reasoning as in Section \ref{sec-gr2}, one can verify that the new nonlocal singular parts cancel each other. Passing to the remaining singular contributions, it is convenient to note that the answer can be obtained from the singular expansion for the combination $\mathrm{d}_1/12-\mathrm{cd}_1/2$ by applying the operator $\mathrm{r_{out}}$, which successively replaces all symbols $t_3^{abc}$ with external indices (that is, those that are attached to the background field) by the combination $\dot{t}_{3,1}^{abc}-\dot{Z}_1^{ah}t_3^{hbc}$. In this case, the external index in the last combination is precisely the index "$c$". Let us explain the calculations using the example of the "mass" singular contribution with the functional $S_{ab}$. 

\vspace{2mm}
\noindent1) On the one hand, considering the diagram $\mathrm{d}_1/12$ and using expansion \eqref{cubi-t1}, we obtain the coefficient for the functional $S_{ab}$ of the form $\mathrm{u}_2^{ab}\mathrm{I}_4/4+\mathrm{u}_3^{ab}\mathrm{I}_2/4$. Next, applying the operator $\mathrm{r_{out}}$ to the combinations of symbols, we obtain the final answer in the form
\begin{multline}\label{cubi-t39}
\frac{\mathrm{I}_4}{4}\mathrm{u}_1^{eg}\bigg(t_3^{ead}\Big(-\dot{t}_{3,1}^{dgb}+\dot{Z}_1^{dh}t_3^{hgb}\Big)+\Big(-\dot{t}_{3,1}^{eda}+\dot{Z}_1^{eh}t_3^{hda}\Big)t_3^{dgb}\bigg)+\\
+\frac{\mathrm{I}_2}{4}\bigg(\mathrm{w}_1^{aeg}\Big(-\dot{t}_{3,1}^{egb}+\dot{Z}_1^{eh}t_3^{hgb}\Big)+
\Big(-\dot{t}_{3,1}^{ega}+\dot{Z}_1^{eh}t_3^{hga}\Big)\mathrm{w}_1^{egb}\bigg).
\end{multline}
\noindent2) On the other hand, tracking the contribution proportional to $S_{ab}$ in the counterdiagram $-\mathrm{cd}_{2,1}/4$, we note that only two variants are possible. The first case contains combinations where both external lines follow from the functional \eqref{cubi-t38}, while the two remaining Green's functions in $\mathrm{cd}_{2,1}$ are replaced by the principal part from \eqref{cubi-r13}, and in this case the contribution is obtained
\begin{equation*}
-\frac{\mathrm{I}_4}{4}\times\bigg(t_3^{ead}\Big(\dot{t}_{3,1}^{dgb}-\dot{Z}_1^{dh}t_3^{hgb}\Big)+\Big(\dot{t}_{3,1}^{eda}+\dot{Z}_1^{eh}t_3^{hda}\Big)t_3^{dgb}\bigg)\times\mathrm{u}_1^{eg},
\end{equation*}
which completely coincides with the first part of \eqref{cubi-t39}. In the second case, one external line is contained in the functional \eqref{cubi-t38}, and the second one in one of the remaining two Green's functions. Then, taking into account the combinatorial factor $2$, the second part of \eqref{cubi-t39} is obtained. No other combinations arise.

\vspace{2mm}
\noindent In a similar way, one can show the equality for other combinations as well, including for the diagrams $\mathrm{cd}_1$ and $\mathrm{cd}_{3,1}$. For convenience, in formulating the answers, we rewrite the singular part of the combination $\mathrm{d}_1/12-\mathrm{cd}_1/2$ using the general form of the renormalization coefficients, then
\begin{align}\label{cubi-t40}
-\mathrm{cd}_{2,1}/4+\mathrm{cd}_{3,1}/2-\kappa_5\stackrel{\mathrm{s.p.}}{=}
	\mathrm{r_{out}}(t_{1,2}^a)S_a&+\frac{1}{2}\mathrm{r_{out}}(t_{2,2}^{ab})S_{ab}+\frac{1}{2}\mathrm{r_{out}}(Z_2^{ab})S_{0,ab}\\&\nonumber
	+\frac{1}{3!}\mathrm{r_{out}}(t_{3,2}^{abc})S_{abc}
	-\frac{1}{2}\tau(0)\mathrm{r_{out}}\big(\mathrm{w}^{abc}_1\big)\hat{\mathrm{J}}_3^{abc}.
\end{align}
Note that in the last formula the operator $\mathrm{r_{out}}$, by definition, acts precisely on the symbols $t_3$ with one external line, which is attached to the background field, while leaving the renormalization coefficients $Z_1$ and $t_{i,1}$ untouched. This leads to the fact, see the answers for \eqref{cubi-t1} and \eqref{cubi-t4}, that the functionals $\hat{\mathrm{J}}_1^{ab}$ and $\hat{\mathrm{J}}_2^{ab}$ are absent in the last formula, since they do not contain a separately singled-out background field to which the symbols $t_3$ should be attached. At the same time, in the case of the functional $\hat{\mathrm{J}}_3^{abc}$, only the part present in formula \eqref{cubi-t1} remains.

\vspace{2mm}
\noindent\textbf{Part 4.} The last part contains the combination $-\mathrm{cd}_{2,2}/4+\mathrm{cd}_{3,2}/2$. The derivation of the relation for it almost completely repeats the main steps for the third part, with the only difference that instead of the operator $\mathrm{r_{out}}$ it is necessary to use the operator $\mathrm{r_z}$, which transforms the internal (those not attached to the background fields) symbols $t_3$ and the coefficients $Z_1$ and $t_{i,1}$ according to the following rules:
\begin{align*}
t_3^{abc}&\longrightarrow-\frac{1}{2}\Big(t_3^{abe}\dot{Z}_1^{ec}+t_3^{aec}\dot{Z}_1^{eb}+t_3^{ebc}\dot{Z}_1^{ea}\Big),
\\
t_{3,1}^{abc}B_c&\longrightarrow-\frac{1}{2}\Big(t_{3,1}^{aec}\dot{Z}_1^{eb}+t_{3,1}^{bec}\dot{Z}_1^{ea}\Big)B_c,
\\
t_{2,1}^{ab}&\longrightarrow-\frac{1}{2}\Big(t_{2,1}^{ae}\dot{Z}_1^{eb}+t_{2,1}^{be}\dot{Z}_1^{ea}\Big),
\\
Z_1^{ab}&\longrightarrow-\frac{1}{2}\Big(Z_1^{ae}\dot{Z}_1^{eb}+Z_1^{be}\dot{Z}_1^{ea}\Big).
\end{align*}
Then, using the expansion near the diagonal for the Green's functions and the general considerations from the calculation of the third part, the answer can be written out as follows
\begin{align}\label{cubi-t42}
	-\mathrm{cd}_{2,2}/4&+\mathrm{cd}_{3,2}/2-\kappa_5\stackrel{\mathrm{s.p.}}{=}
	\mathrm{r_{z}}(t_{1,2}^a)S_a+\frac{1}{2}\mathrm{r_{z}}(t_{2,2}^{ab})S_{ab}+\frac{1}{2}\mathrm{r_{z}}(Z_2^{ab})S_{0,ab}
	+\frac{1}{3!}\mathrm{r_{z}}(t_{3,2}^{abc})S_{abc}\\&\nonumber+\mathrm{r_{z}}\Big(\theta(0)\mathrm{u}^{ab}_1/4-t^{ab}_{2,1}/2\Big)\hat{\mathrm{J}}_1^{ab}
	+\frac{1}{4}\check{\theta}(0)\mathrm{r_{z}}(\mathrm{u}^{ab}_1)\hat{\mathrm{J}}_2^{ab}
	-\frac{1}{2}\mathrm{r_{z}}\Big(\tau(0)\mathrm{w}^{abc}_1+t_{3,1}^{abc}-Z_1^{ae}t_3^{ebc}\Big)\hat{\mathrm{J}}_3^{abc}.
\end{align}
Thus, all singular contributions have been found. Next, it is necessary to verify that the total coefficient for the nonlocal functionals \eqref{cubi-t3} and \eqref{cubi-t2} contains no singular part. For this purpose, we first write out the combination for $\hat{\mathrm{J}}_1^{ab}$:
\begin{equation}
-\frac{1}{2}\dot{t}_{2,2}^{ab}+\frac{\theta(0)}{4}\mathrm{r_{in}}(\mathrm{u}^{ab}_1)+\mathrm{r_{z}}\Big(\theta(0)\mathrm{u}^{ab}_1/4-t^{ab}_{2,1}/2\Big).
\end{equation}
Next, using the definitions of the operators, we transform each term:
\begin{align}
-\frac{1}{2}\dot{t}_{2,2}^{ab}&\stackrel{\mathrm{s.p.}}{=}
-\partial_L\Big(-\check{\theta}^{\mathrm{s}}(0)\theta(0)-\theta^{\mathrm{s}}(0)\tau(0)+\mathrm{I}_4\Big)\frac{\mathrm{u}_2^{ab}}{4}+\partial_L\Big(2\tau^{\mathrm{s}}(0)\theta(0)-\mathrm{I}_2\Big)\frac{\mathrm{u}_3^{ab}}{4},\\
\frac{\theta(0)}{4}\mathrm{r_{in}}(\mathrm{u}^{ab}_1)&\stackrel{\mathrm{s.p.}}{=}
-\frac{\theta(0)}{2}\partial_L\tau(0)\mathrm{u}_3^{ab},
\\
\mathrm{r_{z}}\Big(\theta(0)\mathrm{u}^{ab}_1/4-t^{ab}_{2,1}/2\Big)&\stackrel{\mathrm{s.p.}}{=}-\frac{\theta(0)}{4}\partial_L\check{\theta}(0)\mathrm{u}_2^{ab}.
\end{align}
Summing up, we verify that the linear combination contains no singular coefficients.
The remaining two combinations for $\hat{\mathrm{J}}_2^{ab}$ and $\hat{\mathrm{J}}_3^{abc}$ must be considered together, since separately they do not cancel. This is due to the fact that the functional $\hat{\mathrm{J}}_2^{ab}$ can be transformed to the form $-t_3^{egb}\hat{\mathrm{J}}_3^{aeg}$, as was done in Section \ref{sec-gr1} after formula \eqref{cubi-t4}. As a result, proceeding analogously, we obtain the relation
\begin{multline*}
-\bigg(\frac{\check{\theta}(0)}{4}\mathrm{r_{in}}(\mathrm{u}^{ae}_1)+\frac{1}{4}\check{\theta}(0)\mathrm{r_{z}}(\mathrm{u}^{ae}_1)\bigg)t_3^{ebc}
-\frac{1}{2}\Big(\dot{t}_{3,2}^{abc}-\dot{Z}_2^{ae}t_3^{ebc}\Big)-\\-\frac{\tau(0)}{2}\mathrm{r_{in}}(\mathrm{w}^{abc}_1)-\frac{1}{2}\tau(0)\mathrm{r_{out}}\big(\mathrm{w}^{abc}_1\big)-\frac{1}{2}\mathrm{r_{z}}\Big(\tau(0)\mathrm{w}^{abc}_1+t_{3,1}^{abc}-Z_1^{ae}t_3^{ebc}\Big)\stackrel{\mathrm{s.p.}}{=}0.
\end{multline*}
In this case the combination is attached to the background field by the index "$c$". Thus, the absence of singular nonlocal terms is shown. Next, collecting all the answers together and introducing the total combined operator $\mathrm{r}=\mathrm{r}_1+\mathrm{r_{in}}+\mathrm{r_{out}}+\mathrm{r_z}$, we obtain the answers for the first derivative of the third renormalization coefficients in the form stated in Theorem \ref{cubbi-t1}.

\section{Auxiliary relations}
\label{cub:sec:1}

\subsection{General relations}
\label{cub:sec:1:1}
In this section we present the answers for the basic integrals from the asymptotic expansions. Such integrals can be representable as convolutions of the principal part of the unregularized Green's function $R_0(x)$, monomials of the form $x^\mu$ and $|x|^2$, as well as their mixed products. Comments on the calculations are given at the end of the section, however, we note at once that in fact all calculations are based on the use of one basic formula presented in the work \cite{Ivanov-2022},
	\begin{equation}\label{cubi-c11}
\frac{1}{\pi^3}\int_{\mathrm{S}^5}\mathrm{d}^5\sigma(\hat{y})\,R_0(x-t\hat{y})=\frac{1}{4\pi^3}
\begin{cases}
	1/t^4,&s\leqslant t; \\
	1/s^4,  &s>t.
\end{cases}
	\end{equation}
Here $s=|x|$, $t>0$, $\hat{y}=y/|y|$, $\mathrm{d}^5\sigma(\hat{y})$ is the standard measure on the unit sphere $\mathrm{S}^5$ centered at the origin. We note that the function $R_0(x)$ averaged over a sphere of radius $t$ coincides with $R_0(x)$ for $|x|\geqslant t$. Now we write out all the necessary integrals:
\begin{flalign}
		\label{cubi-c111}
		&\int_{\mathrm{B}_1}\mathrm{d}^6y\,R_0(x-y)=\frac{1}{4\pi^3}
		\begin{cases}
			1/2-s^2/3,&s\leqslant1; \\
			\,\,\,\,\,1/(6s^4),  &s>1,
		\end{cases}&&
\end{flalign}
\vspace{-10pt}
\begin{flalign}
	\label{cubi-c1}
&\int_{\mathrm{B}_1}\mathrm{d}^6y\,R_0(x-y)R_0(y)=\frac{1}{2^4\pi^3}
\begin{cases}
	1/s^{2}-1/2,&s\leqslant1; \\
	\,\,\,\,\,1/(2s^4),  &s>1,
\end{cases}&&
\end{flalign}
\vspace{-10pt}
\begin{flalign}
	\label{cubi-c2}
&\int_{\mathrm{B}_1}\mathrm{d}^6y\int_{\mathrm{B}_1}\mathrm{d}^6z\,R_0(x-y)R_0(y-z)R_0(z)=\frac{1}{2^6\pi^3}
\begin{cases}
	s^2/6-\ln(s),&s\leqslant1; \\
	\,\,\,\,\,1/(6s^4),  &s>1,
\end{cases}&&
\end{flalign}
\vspace{-10pt}
\begin{flalign}
	\label{cubi-c3}
&\int_{\mathrm{B}_1^{\times3}}\mathrm{d}^6y\mathrm{d}^6z\mathrm{d}^6u\,R_0(x-y)R_0(y-z)R_0(z-u)R_0(u)=\frac{1}{2^8\pi^3}
\begin{cases}
	\frac{7}{24}-\frac{2s^2}{9}-\frac{s^4}{48}+\frac{s^2}{3}\ln(s),&s\leqslant1; \\
	\,\,\,\,\,\,\,\,\,\,\,\,\,\,\,\,\,\,\,\,\,7/(144s^4),  &s>1,
\end{cases}&&
\end{flalign}
\vspace{-10pt}
\begin{flalign}
	\label{cubi-c4}
&\int_{\mathrm{B}_1}\mathrm{d}^6y\,R_0(x-y)(x-y)^\mu R_0(y)=\frac{x^\mu}{2^4\pi^3}
\begin{cases}
	\,\,\,\,\,1/(2s^{2})-1/6,&s\leqslant1; \\
	1/(2s^4)-1/(6s^6),  &s>1,
\end{cases}&&
\end{flalign}
\vspace{-10pt}
\begin{flalign}
	\label{cubi-c5}
	&	\int_{\mathrm{B}_1}\mathrm{d}^6y\,R_0(x-y)(-y^\mu) R_0(y)=\frac{x^\mu}{2^4\pi^3}
		\begin{cases}
		-1/(2s^{2})+1/3,&s\leqslant1; \\
		\,\,\,\,\,\,\,\,\,-1/(6s^6),  &s>1,
		\end{cases}&&
\end{flalign}
\vspace{-10pt}
\begin{flalign}
	\label{cubi-c6}
&\int_{\mathrm{B}_1}\mathrm{d}^6y\,R_0(x-y)(-x_\mu y^\mu) R_0(y)=\frac{1}{2^4\pi^3}
\begin{cases}
	-1/2+s^2/3,&s\leqslant1; \\
	\,\,\,\,\,-1/(6s^4),  &s>1,
\end{cases}&&
\end{flalign}
\vspace{-10pt}
\begin{flalign}
&\int_{\mathrm{B}_1}\mathrm{d}^6y\,R_0(x-y)|y|^2 R_0(y)=\frac{1}{2^4\pi^3}
\begin{cases}
	1/4-\ln(s),&s\leqslant1; \\
	\,\,\,\,\,1/(4s^4),  &s>1,
\end{cases}&&\label{cubi-c7}
\end{flalign}
\vspace{-10pt}
\begin{flalign}
	\label{cubi-c8}
&\int_{\mathrm{B}_1}\mathrm{d}^6y\,R_0(x-y)|x-y|^2 R_0(y)=\frac{1}{2^4\pi^3}
\begin{cases}
	\,1/4+s^2/6-\ln(s),&s\leqslant1; \\
	1/(2s^2)-1/(12s^4),  &s>1,
\end{cases}&&
\end{flalign}
\vspace{-10pt}
\begin{flalign}
	\label{cubi-c9}
&\frac{1}{\pi^3}\int_{\mathrm{S}^5}\mathrm{d}^5\sigma(\hat{y})\,R_0(x-\hat{y})(x-\hat{y})^\mu=\frac{x^\mu}{4\pi^3}
\begin{cases}
	\,\,\,\,\,\,\,\,\,\,\,\,\,1/3,&s\leqslant 1; \\
	1/s^4-2/(3s^6),  &s>1,
\end{cases}&&
\end{flalign}
\vspace{-10pt}
\begin{flalign}
	\label{cubi-c10}
&\frac{1}{\pi^3}\int_{\mathrm{S}^5}\mathrm{d}^5\sigma(\hat{y})\,R_0(x-\hat{y})(-\hat{y}^\mu)=\frac{x^\mu}{4\pi^3}
\begin{cases}
	\,\,\,\,\,-2/3,&s\leqslant 1; \\
	-2/(3s^6),  &s>1,
\end{cases}&&
\end{flalign}
\vspace{-10pt}
\begin{flalign}
	\label{cubi-c12}
&\frac{1}{\pi^3}\int_{\mathrm{S}^5}\mathrm{d}^5\sigma(\hat{y})\,R_0(x-\hat{y})(-x_\mu\hat{y}^\mu)=\frac{1}{4\pi^3}
\begin{cases}
	\,\,-2s^2/3,&s\leqslant 1; \\
	-2/(3s^4),  &s>1,
\end{cases}&&
\end{flalign}
\vspace{-10pt}
\begin{flalign}
	\label{cubi-c13}
&\frac{1}{\pi^3}\int_{\mathrm{S}^5}\mathrm{d}^5\sigma(\hat{y})\,R_0(x-\hat{y})|x-\hat{y}|^2=\frac{1}{4\pi^3}
\begin{cases}
	\,\,\,\,\,\,\,1-s^2/3,&s\leqslant 1; \\
	1/s^2-1/(3s^4),  &s>1,
\end{cases}&&
\end{flalign}
\vspace{-10pt}
\begin{flalign}
		\label{cubi-c23}
		&\frac{1}{\pi^3}\int_{\mathrm{B}_1}\mathrm{d}^6z\int_{\mathrm{S}^5}\mathrm{d}^5\sigma(\hat{y})\,R_0(x-z)R_0(z-\hat{y})|z-\hat{y}|^2=\frac{1}{2^4\pi^3}
		\begin{cases}
			5/12-s^2/3+s^4/24,&s\leqslant 1; \\
			\,\,\,\,\,\,\,\,\,\,\,\,\,\,\,\,\,1/(8s^4),  &s>1.
		\end{cases}&&
\end{flalign}
\textbf{Comments.} To obtain formula \eqref{cubi-c1}, it is necessary to pass to hyperspherical coordinates, thereby separating the integral over the sphere from $R_0(x-y)$, and then use the averaging formula \eqref{cubi-c11}. The remaining radial integral is calculated explicitly. In the same way, by performing several averaging stages, \eqref{cubi-c2}, \eqref{cubi-c3}, and \eqref{cubi-c7} can be obtained. Next, relation \eqref{cubi-c4} is obtained by reduction to a differential equation. Indeed, let us denote the left-hand side of \eqref{cubi-c1} by the function $g(s^2)$, and the left-hand side of \eqref{cubi-c4} by the function $x^\mu f(s^2)$. Then, applying the operator $\partial_{x^\mu}$ to $x^\mu f(s^2)$ and using the explicit differentiation $\partial_{x^\mu}R_0(x-y)(x-y)^\mu=2R_0(x-y)$ in the integrand, we obtain the relation
\begin{equation*}
3f(s)+sf^\prime(s)=g(s),
\end{equation*}
where the prime denotes the derivative with respect to the argument. Using boundedness at zero and discarding the solution of the homogeneous equation $\sim s^{-3}$, we obtain an integral of the form
\begin{equation*}
f(s^2)=\int_0^1\mathrm{d}t\,t^2g(ts^2),
\end{equation*}
from which, after substituting the function $g(s^2)$, the stated answer follows. In an analogous way, \eqref{cubi-c9} can be obtained. All the remaining relations with a single averaging follow from those obtained, since they are representable as linear combinations with possible multiplication of some integrals by $x^\mu$ or $|x|^2$. For example, the left-hand side of equality \eqref{cubi-c8} is equal to $|x|^2\times\mbox{lhs}\,\eqref{cubi-c1}+2\times\mbox{lhs}\,\eqref{cubi-c6}+\mbox{lhs}\,\eqref{cubi-c7}$. In conclusion, we note that equality \eqref{cubi-c23} is obtained from \eqref{cubi-c13} by additional integration.

\subsection{Asymptotics for integrals}
\label{cub:sec:1:3}
The integrals for which asymptotics must be found are conveniently divided into two parts. First we consider those that appear in the consideration of the Green's function on the diagonal, see Section \ref{sec-gr-gr}, and then supplement them with singular functions from the two-loop approximation. Thus, the first group contains five relations:
\begin{flalign}
	\label{cubi-r24}
	&\theta(0)=\frac{\Lambda^2\alpha_3-2\sigma^2}{(4\pi)^3},&&
\end{flalign}
\vspace{-10pt}
\begin{flalign}
	\label{cubi-r25}
	&\check{\theta}(0)=-\frac{4L+\alpha_6}{12(4\pi)^3},&&
\end{flalign}
\vspace{-10pt}
\begin{flalign}
	\label{cubi-r26}
	&\tau(0)=\frac{L+\alpha_5-6\sigma^2\alpha_8/\Lambda^2}{(4\pi)^3}+\mathcal{O}(1/\Lambda^3),&&
\end{flalign}
\vspace{-10pt}
\begin{flalign}
	\label{cubi-r27}
	&\check{\tau}(0)=-\frac{2L\alpha_8+\mathcal{O}(1)}{3(4\pi)^3\Lambda^2},&&
\end{flalign}
\vspace{-10pt}
\begin{flalign}
	\label{cubi-r28}
	&\rho(0)=\frac{4L\alpha_8+\mathcal{O}(1)}{(4\pi)^3\Lambda^2}.&&
\end{flalign}
At the same time, the first two are exact equalities and were obtained by direct calculation taking into account the partition of the integration domain $\mathrm{B}_{1/\sigma}$ into two parts $\mathrm{B}_{1/\Lambda}$ and $\mathrm{B}_{1/\sigma}\setminus\mathrm{B}_{1/\Lambda}$. The third relation follows from representation \eqref{cubi-r9} for $x=0$ in the form of a sum of three terms after scaling the variables by $1/\Lambda$
\begin{align*}
\mathrm{J}_1&=\int_{\mathrm{B}_{\Lambda/\sigma}}\mathrm{d}^6x\int_{\mathrm{B}_{\Lambda/\sigma}}\mathrm{d}^6y\,
R_0^1(x)R_0^1(x-y)\Big(R_0^1(y)-R_0^{\phantom{1}}(y)\Big),
\\
\mathrm{J}_2&=\int_{\mathrm{B}_{\Lambda/\sigma}}\mathrm{d}^6x\int_{\mathrm{B}_{\Lambda/\sigma}}\mathrm{d}^6y\,
R_0^1(x)\Big(R_0^1(x-y)-R_0^{\phantom{1}}(x-y)\Big)R_0^1(y),
\\
\mathrm{J}_3&=\int_{\mathrm{B}_{\Lambda/\sigma}}\mathrm{d}^6x\int_{\mathrm{B}_{\Lambda/\sigma}}\mathrm{d}^6y\,
R_0^1(x)R_0^{\phantom{1}}(x-y)R_0^{\phantom{1}}(y).
\end{align*}
Next it is necessary to note that the support of $R_0^1(\cdot)-R_0^{\phantom{1}}(\cdot)$ belongs to $\mathrm{B}_1$. Consequently, the domain $\mathrm{B}_{\Lambda/\sigma}$ for the variable $y$ transforms into $\mathrm{B}_{1}$. Adding and subtracting a similar integral over the domain $\big(\mathbb{R}^6\setminus\mathrm{B}_{\Lambda/\sigma}\big)\times\mathrm{B}_{1}$ and using the property $R_0^1(z)=R_0^{\phantom{1}}(z)$ for $|z|\geqslant1$, we obtain the equality
\begin{equation*}
\mathrm{J}_1=-\frac{2\sigma^2\alpha_8/\Lambda^2}{(4\pi)^3}+\int_{\mathbb{R}^6}\mathrm{d}^6x\int_{\mathrm{B}_{1}}\mathrm{d}^6y\,
R_0^1(x)R_0^1(x-y)\Big(R_0^1(y)-R_0^{\phantom{1}}(y)\Big).\hspace{51pt}
\end{equation*}
Carrying out analogous calculations and using relation \eqref{cubi-c1}, one can obtain the relations
\begin{align*}
	\,\,\,\,\,\,\,\,\,\,\mathrm{J}_2&=-\frac{2\sigma^2\alpha_8/\Lambda^2}{(4\pi)^3}+\int_{\mathbb{R}^6}\mathrm{d}^6x\int_{\mathbb{R}^6}\mathrm{d}^6y\,
	R_0^1(x)\Big(R_0^1(x-y)-R_0^{\phantom{1}}(x-y)\Big)R_0^{\phantom{1}}(y)+\mathcal{O}(1/\Lambda^3),
	\\
	\mathrm{J}_3&=\frac{L-2\sigma^2\alpha_8/\Lambda^2}{(4\pi)^3}+
\frac{1}{16\pi^3}\int_{\mathbb{R}^6}\mathrm{d}^6x\,
	R_0^1(x)|x|^{-2}-\frac{1}{2^8\pi^3}.
\end{align*}
Finally, summing all parts and using definition \eqref{cubi-r19}, we obtain the claimed relation \eqref{cubi-r26}. The last two are written up to a correction $\mathcal{O}(1/\Lambda^3)$ and can be obtained by adding and subtracting in the form of the equality $R_0^\Lambda=R_0^\Lambda\pm R_0^{\phantom{1}}$ and using formula \eqref{cubi-c2}.

\vspace{2mm}
\noindent The second group contains nine relations:
\begin{flalign}
	\label{cubi-a1}
&\mathrm{I}_1=\int_{\mathrm{B}_{1/\sigma}}\mathrm{d}^6x\,
\theta^3(x)\stackrel{\mathrm{s.p.}}{=}\frac{L}{(4\pi)^6},&&
\end{flalign}
\vspace{-10pt}
\begin{flalign}
	\label{cubi-a2}
		&\mathrm{I}_2=\int_{\mathrm{B}_{1/\sigma}}\mathrm{d}^6x\,
		R_0^\Lambda(x)
		\theta^2(x)\stackrel{\mathrm{s.p.}}{=}\frac{\Lambda^2\alpha_1-4\sigma^2L}{(4\pi)^6},&&
\end{flalign}
\vspace{-10pt}
\begin{flalign}
	\label{cubi-a3}
		&\mathrm{I}_3=\int_{\mathrm{B}_{1/\sigma}}\mathrm{d}^6x\,
		\Big(R_0^\Lambda(x)\Big)^2
		\theta(x)\stackrel{\mathrm{s.p.}}{=}\frac{\Lambda^4\alpha_2-2\Lambda^2\sigma^2\alpha_3}{(4\pi)^6},&&
\end{flalign}
\vspace{-10pt}
\begin{flalign}
	\label{cubi-a7}
		&\mathrm{I}_4=\int_{\mathrm{B}_{1/\sigma}}\mathrm{d}^6x\,
		\Big(R_0^\Lambda(x)\Big)^2
		\tau(x)\stackrel{\mathrm{s.p.}}{=}\frac{\Lambda^2(L\alpha_3+\alpha_4+\alpha_7)}{(4\pi)^6}+\frac{2\sigma^2L}{3(4\pi)^6},&&
\end{flalign}
\vspace{-10pt}
\begin{flalign}
		\label{cubi-a8}
		&\mathrm{I}_5=\int_{\mathrm{B}_{1/\sigma}}\mathrm{d}^6x\,
		R_0^\Lambda(x)
		\theta(x)\check{\theta}(x)\stackrel{\mathrm{s.p.}}{=}-\frac{L^2+L(1+2\alpha_5)}{6(4\pi)^6},&&
\end{flalign}
\vspace{-10pt}
\begin{flalign}
		\label{cubi-a9}
		&\mathrm{I}_6=\int_{\mathrm{B}_{1/\sigma}}\mathrm{d}^6x\,
		\Big(R_0^\Lambda(x)\Big)^2\check{\tau}(x)
		\stackrel{\mathrm{s.p.}}{=}\frac{L^2+L(11/6+\alpha_6/2-12\alpha_3\alpha_8)}{18(4\pi)^6},&&
\end{flalign}
\vspace{-10pt}
\begin{flalign}
		\label{cubi-a10}
		&\mathrm{I}_7=\int_{\mathrm{B}_{1/\sigma}}\mathrm{d}^6x\,
		R_0^\Lambda(x)\theta_\mu(x)\theta_\mu(x)\times\frac{1}{12}
		\stackrel{\mathrm{s.p.}}{=}\frac{L}{12(4\pi)^6},&&
\end{flalign}
\vspace{-10pt}
\begin{flalign}
		\label{cubi-a11}
		&\mathrm{I}_8=\int_{\mathrm{B}_{1/\sigma}}\mathrm{d}^6x\,
		R_0^\Lambda(x)\theta(x)\tau(x)
		\stackrel{\mathrm{s.p.}}{=}\frac{L^2/2+L(1/4+\alpha_5)}{(4\pi)^6},&&
\end{flalign}
\vspace{-10pt}
\begin{flalign}
		\label{cubi-a12}
		&\mathrm{I}_9=\int_{\mathrm{B}_{1/\sigma}}\mathrm{d}^6x\,
		\Big(R_0^\Lambda(x)\Big)^2\rho(x)
		\stackrel{\mathrm{s.p.}}{=}-\frac{L^2+L(4/3+\alpha_6/2-24\alpha_3\alpha_8)}{6(4\pi)^6}.&&
\end{flalign}
We note at once that the integrals $\mathrm{I}_2$--$\mathrm{I}_4$, which contain power divergences, are conveniently calculated by scaling the variable $x\to x/\Lambda$ and additionally adding and subtracting the unregularized functions, as was done in deriving \eqref{cubi-r26}. For example, in the case of \eqref{cubi-a7} one should add and subtract an integral of the form
\begin{equation*}
\int_{\mathrm{B}_{1/\sigma}}\mathrm{d}^6x\,
\Big(R_0^\Lambda(x)\Big)^2\bigg[
\int_{\mathrm{B}_{1/\sigma}}\mathrm{d}^6y\int_{\mathrm{B}_{1/\sigma}}\mathrm{d}^6z\,R_0^{\phantom{1}}(x-y)R_0^{\phantom{1}}(y-z)R_0^{\phantom{1}}(z)\bigg].
\end{equation*}
In this case the difference will lead to \eqref{cubi-r18}, while in the remainder some of the integrals can be calculated explicitly using \eqref{cubi-c2} and the notation \eqref{cubi-r23}. If, however, we consider integrals containing only logarithmic singularities, then it is convenient to apply the following procedure to them. First, one must scale the variables so that all domains $\mathrm{B}_{1/\sigma}$ transform into $\mathrm{B}_{\Lambda/\sigma}$. Then apply the operator $\Lambda\partial_{\Lambda}$, which in this case will act only on the radii in hyperspherical coordinates. After that, it is necessary to perform the inverse change of variables so that $\mathrm{B}_{\Lambda/\sigma}\to\mathrm{B}_{1}$, find the asymptotics for the resulting simpler integral, and then, by integration, return to the original object. Let us demonstrate the process using the integral $\mathrm{I}_8$ as an example. After the changes of variables and differentiations, we obtain a sum of four contributions
\begin{equation*}
\Lambda\partial_{\Lambda}\mathrm{I}_8=\mathrm{J}_4+\mathrm{J}_5+\mathrm{J}_6+\mathrm{J}_7,
\end{equation*}
where
\begin{align*}
	\mathrm{J}_4&=
	\int_{\mathrm{S}^5}\mathrm{d}^5\sigma(\hat{x})\,R_0^{\gamma}(\hat{x})
	\bigg(\int_{\mathrm{B}_{1}}\mathrm{d}^6y\,R_0^{\gamma}(\hat{x}-y)R_0^{\gamma}(y)\bigg)
	\bigg(\int_{\mathrm{B}_{1}}\mathrm{d}^6z\int_{\mathrm{B}_{1}}\mathrm{d}^6u\,R_0^{\gamma}(\hat{x}-z)R_0^{\gamma}(z-u)R_0^{\gamma}(u)\bigg),	
	\\
	\mathrm{J}_5&=\int_{\mathrm{B}_{1}}\mathrm{d}^6x\,R_0^{\gamma}(x)
	\bigg(\int_{\mathrm{S}^5}\mathrm{d}^5\sigma(\hat{y})\,R_0^{\gamma}(x-\hat{y})R_0^{\gamma}(\hat{y})\bigg)
	\bigg(\int_{\mathrm{B}_{1}}\mathrm{d}^6z\int_{\mathrm{B}_{1}}\mathrm{d}^6u\,R_0^{\gamma}(x-z)R_0^{\gamma}(z-u)R_0^{\gamma}(u)\bigg),
	\\
	\mathrm{J}_6&=\int_{\mathrm{B}_{1}}\mathrm{d}^6x\,R_0^{\gamma}(x)
	\bigg(\int_{\mathrm{B}_{1}}\mathrm{d}^6y\,R_0^{\gamma}(x-y)R_0^{\gamma}(y)\bigg)
	\bigg(\int_{\mathrm{S}^5}\mathrm{d}^5\sigma(\hat{z})\int_{\mathrm{B}_{1}}\mathrm{d}^6u\,R_0^{\gamma}(x-\hat{z})R_0^{\gamma}(\hat{z}-u)R_0^{\gamma}(u)\bigg),
		\\
	\mathrm{J}_7&=\int_{\mathrm{B}_{1}}\mathrm{d}^6x\,R_0^{\gamma}(x)
	\bigg(\int_{\mathrm{B}_{1}}\mathrm{d}^6y\,R_0^{\gamma}(x-y)R_0^{\gamma}(y)\bigg)
	\bigg(\int_{\mathrm{B}_{1}}\mathrm{d}^6z\int_{\mathrm{S}^5}\mathrm{d}^5\sigma(\hat{u})\,R_0^{\gamma}(x-z)R_0^{\gamma}(z-\hat{u})R_0^{\gamma}(\hat{u})\bigg).
\end{align*}
Here $\gamma=\Lambda/\sigma$. Let us first consider $\mathrm{J}_4$. Note that all functions $R_0^\gamma(\cdot)$ can be replaced by $R_0^{\phantom{1}}(\cdot)$. The correction in this case will be $o(1/L)$. Next, applying \eqref{cubi-c1} and \eqref{cubi-c2} and the equality $R_0(\hat{x})=1/(4\pi^3)$, we obtain
\begin{equation*}
\mathrm{J}_4\to
\int_{\mathrm{S}^5}\mathrm{d}^5\sigma(\hat{x})\,\frac{1}{2^2\pi^3}\times\frac{1}{2^5\pi^3}\times\frac{1}{2^73\pi^3}=\frac{1/12}{(4\pi)^6}
\end{equation*}
Performing analogous substitutions for $\mathrm{J}_5$, we note that the formula reduces to the use of \eqref{cubi-c1} and \eqref{cubi-c3}. Substituting, we obtain $\mathrm{J}_5\to(7/24)/(4\pi)^6$. In the case of the integral $\mathrm{J}_6$, one can make a substitution of the form
\begin{equation*}
\int_{\mathrm{S}^5}\mathrm{d}^5\sigma(\hat{z})\int_{\mathrm{B}_{1}}\mathrm{d}^6u\,R_0^{\gamma}(x-\hat{z})R_0^{\gamma}(\hat{z}-u)R_0^{\gamma}(u)\to\int_{\mathrm{S}^5}\mathrm{d}^5\sigma(\hat{z})\int_{\mathrm{B}_{1}}\mathrm{d}^6u\,R_0^{\phantom{1}}(x-\hat{z})R_0^{\phantom{1}}(\hat{z}-u)R_0^{\phantom{1}}(u)=
\frac{1}{2^7\pi^3},
\end{equation*}
where in the last equality formulas \eqref{cubi-c11} and \eqref{cubi-c1} were used. At the same time, the remaining part of the integral is equal to $\tau(0)$ from \eqref{cubi-r9}. Then, taking into account equality \eqref{cubi-r26}, we obtain
\begin{equation*}
\mathrm{J}_6\to\frac{\tau(0)}{2^7\pi^3}=\frac{L+\alpha_5}{2(4\pi)^6}.
\end{equation*}
Analogous reasoning can also be applied for $\mathrm{J}_7$. The answer will be $(L+\alpha_5-1/4)/(2^{13}\pi^6)$. Summing all the terms, we arrive at the relation
\begin{equation*}
\mathrm{I}_8\stackrel{\mathrm{s.p.}}{=}\Big(\Lambda\partial_{\Lambda}\Big)^{-1}\bigg(\frac{L+\alpha_5+1/4}{(4\pi)^6}\bigg)=\frac{L^2/2+L(\alpha_5+1/4)}{(4\pi)^6},
\end{equation*}
from which the stated answer \eqref{cubi-a11} follows. The remaining integrals with logarithmic singularities (without power-law additions) can be studied analogously.

\section{Conclusion}
\label{cub:sec:con}

\subsection{Brief description}
In this work, the cutoff regularization by means of probabilistic quasilocal averaging of fluctuation fields \eqref{cubi-b2} was studied using the example of the six-dimensional real cubic model \eqref{cubi-b1} within the framework of the first three quantum corrections. At the same time, the perturbative expansion for the quantum action \eqref{cubi-b18} was formulated using the background field method \eqref{cubi-b9}, and the main object of study was its strongly connected part \eqref{cubi-b17}, which admits an expansion in a formal series in the small parameter $\hbar$. The main results of the work are formulated in Theorem \ref{cubbi-t1} and consist of three main parts: 
\begin{itemize}
	\item answers for the one- and two-loop coefficients;
	\item proof of renormalizability of the third correction;
	\item the answer for the first derivatives of the three-loop coefficients. 
\end{itemize}
At the same time, the answers were obtained for the cubic model in general position, therefore they are quite cumbersome and are not repeated here again. We note that the proof of renormalizability is an important and necessary step, since in the general case the renormalizability property has not been proven to date. In fact, the verification procedure consists in proving the absence of singular nonlocal components and is described in detail in Section \ref{sec-gr2}. Additionally, let us draw attention to the fact that in the course of the calculation, see Section \ref{sec:upr}, formulas were presented for recalculating the "mass" renormalization constants from the coefficients for the coupling constant. This approach significantly simplified the calculations and proofs.

\vspace{2mm}
\noindent Next, in Section \ref{sec:cub:cor}, a number of special cases are presented for comparison with known results and for finding the coefficients of the renormalization group functions. We note at once that all the cases are fully consistent with the answers in the case of dimensional regularization. In particular, the first two coefficients of the $\beta$-function have standard values and are equal to: $\beta_1=-3/4$ and $\beta_2=-125/144$. An extended version of the comparison is given in Corollary 4 and presented in formula \eqref{cubi-r32}. For completeness of the description, we present the coefficients for the triple symbol in the $\mathrm{MS}$-like scheme, in which the additional free $\hat{z}$-coefficients are equal to zero, in the special case $n=1$, $t_{2}^{11}=0$, and $t_3^{111}=g$. For convenience we denote $t_{3,k}^{abc}\equiv t_{3,k}^{\phantom{1}}$, then
\begin{align*}
t_{3,1}&=-\frac{g^3L}{(4\pi)^3},\\
t_{3,2}&=+\frac{g^5}{(4\pi)^6}\bigg(\frac{5L^2}{4}-
L\bigg[\frac{11}{12}+\frac{\alpha_5}{2}-\frac{\alpha_6}{8}\bigg]\bigg),\\
t_{3,3}&=-\frac{g^7}{(4\pi)^9}\bigg(\frac{5L^3}{3}
-L^2\bigg[\frac{455}{144}+\frac{5\alpha_5}{4}-\frac{5\alpha_6}{16}
\bigg]+L\vartheta\bigg).
\end{align*}
Here the functionals $\alpha_5$ and $\alpha_6$ are defined by equalities \eqref{cubi-r19} and \eqref{cubi-r20}. They depend only on the kernel of the averaging operator \eqref{cubi-b11}. The coefficient $\vartheta$ was not calculated, and its determination is an open and relevant problem.

\subsection{Remarks}

\noindent\textbf{On the three-loop coefficients.} Note that in this work the lowest three-loop coefficients were not calculated, that is, the part $\sim L$ for $t_{3,3}^{abc}$, the contribution $\sim\Lambda^2$ for $t_{2,3}^{ab}$, as well as the contribution $\sim\Lambda^4$ for $t_{1,3}^a$. The reason is that, on the basis of Sections \ref{sec-gr2} and \ref{sec-gr3}, they can be written out analytically as a set of functionals depending on the deformed function $R_0^1(\cdot)$ from \eqref{cubi-b21}, however, their form is too cumbersome and practically uninformative. Since already at the two-loop level the results depend on integrals that in the general case are not expressed in elementary functions, see the answers in Corollary 1, and in fact can be analyzed only numerically, it seems expedient to carry out a direct numerical calculation of the residual three-loop coefficients. This question remains open. However, we note that the use of the expansions from this work helps to reduce the problem to purely numerical methods. At the same time, although the integrals themselves are multidimensional, the integration domain can be chosen bounded. Unfortunately, the author is not proficient in numerical analysis.

\vspace{2mm}
\noindent\textbf{On the real-valuedness of the symbols.} In the classical action \eqref{cubi-b1} there are three symbols $t_1^a$, $t_2^{ab}$, and $t_3^{abc}$. Taking into account the fact that the main part of the work is concerned with renormalization issues, which are related to the use of perturbative expansions, the symbols can be regarded as arbitrary complex-valued (finite). This is admissible, since in each order there is a finite number of terms, and the small parameter is Planck's constant $\hbar$. However, in the study of nonperturbative properties a serious problem arises, associated with the unboundedness of the classical action due to the sign change in the cubic term under the replacement $\phi\to-\phi$. Therefore, a real coupling constant, or one having a nonzero real part, can lead to exponential growth in the functional integral. In particular, this leads to serious difficulties in lattice regularization and in the application of numerical analysis, so the coupling constant is often chosen purely imaginary.

\vspace{2mm}
\noindent\textbf{On convolutions of symbols.} In Corollary 2 an additional property was imposed on the symbols, allowing combinations to be expressed in terms of the delta symbol $\delta^{ab}$ or in terms of the ordinary triple symbol $t_3^{abc}$. In particular, the relation $\mathrm{u}_1^{ab}=t_3^{ace}t_3^{ceb}=\tilde{\alpha}g^2\delta^{ab}$ was used. Let us draw attention to the fact that this is indeed a restriction. Let us give examples. Let $t_3^{abc}=1$ for all values of the indices, then $t_3^{1ce}t_3^{ce2}=n^2\neq0$, and such a variant does not fall under the conditions of the corollary. However, if, for example, one chooses $n=3$ and specifies the symbol by the conditions: $t_3^{123}=g$, and is set equal to zero whenever any two indices coincide. Then the relations hold
\begin{equation*}
\mathrm{u}_1^{ab}=2g^2\delta^{ab},\,\,\,
\mathrm{w}_1^{abc}=g^2t_3^{abc},\,\,\,
\mathrm{w}_5^{abc}=2g^4t_3^{abc},
\end{equation*}
therefore such a variant falls under the conditions of Corollary 2 with the coefficients $\tilde{\alpha}=2$, $\tilde{\beta}=1$, and $\tilde{\gamma}=2$.

\vspace{2mm}
\noindent\textbf{On the mass parameter.} In Section \ref{sec:upr}, explicit formulas were derived for restoring the renormalization constant for the mass parameter using the renormalized coupling constant. For this reason, the symbol $t_2^{ab}$ was chosen equal to zero in the subsequent calculations, which significantly simplified the calculations. Here it is important to note that the restoration concerns precisely the renormalization coefficients, and not the properties of the model itself. The classical actions are not equivalent and correspond to completely different models. For example, the spectra of such models are shifted relative to each other, which leads to additional differences at the loop level, since the Green's functions enter nonlinearly.

\vspace{2mm}
\noindent\textbf{On the restoration of constants.} The result of Section \ref{sec:upr} on the restoration of the renormalization constants after adding a mass parameter is based on the use of the answers for the triple symbols, as well as the answer for the $\Lambda^2$-part for the shift of the mass term. At the same time, it is important that the formulas for the coefficients of the renormalization constants must be kept in the form of functions depending on the coefficients from the previous steps. That is, one cannot substitute the answers at each step without preserving information about the dependence between the coefficients. For example, at the first step of the renormalization process the coefficient $t_{3,1}^{abc}$ consists of two parts: a contribution constructed only from $t_3^{abc}$, and a free addition proportional to $\hat{z}_{3,1}^{abc}$, which in the general case does not depend on the triple symbol. At the same time, the process of constructing $t_{2,1}^{0,ab}$ reduces to the replacements $t_{3}^{abc}\to t_2^{ab}$ for ordinary symbols. However, at the second step, in the process of constructing $t_{2,2}^{0,ab}$ from $t_{3,2}^{abc}$, knowledge of the "arrangement" of only $t_{3}^{abc}$ is no longer sufficient, since according to formula \eqref{cubi-b14} the replacement $t_{3,1}^{abc}\to t_{2,1}^{0,ab}$ is required. It is clear that the latter transition cannot be obtained by substituting $t_{3}^{abc}$, since the free addition in this case will not change.

\vspace{2mm}
\noindent Nevertheless, there do exist particular examples in which the intermediate formulas need not be preserved. For example, in the $\mathrm{MS}$-like scheme, in which all free coefficients for all symbols are taken equal to zero. In this case the restoration formulas are significantly simplified and reduce to the replacements $t_3^{abc}$ with external index "$c$" by $t_2^{ab}$. Moreover, the formulas are reduced even further for $n=1$, when $t_1^a=t$, $t_2^{11}=m^2$, and $t_3^{111}=g$. In this case, for $k>0$ we have:
\begin{equation*}
\eqref{cubi-b14}\to t_{2,k}^{0}=t_{3,k}^{\phantom{1}}m^2/g
,\,\,\,
\eqref{cubi-b15}\to t_{1,k}^{0}=t_{3,k}^{\phantom{1}}m^4/(2g^2)
,\,\,\,
\eqref{cubi-b33}\to t_{1,k}^{1}=t_{2,k}^{\phantom{1}}m^2/(2g).
\end{equation*}

\vspace{2mm}
\noindent\textbf{On the additional check.} In Theorem \ref{cubbi-t1}, the singular components for the first derivatives of the third coefficients were obtained. This result can be reformulated in the form of answers for the leading and subleading singular contributions. To verify consistency, the $\beta$-function was used. Indeed, the third coefficient of the $\beta$-function is determined by the weakest singularity, while the leading and subleading contributions of the third coefficients must cancel against nontrivial nonlinear combinations of the one- and two-loop parts. An explicit check shows that the cancellations are fully satisfied.

\vspace{2mm}
\noindent\textbf{Acknowledgements.} The author is grateful to N.~V.~Kharuk for discussions, comments, and corrections. The author is also grateful to L. and K. for creating favorable working conditions.

\end{document}